\pdfoutput=1
\documentclass{article}
\usepackage{ijcai27}

\usepackage{times}
\usepackage{soul}
\usepackage{url}
\usepackage[hidelinks]{hyperref}
\usepackage[utf8]{inputenc}
\usepackage[small]{caption}
\usepackage{graphicx}
\usepackage{amsmath}
\usepackage{amsthm}
\usepackage{booktabs}
\usepackage{algorithm}
\usepackage{algorithmic}

\usepackage{amssymb}
\usepackage{float}
\newcommand{\cA}{\mathcal{A}}
\newcommand{\cC}{\mathcal{C}}
\newcommand{\cR}{\mathcal{R}}
\newcommand{\cI}{\mathcal{I}}
\newcommand{\cQ}{\mathcal{Q}}
\newcommand{\cS}{\mathcal{S}}
\newcommand{\cP}{\mathcal{P}}
\newcommand{\cT}{\mathcal{T}}
\newcommand{\cB}{\mathcal{B}}
\newcommand{\cW}{\mathcal{W}}
\newcommand{\cL}{\mathcal{L}}
\newcommand{\hpi}{\hat{\pi}}
\newcommand{\ED}{\mathrm{ED}}
\newcommand{\IFidx}{\mathrm{IF}}
\newcommand{\lu}{\underline{u}}
\newcommand{\uu}{\overline{u}}

\newtheorem{example}{Example}
\newtheorem{theorem}{Theorem}
\newtheorem{proposition}{Proposition}
\newtheorem{lemma}{Lemma}
\newcommand{\restatedname}{}
\newtheorem*{restatedinner}{\restatedname}
\newenvironment{restated}[1]{\renewcommand{\restatedname}{#1}\begin{restatedinner}}{\end{restatedinner}}

\title{Illusory Fairness: Certifying Policy Designs Optimised Against LLM-Simulated Stakeholders}

\author{
    Yiyu Qian
    \affiliations
    RMIT University
    \emails
    s4218854@student.rmit.edu.au
}

\begin{document}

\maketitle
\pagestyle{plain}

\begin{abstract}
    Draft policies are increasingly optimised against stakeholders simulated by large language models. Their error has not been measured against real positions, and nothing guarantees the selected design. We formalise the problem and show that plug-in designs overstate welfare by the simulator's error at the selected package. Under egalitarian objectives the worst-modelled group governs this error: a design looks balanced while the misread group loses (illusory fairness), which neither marginal calibration nor package-independent pessimism repairs. We propose GUARD, which uses a small stratified pilot of real responses to rectify the simulator before optimising and certify a lower bound on the selected package's true welfare. On 100 organisations' stances on an Australian climate-disclosure draft and 1{,}800 US election-survey respondents, max-min plug-in designs overstate the worst-off group's welfare by up to 0.09 with zero-shot personas, 0.08 with few-shot ones and 0.15 on the survey. GUARD acts as insurance: with a tuned weight it loses at most 0.004 to the pilot alone and spares up to 0.12 lost to a poor simulator, but forgoes up to 0.03 where a simulator ranks packages well. Certificates are uninformative for groups of 15--38; with groups of 300, a sample-split certificate is within 0.03--0.09 of true welfare.
\end{abstract}

\section{Introduction}
\label{sec:intro}

Regulators publish a draft and invite comment before finalising a standard. Analysts now anticipate this feedback with large language models (LLMs) prompted to answer as particular stakeholders~\cite{Argyle2023Out}, and use such simulators not only to estimate opinion but to \emph{choose}: urban plans are revised against LLM residents~\cite{Zhou2024Large}, AI-policy packages are searched against LLM-simulated harm scores~\cite{Barnett2026Informing}, and multi-criteria models are weighted by LLM ``stakeholders''~\cite{Boresta2026Possibilities}.

Two lines of work suggest caution. First, the error of simulated respondents is large, compressed and uneven across groups~\cite{Santurkar2023Whose,Bisbee2024Synthetic,Wang2025Large}. Second, optimising against a proxy overrates the option it rates highest (the optimiser's curse~\cite{Smith2006Optimizers}), even when the proxy is calibrated~\cite{Bastani2026Winners}, and the more so the harder one optimises~\cite{Gao2023Scaling}. The concern is sharper when the objective is fairness across stakeholder groups. Standard setters hear far more from preparers of reports than from their users~\cite{Sutton1984Lobbying}, which makes an egalitarian objective attractive; but such an objective directs the optimiser to the group that is worst off \emph{according to the simulator}.

Three gaps remain between these observations and practice.
\emph{(G1)~The failure mode is not understood.} It is unclear how group-specific simulator error interacts with the welfare objective, and benchmarks report error averaged over items, not at the design an optimiser selects.
\emph{(G2)~No guarantee covers the selected design.} Existing guarantees certify fixed estimands~\cite{Huang2025Uncertainty,Lin2026Model}, assume a known worst-case simulator error~\cite{Boehmer2025Generative}, or assume noise around the truth. None bounds the true welfare of a package chosen against a systematically biased simulator from a small pilot of real responses, when stances are nested in organisations, groups are small and the bound must hold for every package; nor is it known how much real data is needed.
\emph{(G3)~There is no evidence against real positions.} We know of no study that measures the gap between simulated and realised welfare against real stakeholders' positions, and the simulated respondents are always individuals, never organisations in a formal consultation.

We address these gaps using a real consultation, namely the Australian Accounting Standards Board's exposure draft on climate-related financial disclosures, for which the Board's staff labelled each organisation's stance on each question~\cite{AASB2024Due}. The regulator's decision is a \emph{package} that retains or revises each proposal, valued by a power-mean welfare over stakeholder groups~\cite{Cousins2021Axiomatic}. We analyse why optimising such a package against a simulator can mislead, and propose GUARD (Group-conditional Uncertainty-Aware Rectified Design), which rectifies and certifies the design with a small stratified pilot of real responses.

\textbf{(1) Formulation and failure analysis (G1).} We formalise simulator-in-the-loop policy design as choosing a package of proposals to maximise a group-level welfare objective computed from LLM-simulated stakeholder positions, and show that plug-in optimisation overstates welfare by the simulator's error at the selected package. Under egalitarian objectives this error is governed by the worst-modelled stakeholder group, producing \emph{illusory fairness}: designs that look balanced in simulation while the misrepresented group's realised welfare falls short. We also show that marginally calibrated uncertainty cannot certify such objectives, and that pessimistic penalties independent of the chosen package cannot repair a structured misreading and can even amplify it.

\textbf{(2) Rectify-then-certify design (G2).} We propose GUARD, which uses a small stratified pilot of real responses twice: to rectify the simulator per group and proposal before optimising, with a weight tuned on the pilot (GUARD-$\lambda$), and to certify the selected package with a group-conditional lower bound on true welfare that holds with probability at least $1-\delta$, either simultaneously for all packages or, by splitting the pilot, for the selected one alone. The second certificate needs large groups but no accurate simulator, and we quantify the pilot it takes. All quantities are affine in the package, so the design problem is a small mixed-integer program.

\textbf{(3) Evidence from two testbeds (G3).} We construct, to our knowledge, the first testbed for LLM-assisted policy design with ground-truth organisational positions: staff-labelled stances of 107 organisations on Australia's climate-related disclosure exposure draft, 100 of which address the proposals we study. A second testbed, 1{,}800 respondents of a US election survey, has large groups. Zero-shot LLM personas flatten the largest disagreement between stakeholder groups, and under the max-min objective plug-in designs overstate the worst-off group's welfare by up to 0.09 on the consultation and 0.15 on the survey; neither few-shot prompts nor ensembles remove the gap. GUARD is on par with using the pilot alone in both testbeds: GUARD-$\lambda$ loses at most 0.004 to it in any setting, and rectification spares the 0.12 that trusting the weaker simulator costs on the survey, while a few-shot persona with reasoning yields a plug-in design that beats the pilot by up to 0.03. The certificates are valid but uninformative for groups of 15--38; with 300 respondents per group, the sample-split one is within 0.03--0.09 of true welfare.

Our code is available at \url{https://github.com/qyy752457002/goodhart-in-silico}.

\section{Related Work}
\label{sec:related}

\paragraph{LLM-simulated respondents and their validity.}
LLM ``silicon samples'' reproduce some aggregate opinion patterns~\cite{Argyle2023Out}, but their default opinions are skewed towards particular groups~\cite{Santurkar2023Whose}, much alignment is an artefact of answer order~\cite{DominguezOlmedo2024Questioning}, variance is compressed~\cite{Bisbee2024Synthetic} and identity groups are flattened~\cite{Wang2025Large}. Rich self-reports raise accuracy for individuals~\cite{Park2024Generative}, yet relational models without an LLM nearly match~\cite{Suh2026Graph}. This literature averages error over items; we measure it at the package an optimiser selects.

\paragraph{Simulated publics in policy and collective decisions.}
AI mediation selects statements against learned preference models under welfare functions up to max-min and validates them with human raters~\cite{Bakker2022Finetuning,Tessler2024AI}; generative social choice gives guarantees under bounded LLM error~\cite{Boehmer2025Generative}. Closed-loop systems optimise plans and policy packages against LLM agents and score them on the same agents~\cite{Zhou2024Large,Barnett2026Informing}, or optimise robustly over LLM-stakeholder weights without human ground truth~\cite{Boresta2026Possibilities}. In contrast, we evaluate on real stances and estimate the simulator's error from a pilot instead of assuming a bound.

\paragraph{Optimising against proxies, and pessimism.}
Selecting the option a proxy rates highest inflates its value~\cite{Smith2006Optimizers,Andrews2024Winners}, even for calibrated models~\cite{Bastani2026Winners}. Over-optimisation of reward models grows with optimisation pressure~\cite{Gao2023Scaling}; ensembles mitigate it~\cite{Coste2024Ensembles} but fail on shared errors~\cite{Eisenstein2024Helping}. The standard remedy is pessimism: maximise a lower confidence bound~\cite{Jin2021Pessimism}, fall back to a baseline unless held-out data certify a gain~\cite{Thomas2015High}, or optimise robustly over budgeted sets~\cite{Bertsimas2004Price}; robust and fair group welfare over estimated utilities has been studied without simulators~\cite{Lobo2024Fair,Viviano2024Fair}. These remedies treat the proxy's error as noise, but an LLM simulator's error is a bias structured by group and proposal.

\paragraph{Conformal decisions and valid inference with simulations.}
Conformal prediction offers group-conditional~\cite{Vovk2012Conditional}, hierarchical~\cite{Dunn2023Distribution} and transductive~\cite{Gazin2024Transductive} guarantees, handles designs chosen by the model itself~\cite{Fannjiang2022Conformal}, and supplies uncertainty sets for robust optimisation~\cite{Patel2024Conformal,Kiyani2025Decision}. Prediction-powered inference corrects model-based estimates with a labelled sample~\cite{Angelopoulos2023Prediction}, with a tuned weight~\cite{Angelopoulos2023PPI} or within strata~\cite{Fisch2024Stratified}; for LLM survey simulations, confidence sets are calibrated across questions~\cite{Huang2025Uncertainty} and fidelity is profiled by quantile curves~\cite{Lin2026Model}. These methods certify fixed estimands or single outcomes. We select a package and then certify its welfare, for all packages at once or for the selected one, group by group.

\section{Preliminaries}
\label{sec:prelim}

\paragraph{Consultation data.}
A regulator publishes a draft with $Q$ proposals and asks stakeholders a set $\cQ$ of consultation questions; question $q$ concerns proposal $j(q)\in\{1,\dots,Q\}$. Let $\cI$ be the $N$ organisations that respond, partitioned into groups $\cI_1,\dots,\cI_G$ of sizes $N_g$. The stance of organisation $i$ on question $q$ is $s_{iq}\in\cS\cup\{\varnothing\}$, where $\cS$ is a finite set of classes from \emph{agree} to \emph{disagree} and $\varnothing$ means that $i$ did not address $q$; $\cQ_i=\{q:s_{iq}\neq\varnothing\}$. A support map $\sigma:\cS\to[0,1]$ scores the classes, with $\sigma(\textit{agree})=1$ and $\sigma(\textit{disagree})=0$.

\paragraph{Packages and welfare.}
For each proposal the regulator decides whether to retain it ($a_j=1$) or revise it ($a_j=0$). A \emph{package} is a vector $a\in\{0,1\}^Q$; the draft itself is $a^{\ED}=\mathbf{1}$. An organisation with stance $s$ gains $\phi(s,x)=x\,\sigma(s)+(1-x)(1-\sigma(s))$ from decision $x$, and
\begin{equation}\label{eq:welfare}
    u_i(a)=\frac{1}{|\cQ_i|}\sum_{q\in\cQ_i}\phi\bigl(s_{iq},a_{j(q)}\bigr),\quad
    W_g(a)=\frac{1}{N_g}\sum_{i\in\cI_g}u_i(a).
\end{equation}
Social welfare is a power mean of group welfare with equal weights, $\cW_p(a)=M_p\bigl(W_1(a),\dots,W_G(a)\bigr)$: the utilitarian mean ($p=1$), Nash welfare ($p\to0$, the geometric mean) or max-min welfare ($p\to-\infty$). Power means are the family that the standard welfare axioms single out~\cite{Cousins2021Axiomatic}, and choosing a package is a public-decision problem in which every issue affects everyone~\cite{Conitzer2017Fair}. The true optimum is $a^\star\in\arg\max_a\cW_p(a)$.
Two structural facts are used throughout. First, $u_i$ is affine in $a$, $u_i(a)=c_i+d_i^\top a$, and so is every $W_g$. Second, utilitarian welfare separates across proposals, each settled by a weighted majority, whereas $p<1$ couples proposals through groups.

\paragraph{Simulator-in-the-loop design.}
A \emph{simulator} returns, for organisation $i$ and question $q$, a distribution $\hpi_{iq}$ over $\cS$; here it is an LLM prompted with a description of $i$ and the text of the proposal. Replacing $\phi(s_{iq},x)$ in~\eqref{eq:welfare} by its expectation under $\hpi_{iq}$ gives simulated utilities $\hat u_i$, group welfare $\hat W_g$ and social welfare $\hat\cW_p$, none of which needs a real response. The \emph{plug-in design} is $\hat a\in\arg\max_a\hat\cW_p(a)$. To vary how hard the simulator is optimised we use best-of-$J$ search~\cite{Gao2023Scaling}: draw $J$ distinct packages uniformly and keep the one with the highest $\hat\cW_p$; $J=2^Q$ gives the plug-in design. Simulators predict stances given that the organisation addressed the question, and we take the response pattern $\{\cQ_i\}$ as given.

\paragraph{Pilot.}
The regulator may also observe a small \emph{pilot}: in each group, a simple random sample without replacement $\cP_g\subset\cI_g$ of $n_g$ organisations whose stances are revealed. The other $m_g=N_g-n_g$ organisations, $\cT_g$, are \emph{targets} whose stances are only simulated; $\rho$ denotes the pilot fraction, $n_g\approx\rho N_g$.

\paragraph{Tools.}
For a finite population of numbers in $[0,1]$ sampled without replacement, upper confidence bounds on the mean follow from Hoeffding--Serfling inequalities~\cite{Bardenet2015Concentration} and, more tightly, from betting confidence sequences~\cite{WaudbySmith2020Confidence}. Prediction-powered inference removes the bias of a model-based estimate by subtracting the mean residual on labelled units~\cite{Angelopoulos2023Prediction}.

\paragraph{Problem.}
Given $\{\hpi_{iq}\}$ for all organisations and true stances for the pilot only, (i)~select a package $\hat a$ with high true welfare $\cW_p(\hat a)$ and (ii)~report a certificate, a number $\cL$ with $\Pr\bigl(\cW_p(\hat a)\ge\cL\bigr)\ge1-\delta$ over the draw of the pilot.

\section{Method}
\label{sec:method}

We analyse why plug-in design fails and what cannot repair it (Section~\ref{sec:failure}), then present GUARD, which uses the pilot to rectify the simulator before optimising (Section~\ref{sec:rectify}) and to certify the selected package (Section~\ref{sec:certify}); Algorithm~\ref{alg:guard} gives pseudocode, and proofs of all results are in Appendix~\ref{sec:proofs}.
The statements and proofs of the formal results are AI-drafted (see Use of AI).

\subsection{Failure Analysis}
\label{sec:failure}

For a package $a$ define the \emph{overestimate} $\Delta(a)=\hat\cW_p(a)-\cW_p(a)$, the \emph{regret} $R(a)=\cW_p(a^\star)-\cW_p(a)$, the simulator's error on group $g$, $\varepsilon_g(a)=\hat W_g(a)-W_g(a)$, and the \emph{illusory-fairness index}
\begin{equation}\label{eq:if}
    \IFidx(a)=\min_g\hat W_g(a)-\min_g W_g(a),
\end{equation}
the amount by which the worst-off group appears better off than it is. Under max-min welfare, $\IFidx=\Delta$.

\begin{proposition}[The gap depends on the objective]\label{prop:gap}
    For every package $a$: (i)~if $p=1$, then $\Delta(a)=\frac1G\sum_g\varepsilon_g(a)$; (ii)~if $p=-\infty$, then $\Delta(a)\le\varepsilon_{g^\dagger}(a)\le\max_g\varepsilon_g(a)$ for every truly worst-off group $g^\dagger\in\arg\min_gW_g(a)$. There are instances in which the max-min plug-in design attains (ii) with equality and has positive regret while, under the same simulator, the utilitarian plug-in design has zero regret.
\end{proposition}

Utilitarian errors average out; under max-min welfare the overestimate is at most the error on a truly worst-off group. Nash welfare lies in between: the geometric mean is steep near zero, hence sensitive to errors on low-welfare groups.

\begin{example}[Two groups, two proposals]\label{ex:toy}
    Groups $A$ and $B$ have equal size. $A$ wants proposal~1 retained and proposal~2 revised; $B$ is indifferent about proposal~1 and strongly wants proposal~2 retained. The simulator is right about $A$ but reads $B$ as mildly preferring to revise proposal~2 (support $0.4$ instead of $1$). Table~\ref{tab:toy} lists the four packages. The max-min plug-in design is $(1,0)$: the worst-off group appears to obtain $0.55$ but obtains $0.25$, and that group is the misread $B$. The true optimum is $(1,1)$, with $0.50$. Hence $\Delta=\IFidx=\varepsilon_B=0.30$ and the regret is $0.25$. The utilitarian plug-in design is also $(1,0)$, but $(1,0)$ and $(1,1)$ have the same true utilitarian welfare, $0.625$, so its regret is zero.
\end{example}

\begin{table}[t]
    \centering
    \small
    \begin{tabular}{@{}ccccc@{}}
        \toprule
                      & \multicolumn{2}{c}{True}  & \multicolumn{2}{c}{Simulated}                                         \\
        \cmidrule(lr){2-3}\cmidrule(l){4-5}
        $(a_1,a_2)$   & $(W_A,W_B)$               & $\min$                        & $(\hat W_A,\hat W_B)$ & $\min$        \\
        \midrule
        $(1,1)$       & $(0.50,0.75)$             & \textbf{0.50}                 & $(0.50,0.45)$         & 0.45          \\
        $(1,0)$       & $(1.00,0.25)$             & 0.25                          & $(1.00,0.55)$         & \textbf{0.55} \\
        $(0,1)$       & $(0.00,0.75)$             & 0.00                          & $(0.00,0.45)$         & 0.00          \\
        $(0,0)$       & $(0.50,0.25)$             & 0.25                          & $(0.50,0.55)$         & 0.50          \\
        \bottomrule
    \end{tabular}
    \caption{Example~\ref{ex:toy}. The package that is best for the worst-off group in simulation, $(1,0)$, is not the one that is best in truth, $(1,1)$.}
    \label{tab:toy}
\end{table}

\begin{proposition}[Marginal calibration is not enough]\label{prop:marginal}
    Suppose uncertainty sets for the targets' stances are only guaranteed to cover a fraction $1-\alpha$ of the target organisations overall. If a group $g$ contains at most a fraction $\alpha$ of them, the guarantee is compatible with no organisation of $g$ being covered, and a lower bound on $\min_g W_g(a)$ computed from the sets can then exceed its true value.
\end{proposition}

It follows that a certificate for max-min or Nash welfare needs calibration within each group.

\begin{proposition}[Package-independent pessimism is not enough]\label{prop:pess}
    Let $L_g(a)=\hat W_g(a)-\kappa_g$ with penalties $\kappa_g\ge0$ that do not depend on $a$. (i)~For $p=1$, $\arg\max_aM_1(L(a))=\arg\max_a\hat\cW_1(a)$. (ii)~For $p\in\{1,-\infty\}$, if $\hat W_g(a)>\hat W_g(a')$ for every $g$, then $M_p(L(a))>M_p(L(a'))$ for all such penalties. (iii)~For $p=-\infty$ there are instances in which the plug-in design is a true optimum and the maximiser of $M_p(L(a))$ has strictly lower true welfare.
\end{proposition}

In words, part~(ii) says that a package which the simulator ranks below another in every group is never selected, whatever the penalties. In Example~\ref{ex:toy} the true optimum $(1,1)$ is such a package. Penalties shift the balance between groups but cannot change how the simulator orders packages within a group; when the misread group is the binding one, a larger $\kappa_g$ makes the optimiser work harder to satisfy the preference that the simulator attributes to it, which is how part~(iii) arises (see also Section~\ref{sec:stress}). Only a correction that depends on the package can restore the ordering.

We therefore evaluate a simulator at the package it leads an optimiser to select, by the error $|\Delta(\hat a)|$ and regret $R(\hat a)$ of its plug-in design, alongside cell-level accuracy.

\subsection{Rectify}
\label{sec:rectify}

Because true and simulated utilities are both affine in $a$, so is the residual $\hat u_i(a)-u_i(a)$, which is observed for pilot organisations. Let $\bar r_g(a)=\frac{1}{n_g}\sum_{i\in\cP_g}\bigl(\hat u_i(a)-u_i(a)\bigr)$ be its pilot mean in group $g$: an intercept and one coefficient per proposal. The \emph{rectified} group welfare is
\begin{equation}\label{eq:rectified}
    \tilde W_g(a)=\frac{1}{N_g}\Bigl[\sum_{i\in\cP_g}u_i(a)+\sum_{i\in\cT_g}\hat u_i(a)-m_g\,\bar r_g(a)\Bigr].
\end{equation}
It removes the simulator's average error in group $g$, proposal by proposal. For each fixed $a$, $\tilde W_g(a)$ is an unbiased estimate of $W_g(a)$ over the draw of the pilot, a prediction-powered estimate~\cite{Angelopoulos2023Prediction}, and it remains affine in $a$. GUARD selects
\begin{equation}\label{eq:decision}
    \hat a\in\arg\max_a\tilde\cW_p(a),\quad \tilde\cW_p(a)=M_p\bigl(\tilde W_1(a),\dots,\tilde W_G(a)\bigr).
\end{equation}
Unlike the penalties of Proposition~\ref{prop:pess}, the correction $\bar r_g(a)$ depends on the package, so it can reverse a misread preference: in Example~\ref{ex:toy} a pilot from group $B$ reveals the residual on proposal~2, and the rectified design is $(1,1)$.

\emph{GUARD-$\lambda$} weights the correction: $\tilde W^{\lambda}_g=(1-\lambda_g)\,\bar u^{\cP}_g+\lambda_g\tilde W_g$, where $\bar u^{\cP}_g(a)$ is the pilot's mean utility and $\lambda_g\in[0,1]$ the pilot's slope of true on simulated coefficients $d_i$ (one intercept per proposal). It is the pilot alone at $\lambda_g=0$ and GUARD at $\lambda_g=1$: a regression estimator, tuned as in PPI++~\cite{Angelopoulos2023PPI}, whose estimated weight costs exact unbiasedness (Appendix~\ref{sec:lambda}).

\subsection{Certify}
\label{sec:certify}

\paragraph{Base sets.}
For each cell $(i,q)$ the simulator provides a \emph{base set} $\cB_{iq}\subseteq\cS$ (in our main configuration, the single most probable class under $\hpi_{iq}$) with support range $\sigma^-_{iq}=\min_{s\in\cB_{iq}}\sigma(s)$ and $\sigma^+_{iq}=\max_{s\in\cB_{iq}}\sigma(s)$. If the true support lies in $[\sigma^-_{iq},\sigma^+_{iq}]$, then $\phi(s_{iq},x)$ lies between $x\sigma^-_{iq}+(1-x)(1-\sigma^+_{iq})$ and $x\sigma^+_{iq}+(1-x)(1-\sigma^-_{iq})$. Averaging these two expressions over $\cQ_i$ as in~\eqref{eq:welfare} gives \emph{base-set utilities} $\lu_i(a)\le\uu_i(a)$, affine in $a$. A cell is \emph{missed} if $\sigma(s_{iq})\notin[\sigma^-_{iq},\sigma^+_{iq}]$, and the \emph{mis-set mass} of organisation $i$ is
\begin{equation}\label{eq:missmass}
    S_i=\frac{1}{|\cQ_i|}\sum_{q\in\cQ_i}\max\bigl(\sigma^-_{iq},\,1-\sigma^+_{iq}\bigr)\,\mathbf{1}\bigl[(i,q)\text{ missed}\bigr].
\end{equation}

\begin{lemma}[Sandwich]\label{lem:sandwich}
    For every organisation $i$ and every package $a$, $\lu_i(a)-S_i\le u_i(a)\le\uu_i(a)+S_i$.
\end{lemma}

\begin{proof}[Proof idea]
    A covered cell lies between its two base-set values; on a missed cell $0\le\phi\le1$, so $\phi$ misses either value by at most $\max(\sigma^-_{iq},1-\sigma^+_{iq})$.
\end{proof}

\paragraph{Finite-population bound.}
The numbers $\{S_i\}_{i\in\cI_g}$ form a fixed finite population, and the pilot observes a random sample of them. From the pilot values we compute an upper confidence bound $\hat\mu^+_g$ at level $1-\delta_g$ for the group mean of $S_i$, using a betting confidence sequence for sampling without replacement~\cite{WaudbySmith2020Confidence}. With probability at least $1-\delta_g$ the total mis-set mass of the targets is then at most
\begin{equation}\label{eq:tau}
    \tau_g=N_g\,\hat\mu^+_g-\sum_{i\in\cP_g}S_i .
\end{equation}

\paragraph{Uniform bounds.}
Define, with $(z)_+=\max(z,0)$,
\begin{align}
    L_g(a) & =\frac{1}{N_g}\Bigl[\sum_{i\in\cP_g}u_i(a)+\Bigl(\sum_{i\in\cT_g}\lu_i(a)-\tau_g\Bigr)_{\!+}\Bigr],\label{eq:L}         \\
    U_g(a) & =\frac{1}{N_g}\Bigl[\sum_{i\in\cP_g}u_i(a)+\min\Bigl(\sum_{i\in\cT_g}\uu_i(a)+\tau_g,\;m_g\Bigr)\Bigr].\label{eq:U}
\end{align}
The clip in~\eqref{eq:L} and the cap in~\eqref{eq:U} use $0\le u_i\le1$: a group's welfare is never below what its pilot organisations contribute.

\begin{theorem}[Uniform validity]\label{thm:uniform}
    Suppose each $\cP_g$ is a simple random sample without replacement from $\cI_g$ and the base sets do not depend on the pilot. Then, with probability at least $1-\sum_g\delta_g$, $L_g(a)\le W_g(a)\le U_g(a)$ holds for all groups $g$ and all packages $a$ simultaneously. On this event, $\cW_p(\hat a)\ge\cL_p(\hat a):=M_p\bigl(L_1(\hat a),\dots,L_G(\hat a)\bigr)$ for every $p$ and every package $\hat a$, however it was selected.
\end{theorem}

\begin{proof}[Proof idea]
    Sum Lemma~\ref{lem:sandwich} over the targets and add the pilot's exact utilities. The only random quantity is $\tau_g$, and $S_i$ does not depend on $a$, so one event per group covers all $2^Q$ packages. A union bound over groups and the monotonicity of $M_p$ complete the argument.
\end{proof}

GUARD reports the certificate $\cL_p(\hat a)$ with $\delta=\sum_g\delta_g$. Theorem~\ref{thm:uniform} decouples the decision from its certification: the rule can be designed for decision quality, as in~\eqref{eq:decision}, and the certificate stays valid although the same pilot selected $\hat a$.

\subsection{Guarantees, Variants and Computation}
\label{sec:properties}

\begin{algorithm}[tb]
    \caption{GUARD (rectify-then-certify)}
    \label{alg:guard}
    \textbf{Input}: simulator $\{\hpi_{iq}\}$; stratified random pilot $\{\cP_g\}$; objective $p$; levels $\{\delta_g\}$; base-set rule\\
    \textbf{Output}: package $\hat a$, certificate $\cL_p(\hat a)$
    \begin{algorithmic}[1]
        \FOR{each group $g$}
        \STATE $\bar r_g(a)\leftarrow$ pilot mean of $\hat u_i(a)-u_i(a)$ \hfill\COMMENT{rectify}
        \STATE $\tilde W_g(a)\leftarrow$ Eq.~\eqref{eq:rectified}
        \ENDFOR
        \STATE $\hat a\leftarrow\arg\max_aM_p\bigl(\tilde W_1(a),\dots,\tilde W_G(a)\bigr)$ \hfill\COMMENT{decide}
        \FOR{each group $g$}
        \STATE $\tau_g\leftarrow$ Eq.~\eqref{eq:tau} from $\{S_i\}_{i\in\cP_g}$ at level $1-\delta_g$ \hfill\COMMENT{certify}
        \STATE $L_g(a)\leftarrow$ Eq.~\eqref{eq:L}
        \ENDFOR
        \STATE \textbf{return} $\hat a$, $\cL_p(\hat a)=M_p\bigl(L_1(\hat a),\dots,L_G(\hat a)\bigr)$
    \end{algorithmic}
\end{algorithm}

$\tilde W_g$ is affine in $a$, and so are $L_g$ and $U_g$ before clipping. Hence for $p=1$ the optimal package is found proposal by proposal in closed form, for $p=-\infty$ it solves a mixed-integer linear program with $Q$ binary variables, and for small $Q$ all $2^Q$ packages can be scored with one matrix product.

Maximising the certificate itself, $\hat a^{\mathrm{pess}}\in\arg\max_a\cL_p(a)$ (\emph{GUARD-pess}), carries a regret guarantee as in pessimistic learning~\cite{Jin2021Pessimism}: on the event of Theorem~\ref{thm:uniform} and for $p\in\{1,-\infty\}$, $R(\hat a^{\mathrm{pess}})\le\max_g\bigl[U_g(a^\star)-L_g(a^\star)\bigr]$.
For the rectified rule~\eqref{eq:decision}, let $\bar r^{\star}_g(a)$ be the mean residual over all of $\cI_g$. Then $\tilde W_g(a)-W_g(a)=\bar r^{\star}_g(a)-\bar r_g(a)$, and for $p\in\{1,-\infty\}$ and every pilot $R(\hat a)\le2\max_g\max_a|\bar r^{\star}_g(a)-\bar r_g(a)|$ (Proposition~\ref{prop:rectregret} in Appendix~\ref{sec:proofs}). A residual common to a group's organisations thus cancels; only the dispersion of the simulator's error within groups costs welfare. Note that this bound involves unobserved stances, so it cannot serve as a certificate.

\paragraph{Variants.}
\emph{GUARD-cons} revises proposals only if a simultaneous lower confidence bound on the welfare gain over the draft is positive~\cite{Thomas2015High}. \emph{GUARD-pooled} calibrates one bound on the total mis-set mass and shares it out by group size, probing Proposition~\ref{prop:marginal}. \emph{GUARD-split} selects the package with half of each group's pilot and, with the other half, bounds the welfare of that package alone, without base sets or a worst case per cell (Proposition~\ref{prop:split} in Appendix~\ref{sec:split}).

\section{Experiments}
\label{sec:experiments}

We ask how well LLM personas reproduce organisations' stances (RQ1), what happens when a package is optimised against them (RQ2), and whether a small pilot can repair and certify the design (RQ3). Appendix~\ref{sec:impl} gives implementation details and Appendix~\ref{sec:more} additional results.
The code is AI-written (Use of AI).

\subsection{Setup}
\label{sec:setup}

\paragraph{Testbed.}
ED~SR1 is the exposure draft on climate-related financial disclosures that the Australian Accounting Standards Board issued in October 2023~\cite{AASB2023Exposure}. Our data hold 107 of the 113 comment letters that the Board published (it received 117~\cite{AASB2024Due}); for each organisation and consultation question the Board's staff recorded one of six stances (agree, qualified agree, mixed, qualified disagree, alternative proposal, disagree) or no response.
We study the $Q=18$ proposals specific to the Australian draft on which the Board later decided item by item, mostly by reverting to the international baseline~\cite{AASB2024Due}; they span 19 questions, two of which concern the same proposal. The $N=100$ organisations that address at least one of these questions give 1{,}177 stance cells and fall into $G=4$ groups: preparers (38), public sector, academia and civil society (27), assurance and advisory firms (20) and investors (15).
The support map is $1$, $0.75$, $0.5$, $0.25$, $0.25$, $0$ in the order above, and all $2^{18}$ packages are scored exactly.
The groups disagree: on the most contested proposal, mean support is 0.85 among preparers and 0.22 among investors.
The draft has utilitarian welfare 0.628, and its worst-off group, investors, obtains 0.549. The utilitarian and Nash optimum revises three proposals (0.667); the max-min optimum revises four and raises the worst-off group to 0.647.

\paragraph{Simulators.}
A \emph{persona} simulator prompts an LLM with the consultation context, the proposal and the question, and a description of the respondent: its name and a description of its stakeholder type (\emph{named}), or the type description alone (\emph{anonymous}; nine types). The model is told that the respondent answered and returns a probability for each of the six stances, with the options in random order~\cite{DominguezOlmedo2024Questioning}. $\hpi_{iq}$ is the reply at temperature~0; five further replies at temperature~0.7 serve as ensemble members. \emph{Few-shot} personas also see how one exemplar organisation per group answered the same question; the four exemplars leave the population, and these personas are evaluated on the other 96 organisations.
We use Llama-3.1-8B-Instruct, run locally with 4-bit quantisation, whose training data end in December 2023, before the letters were published (comments closed on 1~March 2024), and gpt-6-luna, whose stated knowledge cut-off is May 2026; both were queried between 21 November and 5 December 2026. \emph{Ensemble} averages the four persona distributions. As references that use real stances we include the overall stance distribution applied to every cell (\emph{marginal}) and a \emph{type prior}: stance frequencies per group and question with shrinkage, cross-fitted for RQ1--2 and fitted on half of the pilot for RQ3. \emph{Uniform} is chance.

\paragraph{Decision rules.}
Besides the draft and the oracle $a^\star$ we compare the simulator plug-in; \emph{Ensemble-LCB}, which maximises the mean minus one standard deviation of group welfare across ensemble members~\cite{Coste2024Ensembles}; \emph{HedgeTune}, which chooses the search budget $J$ on the pilot~\cite{Khalaf2025Inference}; \emph{pilot only}, which maximises the power mean of the pilot's mean utilities; \emph{pilot\,+\,simulator plug-in}, which uses the truth for the pilot and the unrectified simulator for targets; and GUARD with its variants.

\paragraph{Protocol.}
Pilot fractions are $\rho\in\{0.2,0.3,0.4,0.5\}$ (3 to 19 organisations per group), with 500 pilots each; $\delta=0.1$ is split equally, base sets are top-1 and the bound is the betting bound. We report means over pilots and paired Wilcoxon tests with Holm correction. No rule sees target stances.

\subsection{RQ1: Simulator Validity}
\label{sec:rq1}

\begin{table}[t]
    \centering
    \small
    \setlength{\tabcolsep}{3pt}
    \begin{tabular}{@{}lccccccc@{}}
        \toprule
                   &      &       & \multicolumn{4}{c}{Error on group welfare} &                                           \\
        \cmidrule(lr){4-7}
        Simulator  & Acc. & Brier & Prep.                                      & Pub.        & Ass.        & Inv.        & Regret \\
        \midrule
        Llama (n)  & .274 & .850  & ${-}.230$                                  & ${-}.055$   & ${-}.017$   & ${+}.082$   & .129   \\
        Llama (a)  & .272 & .839  & ${-}.206$                                  & ${-}.059$   & ${-}.042$   & ${+}.079$   & .061   \\
        GPT (n)    & .264 & .868  & ${-}.117$                                  & ${+}.050$   & ${+}.051$   & ${+}.127$   & .098   \\
        GPT (a)    & .259 & .836  & ${-}.142$                                  & ${+}.034$   & ${+}.035$   & ${+}.117$   & .098   \\
        Ensemble   & .309 & .791  & ${-}.174$                                  & ${-}.007$   & ${+}.006$   & ${+}.101$   & .098   \\
        \midrule
        Llama (f)  & .369 & .828  & ${-}.093$                                  & ${+}.019$   & ${+}.014$   & ${+}.026$   & .083   \\
        GPT (f)    & .385 & .789  & ${-}.032$                                  & ${+}.042$   & ${+}.062$   & ${+}.001$   & .083   \\
        \midrule
        Type prior & .600 & .539  & ${-}.005$                                  & ${+}.032$   & ${-}.026$   & ${+}.015$   & .030   \\
        Marginal   & .547 & .600  & ${-}.090$                                  & ${+}.071$   & ${+}.054$   & ${+}.117$   & .098   \\
        \bottomrule
    \end{tabular}
    \caption{Simulator validity: six-class accuracy, Brier score, error on group welfare $\varepsilon_g(a^{\ED})$ (preparers; public sector etc.; assurance and advisory; investors), regret of the max-min plug-in design. (n) named, (a) anonymous, (f) few-shot, on the 96 organisations that are not exemplars; GPT: gpt-6-luna. The last two rows use real stances.}
    \label{tab:sim}
\end{table}

Table~\ref{tab:sim} reports cell-level validity and its consequences. Zero-shot personas identify the stance in 26--27\% of cells, against 55\% for the marginal reference and 17\% for chance, and their Brier scores (0.84--0.87) do not beat chance (0.83). gpt-6-luna predicts \emph{qualified agree} for 75--79\% of cells and \emph{disagree} for almost none, although 28\% of real stances are \emph{disagree}. Few-shot personas reach 37--39\%, still below the marginal reference, and predict \emph{disagree} for 10--11\% of cells.

The structure of the error matters more than its size. The four zero-shot personas underestimate the welfare of preparers under the draft (by 0.12--0.23) and overestimate that of investors (by 0.08--0.13): they flatten the largest disagreement in the data. For each, the eight (group, proposal) pairs whose support is most overestimated (by 0.30--0.56) all lie on four proposals, each revised by a true optimum.

The organisation's name does not help. Named and anonymous personas differ by at most 0.006 in accuracy and the two models, per variant, by at most 0.014 (McNemar $p\ge0.42$), so we find no sign that the newer model recalls the letters.
Accuracy guides decisions imperfectly: across eight simulators (Appendix~\ref{sec:impl}) its rank correlation with plug-in regret is $r_s=-0.70$ to $-0.73$, and four rows of Table~\ref{tab:sim} with accuracy from 0.26 to 0.55 lead to the same package.

\subsection{RQ2: Overestimation and Illusory Fairness}
\label{sec:rq2}

\paragraph{Plug-in designs.}
For both gpt-6-luna personas and for the ensemble, the plug-in design is the unchanged draft under every objective. Under max-min welfare this design appears to give the worst-off group 0.61--0.64 (0.58 for the ensemble), whereas investors obtain 0.549, so $\IFidx$ is $0.064$--$0.090$ ($0.033$ for the ensemble) and the regret is 0.098. The Llama personas do revise proposals, but mostly the wrong ones: the max-min design of the named persona has true welfare 0.518, below the draft. In 14 of the 15 simulator--objective combinations the truly worst-off group at the plug-in design is the one the simulator overestimates most, and in all 14 it is investors. Few-shot personas shift the misreading: their max-min designs revise four proposals, the worst-off group is the public-sector one, overestimated by 0.07--0.08, and $\IFidx$ is $0.050$--$0.080$.

\begin{figure*}[t]
    \centering
    \includegraphics[width=\textwidth]{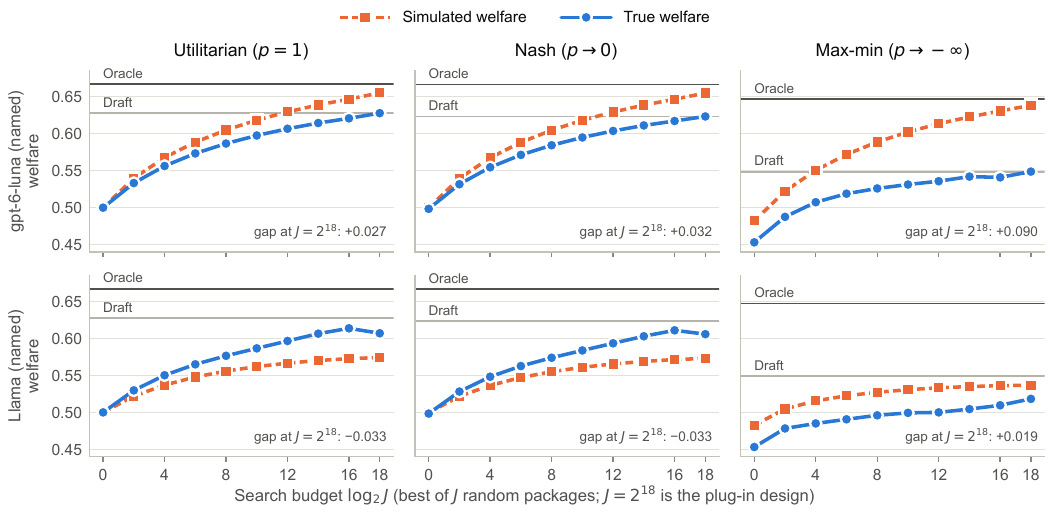}
    \caption{Optimisation pressure. Simulated (dashed) and true (solid) welfare of the best-of-$J$ design against the search budget $\log_2J$, by objective (columns) and simulator (rows). Horizontal lines mark the true welfare of the draft and of the oracle. The gap at $J=2^{18}$ is the overestimate $\Delta(\hat a)$ of the plug-in design.}
    \label{fig:pressure}
\end{figure*}

\paragraph{Optimisation pressure.}
Figure~\ref{fig:pressure} varies the search budget $J$. True welfare rises with $J$, and the rise-then-fall pattern reported for reward models~\cite{Gao2023Scaling} barely appears: the normalised drop from the best point~\cite{Karwowski2024Goodhart} is at most 0.02. The overestimate does grow, but only where Proposition~\ref{prop:gap} predicts. Under max-min welfare even a random package ($J=1$) is overestimated by about 0.03: the bias exists before any search. Selection adds 0.035--0.061 for the gpt-6-luna personas (to 0.064--0.090) and nothing for the Llama personas; under utilitarian welfare the overestimate is below 0.03 for gpt-6-luna and negative for Llama.

\subsection{RQ3: Rectify and Certify}
\label{sec:rq3}

\begin{table}[t]
    \centering
    \small
    \setlength{\tabcolsep}{3.5pt}
    \begin{tabular}{@{}lcccccc@{}}
        \toprule
                             & \multicolumn{3}{c}{GPT (n)} & \multicolumn{3}{c}{Llama (n)}                             \\
        \cmidrule(lr){2-4}\cmidrule(l){5-7}
        Rule \hfill $\rho=$  & 0.2                         & 0.3                           & 0.5  & 0.2  & 0.3  & 0.5  \\
        \midrule
        Simulator plug-in    & .549                        & .549                          & .549 & .518 & .518 & .518 \\
        Ensemble-LCB         & .549                        & .549                          & .549 & .507 & .507 & .507 \\
        HedgeTune            & .535                        & .542                          & .546 & .505 & .508 & .515 \\
        Pilot + sim. plug-in & .563                        & .582                          & .620 & .557 & .572 & .612 \\
        Pilot only           & .599                        & .609                          & .620 & .599 & .609 & .620 \\
        \midrule
        GUARD-pess           & .595                        & .608                          & .620 & .595 & .608 & .620 \\
        GUARD                & .601                        & .610                          & .622 & .597 & .607 & .621 \\
        GUARD-$\lambda$      & .601                        & .611                          & .621 & .601 & .609 & .621 \\
        \midrule
        Oracle               & .647                        & .647                          & .647 & .647 & .647 & .647 \\
        \midrule
        Certificate of GUARD & .126                        & .180                          & .328 & .126 & .180 & .327 \\
        \bottomrule
    \end{tabular}
    \caption{True max-min welfare of each decision rule (mean over 500 pilots; standard errors at most .002) for two simulators and three fractions $\rho$; last row: GUARD's certificate $\cL_{-\infty}(\hat a)$. The draft obtains .549. Ensemble-LCB uses the five sampled replies of one model.}
    \label{tab:rules}
\end{table}

\paragraph{Decisions.}
Table~\ref{tab:rules} reports true max-min welfare. First, rules that trust the simulator do not improve on the draft: the plug-in, Ensemble-LCB and HedgeTune stay at or below 0.549, and the conservative GUARD-cons never leaves the draft (0.549). Second, adding pilot responses without rectifying helps only slowly: pilot\,+\,simulator plug-in is worse than ignoring the simulator altogether for $\rho\le0.4$. Third, GUARD and GUARD-$\lambda$ are on par with pilot only (differences of at most 0.004) and better than the plug-in, Ensemble-LCB, HedgeTune and GUARD-cons at every $\rho$, and than pilot\,+\,simulator plug-in for $\rho\le0.4$ (Holm-adjusted $p<0.001$). With 20--30\% of each group in the pilot GUARD recovers 49--62\% of the oracle's gain over the draft. Rectification thus makes a misleading simulator harmless, but here the zero-shot personas add nothing to the pilot.
Utilitarian and Nash welfare show the same ordering with smaller gaps.
The tie has a reason. Rectification can use only what a simulator knows about differences \emph{within} groups (Section~\ref{sec:properties}), and zero-shot personas know little: the within-group correlation of their simulated with the true support (median over questions) is $-0.20$ to $0.18$, against 0.95--0.97 for an accurate synthetic simulator. The tuned weight guards against the resulting noise: across a second set of eight simulators (Table~\ref{tab:lambda}) GUARD loses up to 0.021 to pilot only (0.013 with the type prior) and GUARD-$\lambda$ at most 0.003; three of its 32 differences are significantly negative ($p=0.03$--$0.04$).
Ensembling does not help: the plug-in design of the ensemble is again the draft, and penalising by its dispersion or taking the member-wise worst case yields 0.569 and 0.572.
Few-shot personas keep this ordering under max-min welfare (GUARD-$\lambda$ within 0.003 of pilot only, 0.03--0.05 above the plug-in). Elsewhere the few-shot gpt-6-luna persona differs: under utilitarian and Nash welfare the best rule that trusts it is up to 0.016 above GUARD-$\lambda$, and with reasoning switched on its max-min plug-in design is one proposal from the optimum and 0.003--0.026 above GUARD-$\lambda$ (Table~\ref{tab:trust}). Rectification is insurance, not profit.

\paragraph{Certificates.}
The bounds of Theorem~\ref{thm:uniform} held for all groups and all $2^{18}$ packages in every one of the 8{,}000 pilots, for the betting, Hoeffding--Serfling and counting (Appendix~\ref{sec:rules}) bounds alike.
They are, however, uninformative at this scale. The clip in~\eqref{eq:L} is almost always active, so the certificate reduces to the utility of the pilot organisations themselves, with every target counted as zero: 0.13 at $\rho=0.2$ and 0.33 at $\rho=0.5$, against a true value of 0.60--0.62. In this regime it holds for any pilot, so its empirical coverage of 100\% carries no information. GUARD-split certifies no more (0.12 and 0.33) with one to nine organisations per group left to certify, and its package is 0.011--0.020 worse than GUARD's. Nor is an ensemble's dispersion a substitute for calibration: the bound implied by five sampled replies of gpt-6-luna is 0.637 at the plug-in package (true value 0.549).

\subsection{Stress Tests and Sensitivity}
\label{sec:stress}

\begin{figure}[!t]
    \centering
    \includegraphics[width=\linewidth]{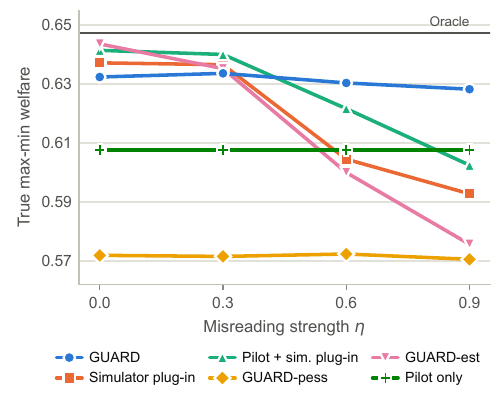}
    \caption{Synthetic structured misreading. True max-min welfare of each decision rule as the misreading strength $\eta$ grows (investors misread, $\rho=0.3$).}
    \label{fig:synthetic}
\end{figure}

\paragraph{Synthetic misreading.}
To control the simulator's error we corrupt the true stances. Independent label noise in 10\% or 30\% of cells gives no overestimate ($-0.008$ to $-0.043$).
A \emph{structured misreading} makes one group's stances on its four least-supported proposals read \emph{agree} with probability $\eta$. We misread investors ($\rho=0.3$; Figure~\ref{fig:synthetic}). The simulator is otherwise accurate, so at $\eta=0$ the plug-in (0.637) beats pilot only (0.608) and GUARD is close (0.632). As $\eta$ grows to 0.9 the plug-in falls to 0.593 and pilot\,+\,simulator plug-in to 0.602, whereas GUARD stays at 0.628 (GUARD-$\lambda$: 0.629).
Nor does pessimism help: GUARD-pess is at 0.57 for every $\eta$, and without its confidence margin (GUARD-est, Appendix~\ref{sec:rules}) it declines from 0.644 to 0.576, below the plug-in (Proposition~\ref{prop:pess}).
Calibrating the mis-set mass across groups instead of within them gives a much tighter certificate (0.48--0.60 against 0.17--0.36) but loses the guarantee of Theorem~\ref{thm:uniform}: when investors are misread with $\eta\ge0.6$, the pooled bounds hold for all packages in only 0--54\% of pilots, against 100\% for the group-conditional bounds, as Proposition~\ref{prop:marginal} anticipates (the pooled certificate of the \emph{selected} package still held in at least 96\%).
Even with this accurate simulator the group-conditional certificate is no tighter than on the consultation data (0.17--0.18 at $\rho=0.3$), because the groups are so small.

\paragraph{Sensitivity.}
With the Llama named persona and $\rho=0.3$ we vary the support map, the grouping, the group weights, the base set and the pilot design (tilted pilots). GUARD's max-min regret stays within 0.025--0.045, against 0.115--0.152 for the plug-in.
Giving the persona the organisation's answers to questions outside the 18 proposals raises gpt-6-luna's accuracy by 0.08 but leaves its plug-in design at the draft. Rectified, it is slightly above pilot only for $\rho\le0.3$ (GUARD-$\lambda$: by 0.0065 at $\rho=0.2$, $p<0.001$) and has the highest within-group correlation of the consultation's LLM simulators (0.19--0.35); with Llama, GUARD is 0.006--0.007 below.

\subsection{A Second Testbed with Large Groups}
\label{sec:survey}

To study large groups we turn to the 2024 Cooperative Election Study~\cite{Ansolabehere2025Cooperative}, a US survey: a package adopts or rejects each of 18 policy proposals that respondents support or oppose, and six groups (party identification by race) hold 300 random respondents each. Personas list 13 characteristics of the respondent, and pilots hold 10--50\% of each group (details: Appendix~\ref{sec:ces}).

gpt-6-luna identifies 74\% of answers, above the type prior (71\%), and Llama 62\%. Illusory fairness recurs with the weaker simulator: Llama's max-min plug-in design promises the worst-off group, the one it overestimates most, 0.588 and delivers 0.438 (optimum: 0.567); gpt-6-luna's design is one proposal from the optimum (0.543). Pilot only reaches 0.555 with 30 respondents per group, and GUARD and GUARD-$\lambda$ differ from it by at most 0.001: gpt-6-luna's within-group correlation (0.16--0.51) cuts the variance of the pilot's estimates by only 3--27\%, too little for a nearly optimal pilot, and rectification spares the 0.12 that trusting Llama costs.

The uniform certificate is 0.17--0.50 below true welfare, as wrong base sets are charged their worst case. GUARD-split's certificate is 0.07--0.09 below it with 90 pilot respondents per group, 0.03--0.05 with 150, and its package 0.003--0.007 below GUARD's; every certificate held. Enlarging the consultation's groups with copies gives the same picture (Table~\ref{tab:amplification}): uniform certificates need large groups \emph{and} accurate base sets, single-package ones only large groups.

\section{Discussion and Limitations}
\label{sec:discussion}

\paragraph{What the results mean.}
The simulators' errors are not noise: they compress the disagreement between stakeholder groups, and an egalitarian objective turns that compression into a design that looks balanced while the most overestimated group remains the worst off. For a body that runs a consultation this means not optimising against simulated stakeholders alone, least of all for an egalitarian objective. Trusting a simulator gained up to 0.03 with one and lost 0.12 with another, and which case holds is unknown without real responses; a stratified random pilot with tuned rectification insures against the loss (at worst 0.004 below the pilot alone) and forgoes the gain. An informative certificate takes a few hundred respondents per group and covers the selected package only; pooling gives up the guarantee. These findings support treating simulation as analysis before a consultation, never as a substitute for submissions~\cite{Nayak2026Appearing}.

\paragraph{Limitations.}
We study one consultation, through its comment letters only (letters and survey responses diverged on three matters~\cite{AASB2024Due}), and one survey of individuals, whose published aggregates the newer model may have seen. We condition on which questions each organisation addressed; participation is selective, and a use before any response would have to predict it. Stances are staff labels mapped to utilities by a fixed support map, the action is binary, and groups are assigned by rules on organisation names, nine borderline cases checked by hand. The guarantee assumes a simple random pilot within each group; tilted pilots lowered GUARD's welfare by at most 0.008, but real pilots may deviate more.
The Board itself revised 15 of the 18 proposals (utilitarian welfare 0.416), because alignment with the international baseline weighed heavily~\cite{AASB2024Due}; we evaluate the practice of predicting support by simulation, not that decision.
We test two models with simple personas, and the leakage controls cannot exclude memorisation.

\section{Conclusion}
\label{sec:conclusion}

Optimising a policy package against LLM-simulated stakeholders overstates welfare by the simulator's error at the selected package, and egalitarian objectives make that error the error of the worst-modelled group. On a real consultation, zero-shot personas misread stances in a way structured by group and proposal; the designs look fair but are not, neither ensembles nor few-shot prompts remove the gap, and it recurs on a national survey. GUARD's pilot-based rectification is insurance: with a tuned weight it costs at most 0.004 where the simulator adds nothing and spares up to 0.12 where it misleads, but forgoes the gains of a simulator that ranks packages well. Its certificates need a few hundred respondents per group, where a sample-split bound came within 0.03--0.09 of true welfare. Future work includes rules that learn from the pilot when to trust the simulator, and models of who responds.

\section*{Ethical Statement}

We study simulated stakeholders as an analytic aid before a consultation, not as a replacement for those entitled to take part. The data are public comment letters with stance labels recorded by the regulator's staff, drawn from a public dataset, and anonymised responses to a public survey; neither regulator nor respondents took part.

\section*{Use of AI}

In addition to the LLMs studied as simulators, we used an AI assistant, Claude Code (Anthropic), to write the experiment and analysis code, to draft the statements and proofs of the formal results, to generate tables and verify the reported numbers against the result files, to search the literature and check bibliographic details, and to draft and edit the text of the main paper and the appendix. We ran all experiments ourselves, read the code and the proofs, and checked every reference against the work it cites. The assistant's output was also checked by automated tests of the code, by scripts that recompute the reported numbers from the stored result files, and by numerical checks of the main identities and bounds. We take full responsibility for all content.

\bibliographystyle{named}
\bibliography{references}

\clearpage
\onecolumn
\appendix
\noindent This appendix contains the proofs of all results stated in the main text (Appendix~\ref{sec:proofs}), the details of the implementation that produced the reported numbers (Appendix~\ref{sec:impl}) and additional results (Appendix~\ref{sec:more}).

\section{Proofs}
\label{sec:proofs}

\emph{Use of AI.} The statements and proofs of this section were drafted with an AI tool.

Throughout, $\phi(s,x)=x\,\sigma(s)+(1-x)(1-\sigma(s))\in[0,1]$, $u_i(a)=\frac{1}{|\cQ_i|}\sum_{q\in\cQ_i}\phi(s_{iq},a_{j(q)})$, $W_g(a)=\frac{1}{N_g}\sum_{i\in\cI_g}u_i(a)$ and $\cW_p(a)=M_p(W_1(a),\dots,W_G(a))$ with equal weights. Hatted quantities replace $\phi(s_{iq},x)$ by its expectation under $\hpi_{iq}$. We write $\hat\sigma_{iq}=\sum_{s}\hpi_{iq}(s)\sigma(s)$, so that the simulated cell utility is $x\,\hat\sigma_{iq}+(1-x)(1-\hat\sigma_{iq})$.

\subsection{Proposition 1 and Example 1}

\begin{restated}{Proposition~\ref{prop:gap}}[The gap depends on the objective]
    For every package $a$: (i)~if $p=1$, then $\Delta(a)=\frac1G\sum_g\varepsilon_g(a)$; (ii)~if $p=-\infty$, then $\Delta(a)\le\varepsilon_{g^\dagger}(a)\le\max_g\varepsilon_g(a)$ for every truly worst-off group $g^\dagger\in\arg\min_gW_g(a)$. There are instances in which the max-min plug-in design attains (ii) with equality and has positive regret while, under the same simulator, the utilitarian plug-in design has zero regret.
\end{restated}

\begin{proof}
    (i) $\Delta(a)=\frac1G\sum_g\hat W_g(a)-\frac1G\sum_gW_g(a)=\frac1G\sum_g\varepsilon_g(a)$.

    (ii) Let $g^\dagger$ be any group in $\arg\min_gW_g(a)$. Then
    \[
        \min_g\hat W_g(a)\ \le\ \hat W_{g^\dagger}(a)\ =\ W_{g^\dagger}(a)+\varepsilon_{g^\dagger}(a)\ =\ \min_gW_g(a)+\varepsilon_{g^\dagger}(a)\ \le\ \min_gW_g(a)+\max_g\varepsilon_g(a).
    \]
    The instance is Example~\ref{ex:toy}, verified next.
\end{proof}

\paragraph{Verification of Example~\ref{ex:toy}.}
Every organisation of group $A$ answers both questions with stances \emph{agree} on proposal~1 and \emph{disagree} on proposal~2, so $u_i(a)=\frac12\bigl(a_1+(1-a_2)\bigr)=W_A(a)$. Every organisation of group $B$ has support $\frac12$ on proposal~1 and \emph{agree} on proposal~2, so $W_B(a)=\frac12\bigl(\frac12+a_2\bigr)$. The simulator reproduces $A$ exactly and assigns $B$ expected support $0.4$ on proposal~2, so $\hat W_A=W_A$ and $\hat W_B(a)=\frac12\bigl(\frac12+0.4\,a_2+0.6\,(1-a_2)\bigr)$. This gives Table~\ref{tab:toy}.

\begin{itemize}
    \item \emph{Max-min.} The simulated minima are $0.45$, $0.55$, $0.00$, $0.50$ for $(1,1)$, $(1,0)$, $(0,1)$, $(0,0)$, so the plug-in design is $(1,0)$. Its true minimum is $0.25$ (group $B$), whereas the true optimum $(1,1)$ attains $0.50$. Hence $\Delta(\hat a)=0.55-0.25=0.30$, $\varepsilon_A(\hat a)=0$, $\varepsilon_B(\hat a)=0.30=\max_g\varepsilon_g(\hat a)$: equality in (ii), with regret $0.25$.
    \item \emph{Utilitarian.} The simulated means are $0.475$, $0.775$, $0.225$, $0.525$, so the plug-in design is again $(1,0)$. The true means are $0.625$, $0.625$, $0.375$, $0.375$, so $(1,0)$ is a true optimum and the regret is zero. (The utilitarian overestimate at $(1,0)$ is $0.775-0.625=0.15$; it is the regret, not the overestimate, that vanishes.)
\end{itemize}

\subsection{Proposition 2}

\begin{restated}{Proposition~\ref{prop:marginal}}[Marginal calibration is not enough]
    Suppose uncertainty sets for the targets' stances are only guaranteed to cover a fraction $1-\alpha$ of the target organisations overall. If a group $g$ contains at most a fraction $\alpha$ of them, the guarantee is compatible with no organisation of $g$ being covered, and a lower bound on $\min_gW_g(a)$ computed from the sets can then exceed its true value.
\end{restated}

\begin{proof}
    Let $m=\sum_hm_h$ be the number of targets and suppose $m_g\le\alpha m$. The configuration in which every target outside $g$ is covered and no target in $g$ is covered has overall coverage $1-m_g/m\ge1-\alpha$, so it is compatible with the guarantee.

    For an explicit instance, let the simulator be exact outside group $g$, and let every cell of every target in $g$ have base set $\{\textit{agree}\}$ while its true stance is \emph{disagree}. For the package $a=a^{\ED}=\mathbf 1$, the set-based value of a target in $g$ is $1$ and its true utility is $0$. The lower bound on $W_g(a^{\ED})$ that treats the sets as correct is $\frac{1}{N_g}\bigl[\sum_{i\in\cP_g}u_i(a^{\ED})+m_g\bigr]$, which exceeds the truth $\frac{1}{N_g}\sum_{i\in\cP_g}u_i(a^{\ED})$ by $m_g/N_g$. If the other groups have welfare at least this large, $g$ attains the minimum both in the bound and in truth, and the bound on $\min_gW_g(a^{\ED})$ exceeds its true value by $m_g/N_g$.
\end{proof}

\noindent The same argument applies to calibrating the mis-set mass of Section~\ref{sec:certify} across groups: a valid bound $\tau$ on $\sum_{i\in\cT}S_i$ over all targets does not imply $\sum_{i\in\cT_g}S_i\le\tau\,m_g/m$ for each group, since the mass may be concentrated in one group. This is the construction used by the variant GUARD-pooled.

\subsection{Proposition 3}

\begin{restated}{Proposition~\ref{prop:pess}}[Package-independent pessimism is not enough]
    Let $L_g(a)=\hat W_g(a)-\kappa_g$ with penalties $\kappa_g\ge0$ that do not depend on $a$. (i)~For $p=1$, $\arg\max_aM_1(L(a))=\arg\max_a\hat\cW_1(a)$. (ii)~For $p\in\{1,-\infty\}$, if $\hat W_g(a)>\hat W_g(a')$ for every $g$, then $M_p(L(a))>M_p(L(a'))$ for all such penalties. (iii)~For $p=-\infty$ there are instances in which the plug-in design is a true optimum and the maximiser of $M_p(L(a))$ has strictly lower true welfare.
\end{restated}

\begin{proof}
    (i) $M_1(L(a))=\frac1G\sum_g\bigl(\hat W_g(a)-\kappa_g\bigr)=\hat\cW_1(a)-\frac1G\sum_g\kappa_g$, and the last term does not depend on $a$.

    (ii) $\hat W_g(a)>\hat W_g(a')$ for every $g$ gives $L_g(a)>L_g(a')$ for every $g$. The arithmetic mean and the minimum of a vector increase strictly when every coordinate increases strictly.

    (iii) The instance is given below.
\end{proof}

\paragraph{Example~\ref{ex:toy} continued.}
$\hat W_A(1,0)=1>0.5=\hat W_A(1,1)$ and $\hat W_B(1,0)=0.55>0.45=\hat W_B(1,1)$. By (ii) the true optimum $(1,1)$ is never selected, for any $\kappa_A,\kappa_B\ge0$. The package $(1,0)$ is always a maximiser; when $\kappa_B-\kappa_A\ge0.05$ it ties with $(0,0)$, which does not affect the conclusion.

\paragraph{Scope of the proposition.}
The proposition concerns penalties subtracted from the simulated group welfare. The pessimistic variants used as ablations (GUARD-pess, GUARD-est; Appendix~\ref{sec:rules}) are not exactly of this form: they use the true utilities of the pilot organisations, the utility of the simulator's most probable class instead of the expected utility, and a floor that depends on the package. In Example~\ref{ex:toy}, with half of each group in the pilot, GUARD-pess selects $(1,1)$.

\paragraph{An instance for part (iii).}
There is one proposal and there are two groups of equal size; every organisation addresses the single question. Mean true support for the proposal is $0.6$ in group $A$ and $0.9$ in group $B$ (for instance, 60\% and 90\% of the organisations agree and the others disagree). The simulator is exact for $A$ and assigns $B$ expected support $0.45$. Hence $W_A(a)=\hat W_A(a)=0.4+0.2\,a$, $W_B(a)=0.1+0.8\,a$ and $\hat W_B(a)=0.55-0.1\,a$:
\begin{center}
    \small
    \begin{tabular}{@{}lcccc@{}}
        \toprule
                         & \multicolumn{2}{c}{Simulated}     & \multicolumn{2}{c}{True}           \\
        \cmidrule(lr){2-3}\cmidrule(l){4-5}
                         & $(\hat W_A,\hat W_B)$ & $\min$    & $(W_A,W_B)$           & $\min$     \\
        \midrule
        Retain ($a=1$)   & $(0.60,0.45)$         & $0.45$    & $(0.6,0.9)$           & $0.6$      \\
        Revise ($a=0$)   & $(0.40,0.55)$         & $0.40$    & $(0.4,0.1)$           & $0.1$      \\
        \bottomrule
    \end{tabular}
\end{center}
The max-min plug-in design retains the proposal ($0.45>0.40$), which is the true optimum. Now take $\kappa_A=0$ and $\kappa_B=\kappa$. Then $M_{-\infty}(L(1))=\min(0.60,\,0.45-\kappa)=0.45-\kappa$ and $M_{-\infty}(L(0))=\min(0.40,\,0.55-\kappa)$, and the second exceeds the first whenever $\kappa>0.05$. For every such penalty the penalised rule revises the proposal, and true max-min welfare falls from $0.6$ to $0.1$.

The penalty lowers the floor of the retained proposal, which is the simulated welfare of $B$, by the full $\kappa$, and the floor of the revised one by less: not at all while $\kappa\le0.15$, where that floor is still the welfare of $A$, and by $\kappa-0.15$ beyond. For $\kappa>0.15$, $B$ is the worst-off group under both packages, so the decision follows the preference that the simulator attributes to $B$, and that preference is the misread one. This does not contradict part~(ii): $\hat W_B(0)>\hat W_B(1)$, so neither package dominates the other in simulation. Equal penalties would leave the choice unchanged, because the minimum commutes with a common shift; the instance therefore needs penalties that differ across groups, which is the rule when they are group-wise confidence widths.

\subsection{Rectified estimate}

\begin{lemma}[Unbiasedness of the rectified estimate]\label{lem:unbiased}
    Suppose $\cP_g$ is a simple random sample without replacement of size $n_g$ from $\cI_g$ and the simulator does not depend on the pilot. Then for every fixed package $a$, $\mathbb E\bigl[\tilde W_g(a)\bigr]=W_g(a)$.
\end{lemma}

\begin{proof}
    Let $U=\sum_{i\in\cI_g}u_i(a)$ and $\hat U=\sum_{i\in\cI_g}\hat u_i(a)$. Each organisation belongs to the pilot with probability $n_g/N_g$, so $\mathbb E\sum_{i\in\cP_g}u_i(a)=\frac{n_g}{N_g}U$, $\mathbb E\sum_{i\in\cT_g}\hat u_i(a)=\frac{m_g}{N_g}\hat U$ and $\mathbb E\bigl[m_g\,\bar r_g(a)\bigr]=\frac{m_g}{n_g}\cdot\frac{n_g}{N_g}(\hat U-U)=\frac{m_g}{N_g}(\hat U-U)$. Therefore
    \[
        \mathbb E\bigl[N_g\tilde W_g(a)\bigr]=\tfrac{n_g}{N_g}U+\tfrac{m_g}{N_g}\hat U-\tfrac{m_g}{N_g}(\hat U-U)=U=N_gW_g(a).\qedhere
    \]
\end{proof}

\noindent Unbiasedness holds for each fixed package; it does not hold for the selected package $\hat a$, which is why the certificate does not rely on $\tilde W$.

\subsection{Lemma 1}

Recall that for a cell $(i,q)$ with base set $\cB_{iq}$ we set $\sigma^-_{iq}=\min_{s\in\cB_{iq}}\sigma(s)$, $\sigma^+_{iq}=\max_{s\in\cB_{iq}}\sigma(s)$,
\[
    \ell_{iq}(x)=x\,\sigma^-_{iq}+(1-x)(1-\sigma^+_{iq}),\qquad h_{iq}(x)=x\,\sigma^+_{iq}+(1-x)(1-\sigma^-_{iq}),
\]
$\lu_i(a)=\frac{1}{|\cQ_i|}\sum_{q\in\cQ_i}\ell_{iq}(a_{j(q)})$ and $\uu_i(a)=\frac{1}{|\cQ_i|}\sum_{q\in\cQ_i}h_{iq}(a_{j(q)})$. The cell is \emph{missed} if $\sigma(s_{iq})\notin[\sigma^-_{iq},\sigma^+_{iq}]$, and $S_i=\frac{1}{|\cQ_i|}\sum_{q\in\cQ_i}w_{iq}\mathbf 1[(i,q)\text{ missed}]$ with $w_{iq}=\max(\sigma^-_{iq},1-\sigma^+_{iq})$.

\begin{restated}{Lemma~\ref{lem:sandwich}}[Sandwich]
    For every organisation $i$ and every package $a$, $\lu_i(a)-S_i\le u_i(a)\le\uu_i(a)+S_i$.
\end{restated}

\begin{proof}
    Fix a cell $(i,q)$, write $x=a_{j(q)}$, $\sigma=\sigma(s_{iq})$ and drop the index $iq$.

    \emph{Covered cell} ($\sigma^-\le\sigma\le\sigma^+$). For $x=1$, $\ell=\sigma^-\le\sigma=\phi\le\sigma^+=h$. For $x=0$, $\ell=1-\sigma^+\le1-\sigma=\phi\le1-\sigma^-=h$.

    \emph{Missed cell.} Since $\phi\ge0$ and $\ell(x)\le\max(\ell(0),\ell(1))=\max(1-\sigma^+,\sigma^-)=w$, we have $\phi\ge\ell(x)-w$. Since $\phi\le1$ and $1-h(x)\le1-\min(h(0),h(1))=1-\min(1-\sigma^-,\sigma^+)=w$, we have $\phi\le h(x)+w$.

    In both cases $\ell(x)-w\mathbf 1[\text{missed}]\le\phi\le h(x)+w\mathbf 1[\text{missed}]$. Averaging over $q\in\cQ_i$ gives the claim.
\end{proof}

\noindent The same weight $w_{iq}$ serves both sides because $\phi(s,0)=1-\phi(s,1)$. $S_i\in[0,1]$ depends on the true stances and the base sets but not on the package.

\subsection{Theorem 1}

\begin{restated}{Theorem~\ref{thm:uniform}}[Uniform validity]
    Suppose each $\cP_g$ is a simple random sample without replacement from $\cI_g$ and the base sets do not depend on the pilot. Then, with probability at least $1-\sum_g\delta_g$, $L_g(a)\le W_g(a)\le U_g(a)$ holds for all groups $g$ and all packages $a$ simultaneously. On this event, $\cW_p(\hat a)\ge\cL_p(\hat a):=M_p\bigl(L_1(\hat a),\dots,L_G(\hat a)\bigr)$ for every $p$ and every package $\hat a$, however it was selected.
\end{restated}

\begin{proof}
    Fix a group $g$ and let $\mu_g=\frac{1}{N_g}\sum_{i\in\cI_g}S_i$. Because the base sets do not depend on the pilot, $\{S_i\}_{i\in\cI_g}$ is a fixed population of numbers in $[0,1]$, and $\{S_i\}_{i\in\cP_g}$ is a simple random sample without replacement from it. By the validity of the upper confidence bound, the event $E_g=\{\mu_g\le\hat\mu^+_g\}$ has probability at least $1-\delta_g$. On $E_g$,
    \[
        \sum_{i\in\cT_g}S_i=N_g\mu_g-\sum_{i\in\cP_g}S_i\ \le\ N_g\hat\mu^+_g-\sum_{i\in\cP_g}S_i=\tau_g .
    \]
    For every package $a$, Lemma~\ref{lem:sandwich} summed over the targets then gives
    \[
        \sum_{i\in\cT_g}\lu_i(a)-\tau_g\ \le\ \sum_{i\in\cT_g}u_i(a)\ \le\ \sum_{i\in\cT_g}\uu_i(a)+\tau_g ,
    \]
    and $0\le\sum_{i\in\cT_g}u_i(a)\le m_g$ because utilities lie in $[0,1]$. Adding the exact utilities $\sum_{i\in\cP_g}u_i(a)$ of the pilot and dividing by $N_g$ yields $L_g(a)\le W_g(a)\le U_g(a)$. The event $E_g$ does not involve $a$, so the inequalities hold for all $2^Q$ packages at once.

    By the union bound, $\Pr\bigl(\bigcap_gE_g\bigr)\ge1-\sum_g\delta_g$. On this event let $\hat a$ be any package, possibly chosen using the pilot. Then $L_g(\hat a)\le W_g(\hat a)$ for every $g$, and since $M_p$ is non-decreasing in each coordinate on $[0,1]^G$ for every $p\in[-\infty,1]$, $\cL_p(\hat a)=M_p(L(\hat a))\le M_p(W(\hat a))=\cW_p(\hat a)$.
\end{proof}

\paragraph{Remarks.}
\begin{enumerate}
    \item \emph{The confidence bound.} $\hat\mu^+_g$ is the upper end, at the pilot size $n_g$, of a betting confidence sequence for the mean of a finite population sampled without replacement~\cite{WaudbySmith2020Confidence}; its validity requires the pilot values to be processed in a uniformly random order, which a simple random sample provides. The Hoeffding--Serfling bound~\cite{Bardenet2015Concentration} is $\hat\mu^+_g=\min\bigl\{1,\ \bar S_g+\sqrt{(1-(n_g-1)/N_g)\ln(1/\delta_g)/(2n_g)}\bigr\}$, with $\bar S_g$ the pilot mean.
    \item \emph{One event for both sides.} Because the same $S_i$ controls the lower and the upper side (Lemma~\ref{lem:sandwich}), a one-sided bound at level $\delta_g$ validates $L_g$ and $U_g$ together.
    \item \emph{Clip and cap.} The positive part in $L_g$ and the cap $m_g$ in $U_g$ are deterministic consequences of $u_i\in[0,1]$ and never invalidate the bounds. In the implementation $\tau_g$ is in addition capped at $\sum_{i\in\cT_g}\frac{1}{|\cQ_i|}\sum_{q\in\cQ_i}w_{iq}$, the largest value the targets' mis-set mass can take.
    \item \emph{When the clip is active.} If $\tau_g\ge\sum_{i\in\cT_g}\lu_i(\hat a)$ in every group, the certificate equals
          \[
              M_p\bigl(K_1(\hat a),\dots,K_G(\hat a)\bigr),\qquad K_g(a)=\frac{1}{N_g}\sum_{i\in\cP_g}u_i(a),
          \]
          the utility of the pilot organisations, with every target counted as zero. This quantity is a valid lower bound for every pilot, whatever the sampling design, and involves neither the simulator nor the confidence bound. This is the regime observed on the consultation data (Section~\ref{sec:rq3}).
    \item \emph{Simulators fitted on the pilot.} If the simulator, and hence the base sets, are fitted on pilot data, the assumption of the theorem fails. The implementation then splits the pilot at random: one part fits the simulator and the other calibrates. Conditionally on the fitting part, the calibration part is a simple random sample from the remaining organisations of the group, and the argument applies with that population.
    \item \emph{Fixed choices.} The base-set rule, the split of $\delta$ and the kind of bound must be fixed before the pilot is seen; reporting the best of several certificates would need a further union bound.
    \item \emph{Information assumption.} $\lu_i$, $\uu_i$ and $S_i$ use the set $\cQ_i$ of questions that organisation $i$ addressed, also for targets. The guarantee is conditional on this response pattern.
\end{enumerate}

\subsection{Computation (Proposition 4)}

Section~\ref{sec:properties} states these facts in its text.

\begin{proposition}[Computation]\label{prop:comp}
    $\tilde W_g$ is affine in $a$, and so are $L_g$ and $U_g$ before clipping. Hence for $p=1$ the optimal package is found proposal by proposal in closed form, for $p=-\infty$ it solves a mixed-integer linear program with $Q$ binary variables, and for small $Q$ all $2^Q$ packages can be scored with one matrix product.
\end{proposition}

\begin{proof}
    $\phi(s,x)=(1-\sigma(s))+x\,(2\sigma(s)-1)$, so $u_i(a)=c_i+d_i^\top a$ with $c_i=\frac{1}{|\cQ_i|}\sum_{q\in\cQ_i}(1-\sigma(s_{iq}))$ and $d_{ij}=\frac{1}{|\cQ_i|}\sum_{q\in\cQ_i:\,j(q)=j}(2\sigma(s_{iq})-1)$. The same holds for $\hat u_i$ (with $\hat\sigma_{iq}$ in place of $\sigma(s_{iq})$) and for $\lu_i$ and $\uu_i$, since $\ell_{iq}(x)=(1-\sigma^+_{iq})+x(\sigma^-_{iq}+\sigma^+_{iq}-1)$ and $h_{iq}(x)=(1-\sigma^-_{iq})+x(\sigma^-_{iq}+\sigma^+_{iq}-1)$. $\tilde W_g$ and the unclipped $L_g$, $U_g$ are linear combinations of these functions with coefficients that do not depend on $a$ ($\tau_g$ is a constant).

    Write $\tilde W_g(a)=\tilde c_g+\tilde d_g^\top a$. For $p=1$, $\tilde\cW_1(a)=\frac1G\sum_g\tilde c_g+\sum_ja_j\cdot\frac1G\sum_g\tilde d_{gj}$ is maximised by $a_j=\mathbf 1\bigl[\sum_g\tilde d_{gj}\ge0\bigr]$. For $p=-\infty$, $\max_a\min_g\tilde W_g(a)$ is the program $\max\{t:\ t\le\tilde c_g+\tilde d_g^\top a\ \forall g,\ a\in\{0,1\}^Q\}$. Finally, with $A\in\{0,1\}^{2^Q\times Q}$ listing all packages and $\tilde D=(\tilde d_{gj})$, the matrix $\mathbf 1\tilde c^\top+A\tilde D^\top$ holds the rectified welfare of every group under every package.
\end{proof}

\noindent After clipping, $L_g$ is the maximum of two affine functions, so the closed form and the program above apply to the rectified rule, not to the rule that maximises the clipped certificate. All experiments enumerate the $2^{18}$ packages; ties are broken in favour of the package that retains more proposals.

\subsection{Regret of the pessimistic rule (Theorem 2)}

Section~\ref{sec:properties} states this bound in its text.

\begin{theorem}[Regret of the pessimistic variant]\label{thm:regret}
    On the event of Theorem~\ref{thm:uniform}, for $p\in\{1,-\infty\}$, $R(\hat a^{\mathrm{pess}})\le\max_g\bigl[U_g(a^\star)-L_g(a^\star)\bigr]$.
\end{theorem}

\begin{proof}
    Write $\hat a=\hat a^{\mathrm{pess}}\in\arg\max_a\cL_p(a)$. On the event of Theorem~\ref{thm:uniform},
    \[
        \cW_p(a^\star)-\cW_p(\hat a)\ \le\ \cW_p(a^\star)-\cL_p(\hat a)\ \le\ \cW_p(a^\star)-\cL_p(a^\star)\ \le\ M_p\bigl(U(a^\star)\bigr)-M_p\bigl(L(a^\star)\bigr),
    \]
    using $\cW_p(\hat a)\ge\cL_p(\hat a)$, the optimality of $\hat a$ for $\cL_p$, and $\cW_p(a^\star)\le M_p(U(a^\star))$. For vectors $y\le z$ the arithmetic mean and the minimum satisfy $M_p(z)-M_p(y)\le\max_g(z_g-y_g)$, which gives the claim.
\end{proof}

\noindent The last step of the proof needs $p\in\{1,-\infty\}$; it fails for Nash welfare, where $L=(0,0.9)$ and $U=(0.1,1)$ give $M_0(U)-M_0(L)=\sqrt{0.1}\approx0.32>0.1$. With top-1 base sets $\lu_i=\uu_i$, so before clipping $U_g(a)-L_g(a)=2\tau_g/N_g$ for every package. On the consultation data the bound of Theorem~\ref{thm:regret} evaluates to between 0.50 and 0.81, larger than any possible regret.
The theorem is stated for the rule that maximises $\cL_p$; the rectified rule is treated next.

\subsection{Regret of the rectified rule}

For organisation $i$ and proposal $j$ let
\[
    e_{ij}=\frac{1}{|\cQ_i|}\sum_{q\in\cQ_i:\,j(q)=j}\bigl(\hat\sigma_{iq}-\sigma(s_{iq})\bigr)
\]
be the simulator's error on proposal $j$, weighted as in the utility of $i$ ($e_{ij}=0$ if $i$ did not address $j$). Write $\bar e_{gj}$ for the mean of $e_{ij}$ over $\cI_g$, $\bar e^{\cP}_{gj}$ for its mean over the pilot $\cP_g$, and
\[
    D_g=\sum_{j=1}^{Q}\bigl|\bar e_{gj}-\bar e^{\cP}_{gj}\bigr| .
\]

\begin{proposition}[Regret of the rectified rule]\label{prop:rectregret}
    Let $\hat a\in\arg\max_a\tilde\cW_p(a)$ be the rectified design. (i)~For every pilot, every group $g$ and every package $a$, $\tilde W_g(a)-W_g(a)=\sum_j(2a_j-1)\bigl(\bar e_{gj}-\bar e^{\cP}_{gj}\bigr)$, so that $\max_a|\tilde W_g(a)-W_g(a)|=D_g$. (ii)~For $p\in\{1,-\infty\}$ and every pilot, $R(\hat a)\le2\max_gD_g$. (iii)~If each $\cP_g$ is a simple random sample without replacement of size $n_g$ and the simulator does not depend on the pilot, then with probability at least $1-\delta'$, for all groups simultaneously,
    \[
        D_g\le\sum_{j=1}^{Q}b_{gj}\sqrt{\Bigl(1-\frac{n_g-1}{N_g}\Bigr)\frac{\ln(2GQ/\delta')}{2n_g}},
    \]
    where $b_{gj}$ is the range of $\{e_{ij}\}_{i\in\cI_g}$.
\end{proposition}

\begin{proof}
    (i) For one cell and a decision $x\in\{0,1\}$, the simulated minus the true cell utility is $x\hat\sigma_{iq}+(1-x)(1-\hat\sigma_{iq})-x\sigma(s_{iq})-(1-x)(1-\sigma(s_{iq}))=(2x-1)(\hat\sigma_{iq}-\sigma(s_{iq}))$. Averaging over $q\in\cQ_i$ and collecting the questions of each proposal gives the residual $\hat u_i(a)-u_i(a)=\sum_j(2a_j-1)\,e_{ij}$. In the definition of $\tilde W_g$, write $\sum_{i\in\cP_g}u_i(a)=\sum_{i\in\cP_g}\hat u_i(a)-n_g\,\bar r_g(a)$; then $N_g\tilde W_g(a)=\sum_{i\in\cI_g}\hat u_i(a)-(n_g+m_g)\,\bar r_g(a)$, that is, $\tilde W_g(a)=\hat W_g(a)-\bar r_g(a)$. In the same way $W_g(a)=\hat W_g(a)-\bar r^{\star}_g(a)$, where $\bar r^{\star}_g(a)$ is the mean of the residual over all of $\cI_g$. Subtracting,
    \[
        \tilde W_g(a)-W_g(a)=\bar r^{\star}_g(a)-\bar r_g(a)=\sum_j(2a_j-1)\bigl(\bar e_{gj}-\bar e^{\cP}_{gj}\bigr).
    \]
    The signs $2a_j-1\in\{-1,+1\}$ can be chosen freely and independently, so the largest absolute value over packages is $D_g$.

    (ii) Because $\hat a$ maximises $\tilde\cW_p$,
    \begin{align*}
        R(\hat a) & =\bigl[\cW_p(a^\star)-\tilde\cW_p(a^\star)\bigr]+\bigl[\tilde\cW_p(a^\star)-\tilde\cW_p(\hat a)\bigr]+\bigl[\tilde\cW_p(\hat a)-\cW_p(\hat a)\bigr] \\
                  & \le\bigl[\cW_p(a^\star)-\tilde\cW_p(a^\star)\bigr]+\bigl[\tilde\cW_p(\hat a)-\cW_p(\hat a)\bigr].
    \end{align*}
    The arithmetic mean and the minimum satisfy $|M_p(z)-M_p(y)|\le\max_g|z_g-y_g|$, so by (i) each of the two remaining brackets is at most $\max_gD_g$.

    (iii) For fixed $g$ and $j$, $\{e_{ij}\}_{i\in\cI_g}$ is a fixed population with range $b_{gj}$ and $\bar e^{\cP}_{gj}$ is the mean of a simple random sample without replacement from it. By the Hoeffding--Serfling inequality~\cite{Bardenet2015Concentration}, applied to each tail at level $\delta'/(2GQ)$, $|\bar e^{\cP}_{gj}-\bar e_{gj}|$ exceeds $b_{gj}\sqrt{(1-(n_g-1)/N_g)\ln(2GQ/\delta')/(2n_g)}$ with probability at most $\delta'/(GQ)$. A union bound over the $GQ$ pairs $(g,j)$ and summation over $j$ give the claim.
\end{proof}

\noindent As in Theorem~\ref{thm:regret}, Nash welfare is excluded because the geometric mean is not Lipschitz near zero. The bound has no term for the simulator's bias: if the residual $\hat u_i(a)-u_i(a)$ is the same for all organisations within each group, then every $D_g$ is zero and the rectified design is a true optimum, however large the common residuals are. What rectification cannot remove is the dispersion of the simulator's error within a group, and it is this dispersion, not the bias, that a pilot of size $n_g$ averages out at rate $n_g^{-1/2}$. A package-independent penalty has the opposite profile: it leaves a common misreading in place (Proposition~\ref{prop:pess}).

On the consultation data, with the named gpt-6-luna persona, $2\max_gD_g$ averages 0.53, 0.42, 0.33 and 0.26 over the pilots at $\rho=0.2$, 0.3, 0.4 and 0.5; part~(ii) held in every pilot, as it must. The realised max-min regret of GUARD is 0.046, 0.037, 0.030 and 0.026, and the bound of Theorem~\ref{thm:regret} for the pessimistic variant is 0.81 to 0.50. The bound of part~(ii) is thus tighter on average than that of Theorem~\ref{thm:regret} but still an order of magnitude above the realised regret, and it depends on the true stances, so it explains the rule without certifying it. The probabilistic bound of part~(iii) exceeds 1 at this scale (2.9 to 6.2 for $2\max_gD_g$ at $\delta'=0.1$) and is informative only for much larger groups.

\paragraph{Relation to the pilot-only rule.}
Let $\bar u^{\cP}_g(a)$ be the mean true utility of the pilot organisations of group $g$, and let $\bar{\hat u}^{\cP}_g(a)$ and $\bar{\hat u}^{\cT}_g(a)$ be the mean simulated utilities of its pilot organisations and of its targets. Because $n_g\,\bar r_g(a)=\sum_{i\in\cP_g}(\hat u_i(a)-u_i(a))$ and $n_g+m_g=N_g$, the definition of $\tilde W_g$ can be rewritten as
\[
    \tilde W_g(a)=\bar u^{\cP}_g(a)+\frac{m_g}{N_g}\Bigl(\bar{\hat u}^{\cT}_g(a)-\bar{\hat u}^{\cP}_g(a)\Bigr).
\]
The rectified rule is therefore the pilot-only rule, which maximises $M_p\bigl(\bar u^{\cP}_1(a),\dots,\bar u^{\cP}_G(a)\bigr)$, plus a correction in which the simulator says only how the targets differ from the pilot organisations; the level of its predictions cancels. On the consultation data this correction is not negligible. With the named gpt-6-luna persona its largest absolute value over groups and packages averages 0.09, 0.08, 0.06 and 0.04 at $\rho=0.2$, 0.3, 0.4 and 0.5, against 0.27, 0.21, 0.16 and 0.13 for $\max_gD_g$, and under max-min welfare GUARD and pilot only select the same package in only 26--43\% of the pilots. Their mean true welfare nevertheless differs by at most 0.002 (Table~\ref{tab:rules}): the differences that the persona sees between targets and pilot organisations move the decision but hardly change its quality. In the synthetic runs, where these differences are informative, GUARD improves on pilot only (Table~\ref{tab:synthetic}).

\subsection{Tuned weight: \texorpdfstring{GUARD-$\lambda$}{GUARD-lambda}}
\label{sec:lambda}

\paragraph{Definition.}
By the identity of the previous paragraph, the rectified estimate is the pilot's mean utility plus a correction that the simulator supplies. GUARD-$\lambda$ multiplies the correction by a weight $\lambda_g\in[0,1]$,
\[
    \tilde W^{\lambda}_g(a)=\bar u^{\cP}_g(a)+\lambda_g\,\frac{m_g}{N_g}\Bigl(\bar{\hat u}^{\cT}_g(a)-\bar{\hat u}^{\cP}_g(a)\Bigr)=(1-\lambda_g)\,\bar u^{\cP}_g(a)+\lambda_g\,\tilde W_g(a),
\]
and selects a maximiser of $M_p\bigl(\tilde W^{\lambda}_1(a),\dots,\tilde W^{\lambda}_G(a)\bigr)$. It is the pilot-only rule for $\lambda_g=0$ and GUARD for $\lambda_g=1$. $\tilde W^{\lambda}_g$ is affine in $a$, so Proposition~\ref{prop:comp} applies to it unchanged.

\paragraph{The best fixed weight.}
Let $\bar{\hat u}_g(a)$ be the mean simulated utility over all of $\cI_g$. Since $n_g\,\bar{\hat u}^{\cP}_g+m_g\,\bar{\hat u}^{\cT}_g=N_g\,\bar{\hat u}_g$, the correction equals $\bar{\hat u}_g(a)-\bar{\hat u}^{\cP}_g(a)$, and
\[
    \tilde W^{\lambda}_g(a)=\frac{1}{n_g}\sum_{i\in\cP_g}\bigl(u_i(a)-\lambda_g\hat u_i(a)\bigr)+\lambda_g\,\bar{\hat u}_g(a).
\]
For a weight that does not depend on the pilot, this is a constant plus the mean of a simple random sample without replacement from the fixed numbers $\{u_i(a)-\lambda_g\hat u_i(a)\}_{i\in\cI_g}$. It is therefore unbiased for $W_g(a)$, as in Lemma~\ref{lem:unbiased}, and its variance over the draw of the pilot is~\cite{Cochran1977Sampling}
\[
    \operatorname{Var}\bigl[\tilde W^{\lambda}_g(a)\bigr]=\Bigl(1-\frac{n_g}{N_g}\Bigr)\frac{S^2_g\bigl(u(a)-\lambda_g\hat u(a)\bigr)}{n_g},
\]
where $S_g(x,y)=\frac{1}{N_g-1}\sum_{i\in\cI_g}(x_i-\bar x_g)(y_i-\bar y_g)$ is the covariance within group $g$ and $S^2_g(x)=S_g(x,x)$.

To choose one weight for all packages, write $u_i(a)=\frac12+\sum_jd_{ij}\bigl(a_j-\frac12\bigr)$ with the coefficients $d_{ij}$ of the proof of Proposition~\ref{prop:comp} (the constant is $\frac12$ because $c_i+\frac12\sum_jd_{ij}=\frac12$), and likewise $\hat u_i(a)=\frac12+\sum_j\hat d_{ij}\bigl(a_j-\frac12\bigr)$. Writing $d_j$ for $(d_{ij})_{i\in\cI_g}$,
\[
    S^2_g\bigl(u(a)-\lambda\hat u(a)\bigr)=\sum_{j,k}\bigl(a_j-\tfrac12\bigr)\bigl(a_k-\tfrac12\bigr)\,S_g\bigl(d_j-\lambda\hat d_j,\;d_k-\lambda\hat d_k\bigr).
\]
Over the $2^Q$ packages the product $(a_j-\frac12)(a_k-\frac12)$ averages to $\frac14$ if $j=k$ and to $0$ otherwise, so the variance, averaged over packages, is proportional to
\[
    V_g(\lambda)=\sum_{j=1}^{Q}S^2_g\bigl(d_j-\lambda\hat d_j\bigr)=\sum_jS^2_g(d_j)-2\lambda\sum_jS_g(d_j,\hat d_j)+\lambda^2\sum_jS^2_g(\hat d_j).
\]
This quadratic is smallest at
\[
    \lambda^\star_g=\frac{\sum_jS_g(d_j,\hat d_j)}{\sum_jS^2_g(\hat d_j)},\qquad\text{where}\quad V_g(\lambda^\star_g)=(1-r_g^2)\,V_g(0),\quad r_g=\frac{\sum_jS_g(d_j,\hat d_j)}{\sqrt{\sum_jS^2_g(d_j)\,\sum_jS^2_g(\hat d_j)}} .
\]
Three consequences follow. First, the best weight multiplies the variance of the pilot-only estimate ($\lambda=0$) by $1-r_g^2$, where $r_g$ is the correlation between true and simulated coefficients within the group, pooled over proposals. Second, GUARD ($\lambda=1$) has a smaller average variance than the pilot alone if and only if $V_g(1)<V_g(0)$, that is, if the simulator's errors $\hat d_j-d_j$ vary less within the group than the true coefficients do. Third, only differences within a group enter: adding a constant to the simulated coefficients of all organisations of a group changes neither $r_g$ nor $\lambda^\star_g$. This is the variance counterpart of Proposition~\ref{prop:rectregret}. The criterion concerns the variance of the estimate of group welfare, averaged over packages; it guides the choice of the weight and is not a bound on regret.

\paragraph{Estimating the weight.}
$\lambda^\star_g$ depends on stances that are not observed. GUARD-$\lambda$ replaces the moments within the group by those of the pilot,
\[
    \hat\lambda_g=\min\Bigl\{1,\;\max\Bigl\{0,\;\frac{\sum_js_g(d_j,\hat d_j)}{\sum_js^2_g(\hat d_j)}\Bigr\}\Bigr\},
\]
where $s_g$ is the sample covariance over $\cP_g$ (denominator $n_g-1$), and sets $\hat\lambda_g=0$ if $n_g<2$ or if the simulated coefficients do not vary over the pilot. The ratio is the common slope of the least-squares regression of true on simulated coefficients that has one intercept per proposal, so that $\tilde W^{\hat\lambda}_g(a)$ is the regression estimator of survey sampling~\cite{Cochran1977Sampling}, applied to all packages at once; PPI++ tunes the same weight for prediction-powered inference~\cite{Angelopoulos2023PPI}. An exact simulator has slope one. The clipping keeps the rule between the pilot alone and GUARD; it binds, because the best fixed weight $\lambda^\star_g$ exceeds one in several groups (Appendix~\ref{sec:more}). For a simulator that is fitted on part of the pilot, the moments are taken over the pilot organisations that were not used for fitting.

\paragraph{Bias of the estimated weight, and cross-fitting.}
With a fixed weight the estimate is unbiased for every package. With $\hat\lambda_g$ it is not exactly so, because the weight and the sample means that it multiplies come from the same pilot; this is the small-sample bias of regression estimators. The experiments therefore include a cross-fitted version, in which the weight applied to pilot organisation $i$ is estimated without that organisation,
\[
    \tilde W^{\mathrm{cf}}_g(a)=\frac{1}{n_g}\sum_{i\in\cP_g}\Bigl[u_i(a)-\hat\lambda_{g,-i}\bigl(\hat u_i(a)-\bar{\hat u}_g(a)\bigr)\Bigr],
\]
for groups with at least three pilot organisations and simulators that do not depend on the pilot; otherwise $\hat\lambda_g$ is used. It does not improve the decisions: over the eight simulators of Table~\ref{tab:lambda}, the four pilot fractions and the three objectives, its mean true welfare differs from that of GUARD-$\lambda$ by between $-0.0026$ and $+0.0005$, and the two rules coincide for the three simulators that are fitted on the pilot. The certificates do not depend on any of this: Theorem~\ref{thm:uniform} holds for every package, however it was selected.

\subsection{Single-package certificate: GUARD-split}
\label{sec:split}

The bounds of Theorem~\ref{thm:uniform} hold for all packages at once, and they pay for it: whatever the package, every missed cell is charged its worst case (Lemma~\ref{lem:sandwich}). GUARD-split certifies one package instead.

\paragraph{Construction.}
List the pilot organisations of each group in the order in which they were drawn. The first $k_g$ of them form the \emph{selection part} $\cA_g$ and the other $n_g-k_g$ the \emph{certification part} $\cR_g$, where $k_g$ is $n_g/2$ rounded to the nearest integer (halves upwards), but at least one and, if $n_g\ge2$, at most $n_g-1$.
\begin{enumerate}
    \item \emph{Select.} Compute the rectified welfare of Eq.~\eqref{eq:rectified} with $\cA_g$ in the role of the pilot, so that the organisations of $\cR_g$ are treated like targets, and let $\hat a$ maximise its power mean.
    \item \emph{Weight.} For each group let $\lambda_g\in[0,1]$ be the slope, over $\cA_g$, of the regression of the true utility $u_i(\hat a)$ on the simulated utility $\hat u_i(\hat a)$, clipped to $[0,1]$; $\lambda_g=0$ if $k_g<2$ or if $\hat u_i(\hat a)$ does not vary over $\cA_g$.
    \item \emph{Certify.} For $i\in\cR_g\cup\cT_g$ put $z_i=u_i(\hat a)-\lambda_g\hat u_i(\hat a)\in[-\lambda_g,1]$ and $x_i=(z_i+\lambda_g)/(1+\lambda_g)\in[0,1]$. From the values $\{1-x_i\}_{i\in\cR_g}$, in the order of the draw, compute an upper confidence bound $\hat\nu^+_g$ at level $1-\delta_g$ for the mean of $1-x_i$ over the $N_g-k_g$ organisations of $\cR_g\cup\cT_g$, with the same finite-population bound as for Theorem~\ref{thm:uniform}, and put $\mu^-_g=(1+\lambda_g)(1-\hat\nu^+_g)-\lambda_g$. Then
          \[
              B_g=\min\Bigl\{m_g,\ \Bigl((N_g-k_g)\,\mu^-_g-\sum_{i\in\cR_g}z_i+\lambda_g\sum_{i\in\cT_g}\hat u_i(\hat a)\Bigr)_{\!+}\Bigr\},\qquad
              L^{\mathrm{split}}_g=\frac{1}{N_g}\Bigl[\sum_{i\in\cP_g}u_i(\hat a)+B_g\Bigr],
          \]
          with $B_g=0$ if $\cR_g$ is empty, and the certificate is $\cL^{\mathrm{split}}_p=M_p\bigl(L^{\mathrm{split}}_1,\dots,L^{\mathrm{split}}_G\bigr)$.
\end{enumerate}

\begin{proposition}[Validity of the single-package certificate]\label{prop:split}
    Suppose that the pilots $\cP_g$ are simple random samples without replacement from the groups $\cI_g$, drawn independently across groups and listed in uniformly random order, and that the simulator does not depend on the pilot. Then the package $\hat a$ and the certificate $\cL^{\mathrm{split}}_p$ of GUARD-split satisfy $\Pr\bigl(\cW_p(\hat a)\ge\cL^{\mathrm{split}}_p\bigr)\ge1-\sum_g\delta_g$ for every $p$.
\end{proposition}

\begin{proof}
    Let $\cA=(\cA_1,\dots,\cA_G)$ collect the selection parts. The package $\hat a$ and the weights $\lambda_g$ are functions of $\cA$, of the stances of its organisations and of the simulator. Conditionally on $\cA$ they are therefore fixed, and so are the numbers $z_i$ and $x_i$ of every organisation outside $\cA$.

    Fix a group $g$. The pilot in its order of draw consists of the first $n_g$ elements of a uniformly random ordering of $\cI_g$; given its first $k_g$ elements, the following $n_g-k_g$ are the first elements of a uniformly random ordering of the remaining $N_g-k_g$ organisations. Because the groups are sampled independently, it follows that conditionally on $\cA$ the certification part $\cR_g$ is a simple random sample without replacement from $\cI_g\setminus\cA_g=\cR_g\cup\cT_g$, listed in uniformly random order, while $\{1-x_i\}_{i\in\cR_g\cup\cT_g}$ is a fixed population of numbers in $[0,1]$. By the validity of the confidence bound, the event
    \[
        E_g=\Bigl\{\frac{1}{N_g-k_g}\sum_{i\in\cR_g\cup\cT_g}(1-x_i)\le\hat\nu^+_g\Bigr\}
    \]
    has conditional probability at least $1-\delta_g$. On $E_g$ the mean of $x_i$ over $\cR_g\cup\cT_g$ is at least $1-\hat\nu^+_g$, hence the mean of $z_i=(1+\lambda_g)x_i-\lambda_g$ is at least $\mu^-_g$, and
    \[
        \sum_{i\in\cT_g}u_i(\hat a)=\sum_{i\in\cR_g\cup\cT_g}z_i-\sum_{i\in\cR_g}z_i+\lambda_g\sum_{i\in\cT_g}\hat u_i(\hat a)\ \ge\ (N_g-k_g)\,\mu^-_g-\sum_{i\in\cR_g}z_i+\lambda_g\sum_{i\in\cT_g}\hat u_i(\hat a).
    \]
    Utilities are non-negative, so the left-hand side is at least the positive part of the right-hand side and therefore at least $B_g$ (trivially so if $\cR_g$ is empty). Adding the utilities of the pilot organisations, which are known, and dividing by $N_g$ gives $W_g(\hat a)\ge L^{\mathrm{split}}_g$.

    By the union bound, $\Pr\bigl(\bigcap_gE_g\mid\cA\bigr)\ge1-\sum_g\delta_g$. On this event $L^{\mathrm{split}}_g\le W_g(\hat a)$ for every group, and the monotonicity of $M_p$ gives $\cL^{\mathrm{split}}_p\le\cW_p(\hat a)$. Taking the expectation over $\cA$ completes the proof.
\end{proof}

\paragraph{Remarks.}
\begin{enumerate}
    \item \emph{What is given up, and what is gained.} The certificate holds for $\hat a$ only; it says nothing about any other package. In return it needs no base sets and charges no worst case per cell: its distance from the truth is that of a confidence bound for one mean, which shrinks as the certification part grows, whatever the accuracy of the simulator.
    \item \emph{The weight.} With $\lambda_g=0$ the simulator plays no part in the bound, which then rests on the utilities of the certification part alone. With $\lambda_g>0$ its predictions for the targets enter as a control variate: the bound concerns the residuals $z_i$, whose variance is small when the simulator predicts utilities well. The range of $z_i$ grows to $1+\lambda_g$, so that a Hoeffding--Serfling radius grows by this factor, whereas the betting bound adapts to the variance. Any weight in $[0,1]$ and any selection rule are admissible as long as they use only $\cA$, the stances of its organisations and the simulator.
    \item \emph{The price.} The package is selected with half of the pilot and certified with the other half; Appendix~\ref{sec:more} reports what this costs in welfare.
    \item \emph{Simulators fitted on the pilot.} As in remark~5 after Theorem~\ref{thm:uniform}, the part of the pilot that fits the simulator is set aside first; the argument then applies conditionally on that part as well, with $\cI_g$ replaced by the organisations outside it.
    \item \emph{One certificate.} Reporting the larger of $\cL_p(\hat a)$ and $\cL^{\mathrm{split}}_p$ would need a further union bound, as in remark~6 after Theorem~\ref{thm:uniform}.
\end{enumerate}

\section{Implementation Details}
\label{sec:impl}

\emph{Use of AI.} The code described in this section was written with an AI tool.

This section records what the code that produced the numbers computes, where the main text has no room for it.

\subsection{Testbed}

\paragraph{Decisions.}
Table~\ref{tab:decisions} lists the 18 decisions. Question numbers follow the numbering of the dataset. Questions 13 and 14 concern the same proposal and share one decision variable; they remain two stance cells, so an organisation that answered both gives that decision twice the weight of a single question in its utility.
The Board's action is taken from the staff paper~\cite{AASB2024Due}, which lists the items on which the Board changed its view. Three decisions are not listed there. For these, the Basis for Conclusions on the final standard~\cite{AASB2024Basis} confirms that the Board kept the proposal: it does not require industry-based disclosures or the consideration of SASB standards (paragraph BC28), it retains the IFRS~S2 definition of greenhouse gases as proposed (BC40), and it does not prescribe temperature outcomes for scenario analysis (BC60 and BC64).

\begin{table}[H]
    \centering
    \small
    \begin{tabular}{@{}rll@{}}
        \toprule
        Question & Topic of the proposal                                   & Board's action       \\
        \midrule
        2        & Cross-references to the conceptual framework            & reverted             \\
        3        & Disclosure when there are no material climate risks     & reverted             \\
        4        & Removal of references to SASB standards                 & retained             \\
        5        & ANZSIC industry classification                          & reverted             \\
        7        & Location of disclosures                                 & reverted             \\
        8        & Interim reporting                                       & reverted             \\
        9        & Scope limitation                                        & reverted             \\
        10       & Climate-related scenario analysis                       & reverted             \\
        11       & No prescribed upper-temperature scenario                & retained             \\
        13, 14   & Cross-industry remuneration metrics                     & reverted             \\
        15       & Definition of greenhouse gases as in IFRS S2            & retained             \\
        16       & Converting greenhouse gases into CO$_2$ equivalent      & reverted             \\
        17       & Market-based Scope 2 emissions                          & reverted             \\
        18       & Measurement methodologies for greenhouse-gas emissions  & reverted             \\
        19       & Scope 3 emissions: prior-period data                    & reverted             \\
        20       & Scope 3 emission categories                             & reverted             \\
        21       & Financed emissions                                      & reverted             \\
        23       & Definition of carbon credits                            & reverted             \\
        \bottomrule
    \end{tabular}
    \caption{The 18 decisions. ``Reverted'': the Board returned to the international baseline; ``retained'': it kept the draft's proposal.}
    \label{tab:decisions}
\end{table}

\paragraph{Coverage.}
The Board received 117 comment letters on the exposure draft~\cite{AASB2024Due,AASB2024Basis}. Its website lists all of them: four are confidential and 113 are published.\footnote{\url{https://aasb.gov.au/current-projects/edsr1-submission-letters-to-aasb}, read on 27 November 2026.} The dataset holds the staff-labelled stances of 107 of the 113 published letters. The six others (from the Actuaries Institute, Aware Super, CA~ANZ jointly with CPA Australia, Energetics, SLR and the Treasury) are not in the dataset, and its documentation does not say why. Two of them come from professional bodies, one from a superannuation fund, two from consultancies and one from a government department.

\paragraph{Stances and groups.}
The support map is \emph{agree} 1, \emph{qualified agree} 0.75, \emph{mixed} 0.5, \emph{qualified disagree} 0.25, \emph{alternative proposal} 0.25, \emph{disagree} 0; cells labelled \emph{no response} are dropped. Organisations are assigned to nine stakeholder types by rules on their names and merged into four groups: preparers (companies and industry associations; 38 of the 100 organisations), public sector, academia and civil society (27), assurance and advisory (20) and investors (15). Nine borderline assignments were reviewed by hand; none was changed.

\paragraph{Power means.}
Groups have equal weights. $M_1$ is the mean, $M_{-\infty}$ the minimum and $M_0$ the geometric mean, computed as $\exp(\text{mean}\log\max(W_g,10^{-12}))$.

\subsection{Simulators}

\paragraph{Persona prompts.}
The system message casts the model as an analyst who estimates how a respondent answered, from its interests and from what respondents of its kind typically say, and asks for JSON only. The user message contains a description of the consultation, one line on the respondent, the text of the exposure draft that precedes the question, the question, the statement that this respondent did answer, and the six stance categories with one-line descriptions written by us. The \emph{named} variant gives the organisation's name and the description of its stakeholder type; the \emph{anonymous} variant gives the type description with the name withheld, so organisations of the same type receive the same prompt up to the order of the options. The order of the options is a random permutation per organisation and question. The reply is parsed as a JSON object and normalised to sum to one. We ask for a verbalised distribution because it is more accurate than one read from token probabilities~\cite{Meister2025Benchmarking}.
The stated probabilities do not always sum to one. A reply is rescaled when its total deviates from one by more than 0.02; this was the case for 35--37\% of the replies of the zero-shot Llama personas (18\% with context), whose totals are typically too large (median 1.05), and for 0.2--0.4\% of the gpt-6-luna replies. Rescaling was the only repair that occurred: no reply lacked a category or consisted of a single label. Replies that could not be parsed (0.2\% for Llama, one reply for gpt-6-luna) were requested again.

\paragraph{Models.}
Llama-3.1-8B-Instruct in 4-bit quantisation (Ollama tag \texttt{llama3.1:8b-instruct-q4\_K\_M}), run locally with a context window of 8{,}192 tokens (the longest prompt has 2{,}221 tokens), and gpt-6-luna through its provider's API with reasoning disabled (\texttt{reasoning\_effort: none}). The API was called under the model name \texttt{gpt-6-luna}; the records of the runs hold no dated snapshot identifier. The calls for the zero-shot and context personas were made on 21 and 22 November 2026; those for the few-shot personas and for the second testbed are dated below. Each zero-shot simulator needs 7{,}062 calls: 1{,}177 cells, each with one reply at temperature 0 and five at temperature 0.7.

\paragraph{Ensemble and references.}
The ensemble simulator averages the distributions of the four personas; its members, used by the ensemble rules, are those four simulators. For a single persona the members are its five sampled replies. The type prior is a table of stance frequencies per group and question, shrunk towards the group, then the pooled, then the uniform distribution with one pseudo-count at each level; for RQ1 and RQ2 it is cross-fitted in five folds stratified by group, and for RQ3 it is refitted for every pilot on half of each group's pilot organisations. The marginal reference applies the pooled true stance distribution to every cell and is computed in-sample.
The rank correlation between accuracy and plug-in regret in Section~\ref{sec:rq1} is computed over eight simulators: the four personas, the ensemble, the type prior, chance (the uniform distribution) and the matrix-factorisation model of Table~\ref{tab:context}, cross-fitted like the type prior. The marginal reference is not among them.

\paragraph{Context personas.}
In the richer-context experiment the named persona additionally receives up to 16 of the organisation's answers to consultation questions outside the 18 decisions: the question, the stance in words and the extracted reasons.

\paragraph{Few-shot personas.}
In every group, the organisation that addressed the largest number of the 19 decision questions serves as an exemplar, with ties broken at random; the rule looks at which questions an organisation addressed, not at its stances. The exemplars are the Australasian Council of Auditors-General (public sector), BDO Australia (assurance and advisory), the Insurance Council of Australia (preparers) and the Investor Group on Climate Change (investors). The prompt of the named persona gains a block that lists, for every exemplar that addressed the question, its stakeholder type, its stance in words and the reasons extracted from its letter, cut at 220 characters and with its name removed; if no exemplar addressed the question, the prompt says so. The exemplars are fixed, so the simulator does not depend on the pilot, as Theorem~\ref{thm:uniform} requires. They are removed from the population, which leaves 96 organisations (37 preparers, 26 in the public-sector group, 19 assurance and advisory firms and 14 investors) with 1{,}101 stance cells. Every simulator and rule of this experiment, the zero-shot personas included, is evaluated on that population with 500 pilots per fraction.

A further variant switches on the model's reasoning for the few-shot gpt-6-luna persona: the option \texttt{reasoning\_effort} is set to \texttt{low}, with at most 3{,}000 output tokens. With reasoning on, the API does not accept a temperature, so all six replies of a cell are draws at the model's default temperature and $\hpi_{iq}$ is their mean, whereas every other persona takes its one reply at temperature~0. Each few-shot simulator needs 6{,}606 calls, all made on 4 December 2026. Of the Llama replies 35\% were rescaled, one of them after an extra key was dropped, and 0.4\% were requested again; of the gpt-6-luna replies 0.2--0.3\% were rescaled.

Two controls separate the effect of reasoning from that of averaging. Both form the distribution anew from replies that are already stored and call no model. The first gives the persona without reasoning the mean of its six replies, one at temperature~0 and five at temperature~0.7. The second gives the persona with reasoning its first reply alone. The members that the ensemble rules use, the five sampled replies, are unchanged in both. The controls cannot equalise the temperature, which the API fixes for the reasoning model.

\subsection{Decision rules and certificates}
\label{sec:rules}

\paragraph{Rules.}
Write $K_g(a)=\frac{1}{N_g}\sum_{i\in\cP_g}u_i(a)$. All rules maximise over the $2^{18}$ packages.
\begin{itemize}
    \item \emph{Simulator plug-in}: $M_p(\hat W(a))$.
    \item \emph{Pilot only}: $M_p$ of the pilot's mean utility per group.
    \item \emph{Pilot\,+\,simulator plug-in}: $M_p$ of $\frac{1}{N_g}\bigl[\sum_{i\in\cP_g}u_i(a)+\sum_{i\in\cT_g}\hat u_i(a)\bigr]$.
    \item \emph{Ensemble-LCB}: $M_p$ of the mean over members of group welfare minus one sample standard deviation over members~\cite{Coste2024Ensembles}. A member-wise worst case (the minimum over members) and a version that uses the pilot's true utilities are also computed.
    \item \emph{HedgeTune}: chooses $\log_2J\in\{0,2,\dots,18\}$ to maximise the expected pilot-only welfare of the best-of-$J$ design and returns one random best-of-$J$ draw~\cite{Khalaf2025Inference}.
    \item \emph{GUARD}: $M_p(\tilde W(a))$.
    \item \emph{GUARD-pess}: $M_p$ of the clipped lower bounds $L_g(a)$ with the betting $\tau_g$.
    \item \emph{GUARD-est}: as GUARD-pess with $\tau_g$ replaced by $m_g$ times the mean mis-set mass of the pilot, that is, without the confidence margin; it carries no guarantee.
    \item \emph{GUARD-cons}: maximises a simultaneous lower confidence bound on the welfare gain over the draft, built from the group-by-proposal residuals, and keeps the draft unless the bound is positive~\cite{Thomas2015High}. The interval is a moderated Student-$t$ interval and is asymptotic.
    \item \emph{GUARD-$\lambda$}: $M_p(\tilde W^{\hat\lambda}(a))$ with one estimated weight per group (Appendix~\ref{sec:lambda}); the cross-fitted version is computed as well.
    \item \emph{GUARD-split}: selects with the first half of each group's pilot and certifies the selected package with the second half (Appendix~\ref{sec:split}). The rule on the selection part is GUARD, and the weight of the certificate is estimated on that part.
\end{itemize}
Best-of-$J$ search draws $J$ distinct packages uniformly; its expectation is computed from the exact distribution of the rank of the selected package.

\paragraph{Certificates.}
Four constructions of $\tau_g$ are compared: the betting bound; the Hoeffding--Serfling bound; a counting bound (the variant GUARD-count), which replaces Eq.~\eqref{eq:tau} by a bound from the exact hypergeometric law of the number of targets whose mis-set mass exceeds an order statistic of the pilot's~\cite{Gazin2024Transductive}; and the pooled bound of GUARD-pooled, a single bound at level $\delta$ on the total mis-set mass of all targets, shared out in proportion to the number of targets per group. The ensemble ``bound'' is the Ensemble-LCB value at the selected package and carries no guarantee. \emph{Uniform validity} is the share of pilots in which $L_g(a)\le W_g(a)\le U_g(a)$ holds for all groups and all packages, evaluated on the unclipped bounds; \emph{coverage} is the share of pilots in which the certificate of the selected package does not exceed its true welfare.

\paragraph{Pilots.}
$n_g$ is $\rho N_g$ rounded to the nearest integer, which gives 4, 3, 8, 5 organisations (assurance and advisory, investors, preparers, public sector etc.) at $\rho=0.2$; 6, 4, 11, 8 at $\rho=0.3$; 8, 6, 15, 11 at $\rho=0.4$; and 10, 8, 19, 14 at $\rho=0.5$. Every simulator and every rule is evaluated on the same 500 pilots per fraction.

\subsection{Synthetic injection}

The base simulator is the true stance of every cell. Under independent noise, each cell is replaced with probability $e\in\{0.1,0.3\}$ by a different class drawn in proportion to the pooled stance frequencies. Under a structured misreading, the cells of one group on its four least-supported decisions read \emph{agree} with probability $\eta$ and the truth otherwise, and all other cells receive independent noise with $e=0.1$. The simulator's distribution is the mean of five independent draws of this mechanism, which also serve as ensemble members; its most probable class is therefore almost always correct outside the misread cells. Each configuration is run with five simulator draws and 20 pilots each.

\subsection{Semi-synthetic amplification}
\label{sec:amplify}

Every organisation is copied $k\in\{1,4,16,64\}$ times. A copy keeps the group, the response pattern and the true stances of its original, so that $W_g(a)$ is the same for every package and every $k$, while the groups grow from 15--38 to 60--152, 240--608 and 960--2{,}432 organisations. For the two named personas the simulated distributions are copied with the organisations. Two synthetic simulators are drawn afresh on the enlarged population, each copy receiving its own noise: one has independent label noise with $e=0.1$, the other misreads investors with $\eta=0.9$ on top of that noise. Pilots with $\rho\in\{0.1,0.3\}$ are drawn as before, 100 for each $k$ and $\rho$ and the same for every simulator; they hold between 2 and 730 organisations per group. GUARD and GUARD-split are run with the betting and the Hoeffding--Serfling bounds; the counting bound is left out because its cost grows quadratically with the pilot.

\subsection{Within-group diagnostic}
\label{sec:diagnostic}

For a group $g$ and a question $q$ let $\cC_{gq}$ be the organisations of the group that addressed the question. The \emph{stance correlation} of a simulator in group $g$ is the median over questions of the Pearson correlation, across $\cC_{gq}$, between the true support $\sigma(s_{iq})$ and the simulated expected support $\hat\sigma_{iq}$. A question is skipped if $\cC_{gq}$ has fewer than three organisations or if either variable is constant on it, which leaves 17 questions for investors and 19 for the other groups with the simulators of Table~\ref{tab:within-group}, and likewise on the 96 organisations of the few-shot experiment (Table~\ref{tab:within-group-fewshot}). On the second testbed respondents take the place of organisations, and all 18 questions enter in every group (Table~\ref{tab:within-group-ces}). The diagnostic reads the true stances of all organisations: it describes a simulator and is not part of any rule. Appendix~\ref{sec:more} also reports the \emph{variance ratio} $V_g(1)/V_g(0)$ of Appendix~\ref{sec:lambda}.

\subsection{Second testbed: a national survey}
\label{sec:ces}

\paragraph{Data.}
The Cooperative Election Study of 2024 interviewed 60{,}000 adults in the United States before and after the general election of November 2024~\cite{Ansolabehere2025Cooperative}. We use its Common Content, published under a CC0 licence, in the release that includes vote validation. The Common Content holds 36 items that ask whether the respondent supports or opposes a policy proposal.

\paragraph{Mapping.}
A respondent takes the place of an organisation and an item that of a proposal: $a_j=1$ adopts proposal $j$ and $a_j=0$ rejects it. The answer \emph{support} has $\sigma=1$ and \emph{oppose} has $\sigma=0$, so a respondent's utility is the share of the proposals they answered on which the package decides as they wish. The survey has no draft. The package that adopts every proposal takes its place where a rule needs one (GUARD-cons).

\paragraph{Groups and respondents.}
Groups cross party identification (Democrat, Republican or independent; the 4{,}813 respondents who name another party or are not sure are left out) with race (white and not Hispanic, or any other race or ethnicity). The six groups hold between 2{,}826 and 13{,}133 respondents. From each we draw 300 respondents at random, once, and treat these 1{,}800 respondents as the finite population; survey weights are not used.

\paragraph{Proposals.}
Of the 36 items we drop the three on which respondents are close to unanimous (overall support outside $[0.15,0.85]$) and keep the 18 whose support differs most between the six groups; in the full sample these differences range from 0.48 to 0.79. The rule is applied once to the full sample and uses no pilot. Table~\ref{tab:ces-proposals} lists the proposals with their support in the 1{,}800 respondents, who answered 32{,}354 of the 32{,}400 cells. The utilitarian and Nash optimum rejects three proposals and leaves the worst-off group, white Republicans, at 0.477; the max-min optimum rejects five and raises the worst-off group to 0.567. Adopting every proposal gives that group 0.483.

\paragraph{Personas.}
The persona lists 13 characteristics that the respondent reported: age, gender, race or ethnicity, education, state, type of place of residence, family income, marital status, employment status, religion, importance of religion, party identification on a seven-point scale and political viewpoint on a five-point scale. The system message casts the model as an analyst of public opinion who estimates how this respondent answered. The user message gives the profile, the question, the statement that the respondent answered it and the two options in random order. One reply at temperature~0 is requested per cell. No further replies are sampled, so the rules that need ensemble members are not run. Each model needs 32{,}354 calls, made on 4 and 5 December 2026. Four Llama replies were repaired and one was requested again; no gpt-6-luna reply needed either.

Llama's training data end before the survey was fielded. The stated cut-off of gpt-6-luna is later than the release of the data in April 2025, so this model may have seen published tabulations of the survey, though hardly the answers of individual respondents. We do not run an anonymous variant that names the group only. Nearly every respondent answers every item, and by the identity of Appendix~\ref{sec:proofs} (relation to the pilot-only rule) a persona that predicts the same for all respondents of a group then has a correction of almost zero, so GUARD would coincide with pilot only.

\paragraph{Protocol.}
Pilot fractions are $\rho\in\{0.1,0.2,0.3,0.5\}$, that is 30, 60, 90 and 150 respondents per group, with 200 pilots each, the same for every simulator and rule. $\delta=0.1$ is split equally over the six groups. Certificates use the betting and the Hoeffding--Serfling bounds; the counting bound is left out because its cost grows quadratically with the pilot. The type prior is built as for the consultation.

\section{Additional Results}
\label{sec:more}

\emph{Use of AI.} The tables and numbers of this section were produced and checked with an AI tool.

\paragraph{Synthetic misreading.}
Figure~\ref{fig:synthetic} shows the structured misreading of Section~\ref{sec:stress} for the case in which investors are misread, and Table~\ref{tab:synthetic} gives its numbers. GUARD-$\lambda$ stays within 0.0003 of GUARD, and GUARD-split is 0.005--0.007 below GUARD because it selects with half of the pilot. Table~\ref{tab:uniform-synthetic} reports how often the bounds of GUARD-pooled hold for all groups and all packages: they fail more often the smaller the misread group and the stronger the misreading, as Proposition~\ref{prop:marginal} anticipates, whereas the three group-conditional bounds hold in every run.

\begin{table}[H]
    \centering
    \small
    \begin{tabular}{@{}lcccc@{}}
        \toprule
        Rule \hfill $\eta=$       & 0    & 0.3  & 0.6  & 0.9  \\
        \midrule
        Simulator plug-in         & .637 & .637 & .605 & .593 \\
        Ensemble-LCB              & .636 & .634 & .624 & .581 \\
        HedgeTune                 & .633 & .634 & .607 & .595 \\
        Pilot + simulator plug-in & .641 & .640 & .622 & .602 \\
        Pilot only                & .608 & .608 & .608 & .608 \\
        GUARD-est                 & .644 & .635 & .600 & .576 \\
        GUARD-pess                & .572 & .572 & .572 & .571 \\
        GUARD-split               & .627 & .627 & .623 & .623 \\
        GUARD                     & .632 & .634 & .630 & .628 \\
        GUARD-$\lambda$           & .632 & .634 & .630 & .629 \\
        Oracle                    & .647 & .647 & .647 & .647 \\
        \bottomrule
    \end{tabular}
    \caption{True max-min welfare when investors are misread with strength $\eta$ (pilot fraction 0.3; mean over 100 runs).}
    \label{tab:synthetic}
\end{table}

\paragraph{Sensitivity.}
Table~\ref{tab:sensitivity} gives true max-min welfare under each variant, for the Llama named persona at $\rho=0.3$. It rests on 200 pilots drawn separately from the 500 of Table~\ref{tab:rules}, hence its baseline value for GUARD, .611, against .607 there. The ranges of regret quoted in Section~\ref{sec:stress} are computed from unrounded values, so that differences of the rounded entries below can deviate from them by 0.001. Weighting groups by size cannot change max-min welfare, so that row equals the baseline by construction.

\begin{table}[H]
    \centering
    \small
    \begin{tabular}{@{}lccccc@{}}
        \toprule
        Variant                                    & Draft & Plug-in & Pilot + sim. & GUARD & Oracle \\
        \midrule
        Baseline                                   & .549  & .518    & .574         & .611  & .647   \\
        Binary support map                         & .589  & .527    & .600         & .637  & .680   \\
        Qualified stances at 0.6                   & .525  & .513    & .559         & .592  & .628   \\
        Qualified stances at 0.9                   & .573  & .524    & .591         & .627  & .667   \\
        Two groups                                 & .589  & .541    & .604         & .633  & .657   \\
        Three groups                               & .585  & .530    & .581         & .613  & .647   \\
        Groups weighted by size                    & .549  & .518    & .574         & .611  & .647   \\
        Top-2 base sets                            & .549  & .518    & .574         & .611  & .647   \\
        Pilot tilted away from misread organisations & .549  & .518    & .552         & .609  & .647   \\
        Pilot tilted towards supporters            & .549  & .518    & .562         & .602  & .647   \\
        \bottomrule
    \end{tabular}
    \caption{Sensitivity analysis: true max-min welfare (Llama named persona, pilot fraction 0.3; mean over 200 pilots).}
    \label{tab:sensitivity}
\end{table}

\paragraph{All rules, other objectives and simulators.}
Table~\ref{tab:rules-maxmin} lists every rule under max-min welfare for the two named personas; Table~\ref{tab:rules} shows a selection of its rows. Tables~\ref{tab:rules-utilitarian} and~\ref{tab:rules-nash} do the same for utilitarian and Nash welfare, and Table~\ref{tab:rules-other-sims} for the ensemble and the type prior under max-min welfare. Under utilitarian and Nash welfare the oracle gains about 0.04 over the draft, against 0.10 under max-min welfare. As in Table~\ref{tab:rules}, the three rules that use the pilot's real responses throughout (pilot only, GUARD-pess and GUARD) are within 0.01 of one another for the personas and the ensemble (within 0.005 under utilitarian and Nash welfare) and above every rule that relies on the simulator alone. GUARD-est, the pessimistic rule without its confidence margin, is at least 0.017 below GUARD under max-min welfare for the personas and the ensemble (Holm-adjusted $p<0.001$ at every fraction). With the type prior, GUARD is 0.003--0.013 below pilot only and GUARD-$\lambda$ at most 0.003.

\paragraph{Tuned weight.}
Table~\ref{tab:lambda} compares GUARD and GUARD-$\lambda$ with the pilot-only rule under max-min welfare for eight simulators: the two named personas, the ensemble and the type prior, and the four simulators of the richer-context scenario (Table~\ref{tab:context}). GUARD gains up to 0.005 and loses up to 0.021; its losses are significant at every fraction for the type prior, the Llama persona with context and the two relational models. GUARD-$\lambda$ gains up to 0.0065 (gpt-6-luna with context at $\rho=0.2$, Holm-adjusted $p<0.001$; 0.0026 for the zero-shot gpt-6-luna persona at $\rho=0.3$, $p=0.001$) and never loses more than 0.0030. Three of its losses are significant: with the type prior at $\rho=0.2$ and 0.3 and with the boosted trees at $\rho=0.2$ ($p$ between 0.03 and 0.04). For the four simulators with which GUARD loses, GUARD-$\lambda$ is significantly above GUARD at every fraction ($p<0.01$); the reverse occurs once, for the ensemble at $\rho=0.2$ (by 0.0015, $p=0.02$). Like GUARD, GUARD-$\lambda$ is above every rule that trusts the simulator for the personas and the ensemble at every fraction, and above pilot\,+\,simulator plug-in for $\rho\le0.4$ ($p<0.001$). With 20--30\% of each group in the pilot it recovers 53--64\% of the oracle's gain over the draft, against 49--62\% for GUARD.

Table~\ref{tab:lambda-weights} shows the weights behind these results. They are close to one where the simulated coefficients follow the true ones within a group (0.96--1.00 for gpt-6-luna among preparers) and close to zero where they do not (at most 0.17 for Llama among investors and in the public-sector group). The clipping at one matters: the best fixed weight $\lambda^\star_g$ of Appendix~\ref{sec:lambda} exceeds one in 11 of the 28 pairs of a group and an LLM simulator (four personas, the ensemble, two personas with context), and reaches 2.4.

\paragraph{Within-group information.}
Table~\ref{tab:within-group} reports the diagnostic of Appendix~\ref{sec:diagnostic}. The stance correlation is between $-0.20$ and $0.18$ for the four zero-shot personas and between $-0.23$ and $0.11$ for their ensemble. Context raises it to 0.01--0.27 for Llama and to 0.19--0.35 for gpt-6-luna, which has the highest value of all LLM simulators on the consultation in every group; the synthetic simulator with 10\% label noise reaches 0.95--0.97. The gains of rectification over the pilot alone follow the two ends of this scale: at most 0.004 for the two zero-shot personas of Table~\ref{tab:lambda} and the ensemble, 0.02--0.03 for the synthetic simulator (Table~\ref{tab:synthetic}), and in between the largest gain on real data, 0.0065, for the gpt-6-luna persona with context. A positive correlation is not sufficient, however. The Llama persona with context has correlations of 0.01--0.27, but its Brier score of 1.11 is worse than that of chance, 0.83 (Table~\ref{tab:context}), and GUARD loses 0.003--0.007 with it; with its estimated weights of 0.02--0.65, GUARD-$\lambda$ loses at most 0.002, which is not significant.

We report the correlation at the level of stances and not the correlation $r_g$ of Appendix~\ref{sec:lambda}, because the coefficients $d_{ij}$ also carry the response pattern: $d_{ij}$ is zero if organisation $i$ did not address proposal $j$, and it is scaled by the number of questions that $i$ addressed. Every simulator is told which questions an organisation addressed, so that $r_g$ and the variance ratio can be favourable for a simulator that knows nothing else about the differences within a group. The row `Response pattern only' isolates this part. It assigns to every organisation of a group the group's true stance frequencies on the question; it has no stance correlation by construction, and its variance ratio is between 0.74 and 1.25. Those of the zero-shot personas, 0.60--1.25, are of the same order, whereas the synthetic simulator reaches 0.03--0.08.

The type prior appears in the table as it enters RQ1, cross-fitted. Its negative stance correlations ($-0.63$ to $-0.39$) are a by-product of cross-fitting: an organisation is left out of the frequencies that predict it, which therefore lean away from its own stance. In the decision-rule experiments the prior is fitted on half of each group's pilot and gives every organisation of a group the same distribution on a question, so that it has no information about stances within groups at all. Rectifying with it adds noise, hence the losses of GUARD in Table~\ref{tab:lambda}, most of which the estimated weight avoids.

\paragraph{Certificates.}
Table~\ref{tab:certificates} compares the four constructions of the bound on the mis-set mass. With the personas and the ensemble, the three constructions that carry a group-conditional guarantee give the same certificate (they differ by less than 0.001), because the certificate reduces to the utility of the pilot organisations (remark~4 after Theorem~\ref{thm:uniform}); with the type prior they differ by up to 0.004. The pooled construction gives a certificate that is higher by up to 0.04, and with the type prior its bounds fail to hold for all groups and packages in 1--2\% of pilots.

That the guaranteed certificates coincide is a matter of group size. With the named gpt-6-luna persona and the betting bound, the certified mis-set mass $\tau_g$ is at least the base-set utility of the targets at GUARD's package in every group and every pilot for $\rho\le0.4$, and in 98.8\% of the pilots at $\rho=0.5$, so that the positive part in $L_g$ vanishes. Take investors at $\rho=0.3$, with $n_g=4$ of $N_g=15$ organisations in the pilot and $\delta_g=0.025$. The Hoeffding--Serfling radius (remark~1 after Theorem~\ref{thm:uniform}) is 0.61 whatever the pilot shows, so even a pilot without a single missed cell certifies a mis-set mass of $15\times0.61\approx9.1$ for the eleven targets (9.0 on average with the betting bound), whereas their base-set utility is 7.4 on average. For a group of 2{,}000 organisations with 400 in the pilot the same radius would be 0.06.

The single-package certificate of GUARD-split (last row of Table~\ref{tab:rules-maxmin}) is no more informative at this scale. It is 0.12, 0.17 and 0.33 at $\rho=0.2$, 0.3 and 0.5 for both personas, against 0.13, 0.18 and 0.33 for the uniform certificate of GUARD, because only one to nine organisations per group are left to certify. It held in every pilot, for all simulators and objectives. Selecting with half of the pilot lowers true max-min welfare by 0.011--0.020 relative to GUARD and by 0.013--0.033 relative to pilot only, over the four simulators of Tables~\ref{tab:rules-maxmin} and~\ref{tab:rules-other-sims}.

\paragraph{Larger groups.}
Table~\ref{tab:amplification} reports the semi-synthetic amplification of Appendix~\ref{sec:amplify}. Both certificates held in every pilot of every configuration, and the uniform bounds held for all packages in every pilot. With $\rho=0.3$, the uniform certificate of the two personas stays 0.42--0.45 below the true welfare of GUARD's package at every $k$ (0.51--0.57 with $\rho=0.1$): their top-1 base sets miss most cells, and Lemma~\ref{lem:sandwich} charges each missed cell its worst case however large the group. With the synthetic simulator that errs in 10\% of the cells the gap falls from 0.45 to 0.09 (from 0.55 to 0.14 with $\rho=0.1$), and with the one that also misreads investors it falls only to 0.27. The certificate of GUARD-split tightens in the same way for all four simulators. With $\rho=0.3$ its gap is 0.42--0.45 at $k=1$, 0.24--0.28 at $k=4$, 0.07--0.08 at $k=16$ and 0.02--0.03 at $k=64$; with $\rho=0.1$ it reaches 0.07--0.08 at $k=64$. The pilot of a group holds 72--182 organisations at $k=16$ and $\rho=0.3$, and 96--243 at $k=64$ and $\rho=0.1$; half of them certify. The price of the split shrinks as the groups grow: for the personas, the package of GUARD-split is 0.017--0.022 below GUARD's at $k=1$ and 0.005--0.006 below it at $k=64$ (0.001--0.004 for the synthetic simulators).

Two caveats apply. Copies add no heterogeneity within groups, so a real consultation with groups of this size may be more varied and its certificates wider; the second testbed, whose groups hold 300 real respondents, gives gaps of the same size (Table~\ref{tab:ces-cert}). And the true welfare of the selected package itself rises with $k$ (from 0.611 to 0.645 for GUARD with the personas at $\rho=0.3$), because a larger pilot estimates group welfare better; the gaps above are measured against that welfare.

\paragraph{Pilot size.}
How much real data a certificate needs can be read off the confidence bound. For values in $[0,1]$ the Hoeffding--Serfling bound exceeds the mean of the sample by the radius
\[
    r(n,N)=\sqrt{\Bigl(1-\frac{n-1}{N}\Bigr)\frac{\ln(1/\delta_g)}{2n}}
\]
(remark~1 after Theorem~\ref{thm:uniform}), which does not depend on the data. This is the margin by which a group mean certified with this bound lies beyond the pilot's: for the mean mis-set mass in the uniform certificate, and for the mean of $x_i$ in the single-package certificate, where $n$ and $N$ are the sizes of the certification part and of the organisations outside the selection part and the margin is multiplied by $1+\lambda_g$ on the scale of utilities. Table~\ref{tab:pilot-size} gives the smallest $n$ for which the radius is at most 0.10 or 0.05 at $\delta_g=0.025$. A group of 100 organisations needs 66 of them for a radius of 0.10, a group of 500 needs 136 and a group of 2{,}000 needs 169; a group of 38 or fewer cannot reach 0.05 short of a census. With the pilots of the consultation the radius is 0.73, 0.61 and 0.35 for investors ($n=3$, 4 and 8 of 15) and 0.43, 0.35 and 0.23 for preparers ($n=8$, 11 and 19 of 38). These sizes suffice but are not necessary, because the betting bound adapts to the variance of the values. In the amplification with $k=16$ and $\rho=0.3$, for example, 36 investors certify for the 204 outside the selection part; the radius is 0.21, yet the single-package certificate of max-min welfare is within 0.08 of the truth.

\paragraph{Richer context.}
Table~\ref{tab:context} reports the scenario in which every organisation's answers to the questions outside the 18 decisions are known. Context raises the accuracy of the gpt-6-luna persona from 0.26 to 0.34 without changing the sign of its group errors or its plug-in design, which remains the draft. The two models fitted on real stances reach an accuracy of 0.59.

\paragraph{Group-by-proposal bias.}
Table~\ref{tab:bias} gives the mean error of simulated support for each group and decision. For both personas the eight largest overestimates are on questions 8, 16, 20 and 21.

\paragraph{Few-shot personas.}
Table~\ref{tab:fewshot} reports the validity of the few-shot personas on the 96 organisations that are not exemplars, next to the zero-shot personas on the same organisations. Exemplars raise six-class accuracy from 0.27 to 0.39 for gpt-6-luna (paired difference 0.12, 95\% interval 0.08 to 0.16) and from 0.28 to 0.37 for Llama (0.09, interval 0.05 to 0.12; McNemar $p<0.001$ for both). Both personas remain below the marginal reference (0.55) and the type prior (0.60), and their Brier scores (0.79 and 0.83) remain far above those of the two references (0.60 and 0.55). The few-shot gpt-6-luna persona predicts \emph{qualified agree} for 46\% of the cells, against 75\% without exemplars, and the two few-shot personas predict \emph{disagree} for 10--11\% of the cells, although 28\% of the stances are \emph{disagree}.

Exemplars remove most of the group error under the draft: the overestimate of investors' welfare falls from 0.08--0.13 to at most 0.03, and the underestimate of preparers' welfare from 0.11--0.23 to 0.03--0.09. They do not remove the error at the selected package. The max-min plug-in designs of the two few-shot personas are the same package, which revises four proposals, two of them revised by the true optimum. Its worst-off group is the public-sector group, which each persona overestimates there more than any other group (by 0.069 and 0.080); the regret is 0.083. Table~\ref{tab:fewshot-rules} gives the decision rules under max-min welfare. As with the zero-shot personas, GUARD and GUARD-$\lambda$ are on par with pilot only (between $-0.002$ and $+0.003$), and GUARD-$\lambda$ is 0.03--0.05 above the plug-in. The certificates are as uninformative as on the full population.

Table~\ref{tab:within-group-fewshot} repeats the within-group diagnostic on this population. Exemplars add nothing within groups. The stance correlation of the two few-shot personas is between $-0.18$ and $0.08$, against $-0.18$ to $0.15$ for the zero-shot personas on the same organisations, and their variance ratios (0.70--1.32) are those of the response pattern alone (0.72--1.32). This is in line with the prompt: on a given question every organisation is shown the same exemplars, which tell the model how a group answers and not which of its organisations depart from it. The gain in accuracy thus concerns the part of the error that rectification removes in any case, and rectification has as little to work with as before.

\paragraph{Reasoning.}
With reasoning switched on (Appendix~\ref{sec:impl}), the few-shot gpt-6-luna persona is 0.016 more accurate than without it (95\% interval $-0.006$ to 0.038, McNemar $p=0.16$), and its Brier score falls from 0.79 to 0.75. Its max-min plug-in design revises three of the four proposals of the true optimum and no other; the regret is 0.025 and the overestimate 0.023. This package is better than those that the pilot-based rules select: the plug-in is 0.029, 0.015, 0.009 and 0.005 above pilot only at $\rho=0.2$, 0.3, 0.4 and 0.5, and 0.026 to 0.003 above GUARD-$\lambda$.

This comparison mixes two things. The distribution of the reasoning persona is the mean of six replies drawn at the model's default temperature, and that of the persona without reasoning is a single reply at temperature~0. The two controls introduced with the few-shot personas separate reasoning from averaging; they are the indented rows of Tables~\ref{tab:fewshot}, \ref{tab:trust}, \ref{tab:lambda-fewshot} and~\ref{tab:within-group-fewshot}. Averaging alone leaves accuracy where it was: the mean of six replies without reasoning is 0.001 more accurate than the single reply (interval $-0.016$ to 0.017). With the aggregation held equal, reasoning adds 0.015 when both sides average six replies (interval $-0.004$ to 0.037, $p=0.15$) and 0.008 when both sides use one reply (interval $-0.013$ to 0.030, $p=0.52$), so its effect on accuracy remains insignificant. The Brier score is another matter: of its fall by 0.041, averaging accounts for 0.025 and reasoning for 0.015--0.016, whichever is applied first. The max-min design follows reasoning alone. The persona without reasoning selects the same package from one reply and from the mean of six (regret 0.083), and the persona with reasoning selects the same package from its first reply and from the mean of six (regret 0.025). Under utilitarian and Nash welfare the plug-in regrets of the four variants lie between 0.006 and 0.023 and follow neither factor.

Reasoning adds no information within groups either: the stance correlation of the reasoning persona is $-0.06$ to $0.14$ (Table~\ref{tab:within-group-fewshot}). Accordingly the rectified rules do not improve with it. GUARD-$\lambda$ is 0.001--0.002 above pilot only with reasoning and 0.001--0.003 above it without. Two cautions remain. The controls cannot equalise the temperature. And the result rests on one model and one package: the design that is one proposal from the max-min optimum has no counterpart under utilitarian welfare, where the plug-in regret is 0.023 with reasoning and 0.020 without, or under Nash welfare, where it is 0.009 for both.

\paragraph{Trusting the simulator.}
Table~\ref{tab:trust} compares GUARD-$\lambda$ with the best of the rules that use the simulator without rectifying it, on the same 96 organisations. With the zero-shot personas no such rule is ahead of GUARD-$\lambda$ by more than 0.0001. With the few-shot Llama persona the differences lie between $-0.006$ and $+0.003$. With the few-shot gpt-6-luna persona GUARD-$\lambda$ is ahead under max-min welfare (by 0.002--0.008) and behind under utilitarian and Nash welfare, by 0.016 at $\rho=0.2$ and 0.002--0.003 at $\rho=0.5$. With reasoning it is behind in 11 of the 12 comparisons, by up to 0.026 under max-min, 0.017 under Nash and 0.013 under utilitarian welfare. The two controls change little: with six replies averaged and no reasoning every difference is within 0.002 of that of the single reply, and with the first reply of the reasoning persona GUARD-$\lambda$ is behind in all 12 comparisons, by up to 0.024. On the second testbed every such rule is behind GUARD-$\lambda$ under all three objectives, by 0.001--0.016 with gpt-6-luna and by 0.03--0.10 with Llama (the plug-in itself: 0.12 under max-min welfare). Trusting a simulator would thus have gained at most 0.03 and lost up to 0.12; the pilot-based rules forgo the first and are spared the second.

Table~\ref{tab:lambda-fewshot} repeats the comparison of Table~\ref{tab:lambda} on this population, and Table~\ref{tab:lambda-ces} on the second testbed. GUARD-$\lambda$ is between 0.0036 below and 0.0044 above pilot only on the reduced consultation, where its only significant loss is with the type prior at $\rho=0.3$, and between 0.0008 below and 0.0004 above it on the survey. Over the 19 rows of Tables~\ref{tab:lambda}, \ref{tab:lambda-fewshot} and~\ref{tab:lambda-ces} it is never more than 0.004 below pilot only, whereas GUARD loses up to 0.021.

\paragraph{Second testbed.}
Table~\ref{tab:ces-sim} reports simulator validity on the survey of Appendix~\ref{sec:ces}. The gpt-6-luna persona identifies the answer in 74.0\% of the cells (95\% interval 73.2 to 74.9), more than the cross-fitted type prior (70.5\%), with a Brier score of 0.35 against 0.39 and a calibration error of 0.02. The Llama persona reaches 62.1\%; its Brier score (0.54) is worse than that of the marginal reference (0.49), and it understates support in every group, so that it underestimates each group's welfare under the package that adopts every proposal by 0.07--0.18.

The plug-in designs differ accordingly. The max-min design of the Llama persona rejects 13 of the 18 proposals. Its simulated max-min welfare is 0.588 and its true one 0.438, an overestimate of 0.150 and a regret of 0.129; the worst-off group at that package, white Republicans, is the group whose welfare the persona overestimates most (by 0.154). Under utilitarian and Nash welfare its designs are overestimated by 0.07 and 0.09. The max-min design of the gpt-6-luna persona rejects four of the five proposals that the optimum rejects and no other, with a regret of 0.024 and an overestimate of 0.014.

Table~\ref{tab:ces-rules} gives the decision rules under max-min welfare. Pilot only obtains 0.555 with 30 respondents per group and 0.563 with 150, against 0.567 for the oracle. GUARD is within 0.001 of pilot only with both personas and GUARD-$\lambda$ within 0.0004 (Table~\ref{tab:lambda-ces}). The plug-in is 0.012--0.020 below pilot only with gpt-6-luna and 0.117--0.125 below it with Llama; pilot\,+\,simulator plug-in is 0.001--0.005 and 0.032--0.114 below it. The two rules that maximise a bound built from the base sets, GUARD-pess and GUARD-est, lose 0.002--0.005 with gpt-6-luna and 0.06--0.11 with Llama. That rectification does not gain here is not for want of information. The weights that GUARD-$\lambda$ estimates for the gpt-6-luna persona average 0.69--1.00 per group, so the rule uses the persona almost in full; but pilot only is already within 0.004--0.012 of the optimum.

Table~\ref{tab:within-group-ces} gives the within-group diagnostic for this testbed. The stance correlation of the gpt-6-luna persona is 0.16--0.51 in the six groups, against at most 0.35 for any LLM simulator on the consultation, and its variance ratio is below one in every group (0.73--0.97): rectification lowers the variance of a group's estimated welfare by 3--27\%. That is the order the theory gives. The best weight removes the share $r_g^2$ of the variance (Appendix~\ref{sec:lambda}), and $r_g$ is 0.18--0.52 here; a correlation of 0.5 removes a quarter of the variance and one of 0.2 a twenty-fifth. The largest reduction is among white independents, who are never the worst-off group at the package that pilot only selects; in the other five groups it is 3--15\%. For the Llama persona the stance correlation is 0.06--0.32 and the variance ratio 0.98--1.50, so the full correction would add variance in five of the six groups, and the estimated weights of 0.07--0.53 take most of it back. The type prior, cross-fitted as on the consultation, has stance correlations of $-0.12$ to $-0.08$ and variance ratios of 1.00--1.01. Nearly every respondent answers every item, so the response pattern carries no information here (variance ratio 1.00 in every group) and the ratios reflect stances alone.

Table~\ref{tab:ces-cert} reports how far the certificates are from the true welfare of the selected package. The uniform certificate with the betting bound is 0.40 below it at $\rho=0.1$ and 0.17 at $\rho=0.5$ with gpt-6-luna, and 0.50 and 0.28 below it with Llama, whose top-1 base sets miss more cells. The single-package certificate of GUARD-split is 0.28, 0.15, 0.09 and 0.05 below true welfare with gpt-6-luna at the four fractions and 0.24, 0.11, 0.07 and 0.03 with Llama; half of the pilot, that is 15 to 75 respondents per group, certifies. Every certificate held in every pilot, and the uniform bounds held for all packages in every pilot with the two personas. The package of GUARD-split is 0.003--0.007 below that of GUARD. These gaps agree with the amplification of the consultation data, where the single-package certificate is within 0.07--0.08 with pilots of 72--182 organisations per group ($k=16$, $\rho=0.3$), against 0.07--0.09 here with pilots of 90. Unlike copies of organisations, the respondents of a group differ from one another, so the caveat stated for the amplification does not apply here.

\newcommand{\capRulesMaxmin}{True max-min welfare of every decision rule (mean over 500 pilots) for the two named personas; Table~\ref{tab:rules} shows a selection of these rows. Last two rows: the certificate of GUARD, which is valid for all packages, and that of GUARD-split, which is valid for its own package only.}
\newcommand{\capLambda}{GUARD and GUARD-$\lambda$ against the pilot-only rule: difference in mean true max-min welfare over 500 pilots, by simulator and pilot fraction $\rho$. An asterisk marks a Holm-adjusted $p<0.05$ (paired Wilcoxon signed-rank test against pilot only; correction over all other rules of the run). The standard errors of the differences are between 0.0004 and 0.0018. The last four simulators are those of the richer-context scenario (Table~\ref{tab:context}).}
\newcommand{\capLambdaWeights}{Mean over 500 pilots of the weight $\hat\lambda_g$ that GUARD-$\lambda$ puts on the simulator's correction (0: pilot only; 1: GUARD), by simulator, pilot fraction $\rho$ and group (preparers; public sector etc.; assurance and advisory; investors).}
\newcommand{\capWithinGroup}{Within-group information of each simulator, by group. Left: stance correlation, the correlation within a group between true and simulated support on the cells of a question, median over questions. Right: variance of GUARD's estimate of group welfare relative to that of the pilot alone, averaged over packages ($V_g(1)/V_g(0)$; below 1, rectification reduces the variance). The right block also reflects which questions an organisation addressed; the row `Response pattern only' isolates that part. Type prior: cross-fitted as in RQ1.}
\newcommand{\capAmplification}{Semi-synthetic amplification: every organisation is copied $k$ times, which gives 15--38 organisations per group at $k=1$, 60--152 at $k=4$, 240--608 at $k=16$ and 960--2{,}432 at $k=64$. Max-min welfare, means over 100 pilots per column: true welfare of the package of GUARD and of GUARD-split, and true welfare minus the certificate (the uniform certificate for GUARD, the single-package certificate for GUARD-split). Both certificates held in every pilot of every column.}
\newcommand{\capPilotSize}{Smallest number of pilot organisations in a group of $N_g$ for which the Hoeffding--Serfling radius at $\delta_g=0.025$ is at most 0.10 or 0.05; `census': no number below $N_g$ suffices. For GUARD-split the number refers to the certification part of the pilot.}
\newcommand{\capFewshot}{Few-shot personas: simulator validity on the 96 organisations that are not exemplars. Six-class accuracy, Brier score, expected calibration error (ECE), error on group welfare under the draft (preparers; public sector etc.; assurance and advisory; investors), and regret and overestimate of the max-min plug-in design. The zero-shot rows are the named personas of Table~\ref{tab:sim} on this population. The indented rows vary the few-shot gpt-6-luna persona: the mean of its six replies in place of the single reply at temperature~0; reasoning switched on, where the distribution is the mean of six replies; and the first of these replies alone. The last two rows use real stances.}
\newcommand{\capFewshotRules}{True max-min welfare of every decision rule with the few-shot personas (mean over 500 pilots; the 96 organisations that are not exemplars). Last two rows: the certificate of GUARD, which is valid for all packages, and that of GUARD-split, which is valid for its own package only.}
\newcommand{\capTrust}{Trusting the simulator: true welfare of the best rule that uses the simulator without rectifying it (the highest mean among simulator plug-in, Ensemble-LCB, the member-wise worst case, HedgeTune, pilot\,+\,simulator plug-in and its Ensemble-LCB version) minus that of GUARD-$\lambda$, by objective and pilot fraction $\rho$. Means over 500 pilots on the 96 organisations that are not exemplars; indented rows as in Table~\ref{tab:fewshot}. A positive entry means that trusting the simulator would have paid.}
\newcommand{\capLambdaFewshot}{GUARD and GUARD-$\lambda$ against the pilot-only rule on the 96 organisations that are not exemplars: difference in mean true max-min welfare over 500 pilots; indented rows as in Table~\ref{tab:fewshot}. An asterisk marks a Holm-adjusted $p<0.05$ (paired Wilcoxon signed-rank test against pilot only; correction over all other rules of the run). The standard errors of the differences are between 0.0005 and 0.0017.}
\newcommand{\capCesProposals}{Second testbed: the 18 proposals and the share of respondents who support each, by group (300 respondents per group). D, I, R: Democrat, independent, Republican; w.: white and not Hispanic; o.: any other race or ethnicity. U and M mark the proposals that the utilitarian (and Nash) optimum and the max-min optimum reject; each optimum adopts all others.}
\newcommand{\capCesSim}{Second testbed: simulator validity. Accuracy (support or oppose), Brier score, expected calibration error (ECE), error on group welfare under the package that adopts every proposal (groups as in Table~\ref{tab:ces-proposals}), and regret and overestimate of the max-min plug-in design. The last two rows use real answers; the type prior is cross-fitted.}
\newcommand{\capCesRules}{Second testbed: true max-min welfare of every decision rule (mean over 200 pilots), by simulator and pilot fraction $\rho$ (30, 60, 90 and 150 respondents per group). Last two rows: the certificate of GUARD, which is valid for all packages, and that of GUARD-split, which is valid for its own package only. No replies were sampled, so the ensemble rules are not run.}
\newcommand{\capCesCert}{Second testbed, max-min welfare: true welfare of the selected package minus its certificate (mean over 200 pilots), for the uniform certificate of GUARD with the betting and with the Hoeffding--Serfling bound and for the single-package certificate of GUARD-split. Every certificate held in every pilot.}
\newcommand{\capLambdaCes}{Second testbed: GUARD and GUARD-$\lambda$ against the pilot-only rule, difference in mean true max-min welfare over 200 pilots. An asterisk marks a Holm-adjusted $p<0.05$ (paired Wilcoxon signed-rank test against pilot only; correction over all other rules of the run). The standard errors of the differences are between 0.0001 and 0.0008.}
\newcommand{\capWithinGroupFewshot}{Within-group information on the 96 organisations that are not exemplars, by group; columns as in Table~\ref{tab:within-group}, indented rows as in Table~\ref{tab:fewshot}.}
\newcommand{\capWithinGroupCes}{Second testbed: within-group information of each simulator, by group (groups as in Table~\ref{tab:ces-proposals}); columns and the last row as in Table~\ref{tab:within-group}. The type prior is cross-fitted.}
\begin{table}[H]
    \centering
    \small
    \begin{tabular}{@{}lcccccc@{}}
        \toprule
        & \multicolumn{3}{c}{gpt-6-luna, named} & \multicolumn{3}{c}{Llama, named} \\
        \cmidrule(l){2-4}\cmidrule(l){5-7}
        Rule \hfill $\rho=$ & 0.2 & 0.3 & 0.5 & 0.2 & 0.3 & 0.5 \\
        \midrule
        Draft (retain all) & .628 & .628 & .628 & .628 & .628 & .628 \\
        Simulator plug-in & .628 & .628 & .628 & .607 & .607 & .607 \\
        Ensemble-LCB & .628 & .628 & .628 & .589 & .589 & .589 \\
        Ensemble worst case & .628 & .628 & .628 & .607 & .607 & .607 \\
        HedgeTune & .627 & .628 & .628 & .611 & .613 & .613 \\
        Pilot + simulator plug-in & .628 & .630 & .654 & .628 & .638 & .658 \\
        Pilot + Ensemble-LCB & .628 & .630 & .654 & .625 & .639 & .655 \\
        Pilot only & .641 & .648 & .656 & .641 & .648 & .656 \\
        GUARD-est & .628 & .628 & .639 & .629 & .635 & .656 \\
        GUARD-pess & .642 & .648 & .656 & .642 & .648 & .656 \\
        GUARD-cons & .628 & .628 & .628 & .628 & .628 & .628 \\
        GUARD-split & .628 & .632 & .643 & .626 & .631 & .643 \\
        GUARD & .640 & .648 & .657 & .638 & .648 & .657 \\
        GUARD-$\lambda$ & .642 & .649 & .657 & .642 & .649 & .657 \\
        Oracle & .667 & .667 & .667 & .667 & .667 & .667 \\
        \midrule
        Certificate of GUARD & .140 & .198 & .347 & .140 & .198 & .346 \\
        \bottomrule
    \end{tabular}
    \caption{True utilitarian welfare of each decision rule (mean over 500 pilots); last row: GUARD's certificate. For a single persona, the members used by the two ensemble rules are its five sampled replies.}
    \label{tab:rules-utilitarian}
\end{table}

\begin{table}[H]
    \centering
    \small
    \begin{tabular}{@{}lcccccc@{}}
        \toprule
        & \multicolumn{3}{c}{gpt-6-luna, named} & \multicolumn{3}{c}{Llama, named} \\
        \cmidrule(l){2-4}\cmidrule(l){5-7}
        Rule \hfill $\rho=$ & 0.2 & 0.3 & 0.5 & 0.2 & 0.3 & 0.5 \\
        \midrule
        Draft (retain all) & .623 & .623 & .623 & .623 & .623 & .623 \\
        Simulator plug-in & .623 & .623 & .623 & .606 & .606 & .606 \\
        Ensemble-LCB & .623 & .623 & .623 & .588 & .588 & .588 \\
        Ensemble worst case & .623 & .623 & .623 & .605 & .605 & .605 \\
        HedgeTune & .622 & .623 & .623 & .609 & .609 & .610 \\
        Pilot + simulator plug-in & .623 & .626 & .652 & .625 & .636 & .657 \\
        Pilot + Ensemble-LCB & .624 & .626 & .653 & .623 & .638 & .654 \\
        Pilot only & .641 & .648 & .656 & .641 & .648 & .656 \\
        GUARD-est & .623 & .623 & .636 & .628 & .634 & .654 \\
        GUARD-pess & .641 & .647 & .655 & .641 & .648 & .656 \\
        GUARD-cons & .623 & .623 & .623 & .623 & .623 & .623 \\
        GUARD-split & .627 & .632 & .643 & .625 & .631 & .643 \\
        GUARD & .640 & .647 & .656 & .638 & .648 & .656 \\
        GUARD-$\lambda$ & .642 & .648 & .656 & .641 & .649 & .656 \\
        Oracle & .667 & .667 & .667 & .667 & .667 & .667 \\
        \midrule
        Certificate of GUARD & .139 & .198 & .346 & .139 & .197 & .346 \\
        \bottomrule
    \end{tabular}
    \caption{True Nash welfare of each decision rule (mean over 500 pilots); last row: GUARD's certificate. For a single persona, the members used by the two ensemble rules are its five sampled replies.}
    \label{tab:rules-nash}
\end{table}

\begin{table}[H]
    \centering
    \small
    \begin{tabular}{@{}lcccccc@{}}
        \toprule
        & \multicolumn{3}{c}{Ensemble} & \multicolumn{3}{c}{Type prior} \\
        \cmidrule(l){2-4}\cmidrule(l){5-7}
        Rule \hfill $\rho=$ & 0.2 & 0.3 & 0.5 & 0.2 & 0.3 & 0.5 \\
        \midrule
        Draft (retain all) & .549 & .549 & .549 & .549 & .549 & .549 \\
        Simulator plug-in & .549 & .549 & .549 & .566 & .585 & .602 \\
        Ensemble-LCB & .569 & .569 & .569 & -- & -- & -- \\
        Ensemble worst case & .572 & .572 & .572 & -- & -- & -- \\
        HedgeTune & .538 & .540 & .545 & .568 & .586 & .603 \\
        Pilot + simulator plug-in & .564 & .583 & .618 & .578 & .598 & .616 \\
        Pilot + Ensemble-LCB & .563 & .580 & .614 & -- & -- & -- \\
        Pilot only & .599 & .609 & .620 & .599 & .609 & .620 \\
        GUARD-est & .558 & .567 & .597 & .551 & .573 & .601 \\
        GUARD-pess & .595 & .608 & .620 & .595 & .608 & .617 \\
        GUARD-cons & .549 & .549 & .549 & .549 & .549 & .549 \\
        GUARD-split & .583 & .592 & .607 & .566 & .583 & .606 \\
        GUARD & .603 & .610 & .622 & .586 & .598 & .617 \\
        GUARD-$\lambda$ & .601 & .611 & .621 & .596 & .607 & .620 \\
        Oracle & .647 & .647 & .647 & .647 & .647 & .647 \\
        \midrule
        Certificate of GUARD & .127 & .181 & .329 & .119 & .174 & .326 \\
        \bottomrule
    \end{tabular}
    \caption{True max-min welfare of each decision rule with the ensemble and with the type prior as simulator (mean over 500 pilots). The ensemble averages the four personas, which are also the members used by the ensemble rules; the type prior is refitted on half of each pilot, so its plug-in row depends on the pilot.}
    \label{tab:rules-other-sims}
\end{table}

\begin{table}[H]
    \centering
    \small
    \begin{tabular}{@{}llcccccccc@{}}
        \toprule
        & & \multicolumn{4}{c}{Certificate} & \multicolumn{4}{c}{Uniform validity (\%)} \\
        \cmidrule(lr){3-6}\cmidrule(l){7-10}
        Simulator & Bound \hfill $\rho=$ & 0.2 & 0.3 & 0.4 & 0.5 & 0.2 & 0.3 & 0.4 & 0.5 \\
        \midrule
        gpt-6-luna, named & betting & .126 & .180 & .260 & .328 & 100.0 & 100.0 & 100.0 & 100.0 \\
         & Hoeffding--Serfling & .126 & .180 & .260 & .328 & 100.0 & 100.0 & 100.0 & 100.0 \\
         & counting & .126 & .180 & .260 & .329 & 100.0 & 100.0 & 100.0 & 100.0 \\
         & pooled & .138 & .199 & .275 & .343 & 100.0 & 100.0 & 100.0 & 100.0 \\
        \addlinespace
        Llama, named & betting & .126 & .180 & .258 & .327 & 100.0 & 100.0 & 100.0 & 100.0 \\
         & Hoeffding--Serfling & .126 & .180 & .258 & .327 & 100.0 & 100.0 & 100.0 & 100.0 \\
         & counting & .126 & .180 & .258 & .327 & 100.0 & 100.0 & 100.0 & 100.0 \\
         & pooled & .126 & .187 & .260 & .330 & 100.0 & 100.0 & 100.0 & 100.0 \\
        \addlinespace
        Ensemble & betting & .127 & .181 & .260 & .329 & 100.0 & 100.0 & 100.0 & 100.0 \\
         & Hoeffding--Serfling & .127 & .181 & .260 & .329 & 100.0 & 100.0 & 100.0 & 100.0 \\
         & counting & .127 & .181 & .260 & .329 & 100.0 & 100.0 & 100.0 & 100.0 \\
         & pooled & .144 & .209 & .279 & .347 & 100.0 & 100.0 & 100.0 & 100.0 \\
        \addlinespace
        Type prior & betting & .119 & .174 & .253 & .326 & 100.0 & 100.0 & 100.0 & 100.0 \\
         & Hoeffding--Serfling & .119 & .174 & .251 & .322 & 100.0 & 100.0 & 100.0 & 100.0 \\
         & counting & .119 & .174 & .252 & .322 & 100.0 & 100.0 & 100.0 & 100.0 \\
         & pooled & .133 & .199 & .287 & .368 & 98.6 & 98.4 & 98.8 & 98.4 \\
        \bottomrule
    \end{tabular}
    \caption{Four constructions of the bound on the mis-set mass: mean certificate of GUARD's package under max-min welfare, and share of the 500 pilots in which the (unclipped) bounds hold for all groups and all packages. The pooled bound carries no group-conditional guarantee.}
    \label{tab:certificates}
\end{table}

\begin{table}[H]
    \centering
    \small
    \setlength{\tabcolsep}{4pt}
    \begin{tabular}{@{}lccccccccccc@{}}
        \toprule
        & & & \multicolumn{4}{c}{Error on group welfare} & & \multicolumn{3}{c}{True welfare, $\rho=0.3$} \\
        \cmidrule(lr){4-7}\cmidrule(l){9-11}
        Simulator & Acc. & Brier & Prep. & Pub. & Ass. & Inv. & Regret & Plug-in & Pilot + sim. & GUARD \\
        \midrule
        gpt-6-luna, zero-shot & .264 & .868 & ${-}.117$ & ${+}.050$ & ${+}.051$ & ${+}.127$ & .098 & .549 & .582 & .610 \\
        gpt-6-luna, context & .343 & .802 & ${-}.097$ & ${+}.042$ & ${+}.058$ & ${+}.088$ & .098 & .549 & .611 & .613 \\
        Llama, zero-shot & .274 & .850 & ${-}.230$ & ${-}.055$ & ${-}.017$ & ${+}.082$ & .129 & -- & -- & -- \\
        Llama, context & .270 & 1.108 & ${-}.181$ & .000 & ${-}.015$ & ${+}.004$ & .073 & .574 & .602 & .603 \\
        Matrix factorisation & .591 & .603 & ${+}.100$ & ${+}.116$ & ${+}.092$ & ${+}.073$ & .034 & .605 & .610 & .597 \\
        Boosted trees & .585 & .560 & ${-}.005$ & ${-}.016$ & ${-}.021$ & ${+}.009$ & .034 & .594 & .602 & .592 \\
        \bottomrule
    \end{tabular}
    \caption{Richer context. Context personas see the organisation's answers to the consultation questions outside the 18 decisions; the two relational models are fitted on real stances and also use those answers. Columns as in Table~\ref{tab:sim}, followed by true max-min welfare at pilot fraction 0.3 (pilot only: .609; oracle: .647). For the relational models the first seven columns are cross-fitted on all organisations, whereas the last three refit the model on half of each pilot, so the regret column does not match the plug-in column. The Llama zero-shot persona was not part of the decision-rule runs of this scenario.}
    \label{tab:context}
\end{table}

\begin{table}[H]
    \centering
    \footnotesize
    \setlength{\tabcolsep}{2.4pt}
    \begin{tabular}{@{}lcccccccccccccccccc@{}}
        \toprule
        Question & 2 & 3 & 4 & 5 & 7 & 8 & 9 & 10 & 11 & 13 & 15 & 16 & 17 & 18 & 19 & 20 & 21 & 23 \\
        \midrule
        \multicolumn{19}{@{}l}{\emph{gpt-6-luna, named}} \\
        Prep. & ${-}.21$ & ${-}.19$ & ${-}.24$ & ${-}.10$ & ${-}.25$ & ${-}.16$ & ${-}.12$ & ${-}.07$ & ${-}.05$ & ${-}.16$ & ${-}.01$ & ${+}.12$ & ${-}.24$ & ${-}.12$ & ${-}.24$ & ${-}.03$ & ${+}.09$ & ${-}.15$ \\
        Pub. & ${-}.09$ & ${-}.21$ & ${+}.06$ & ${-}.14$ & ${+}.14$ & ${+}.08$ & ${+}.03$ & .00 & .00 & ${-}.04$ & ${-}.17$ & ${-}.02$ & ${-}.10$ & ${-}.06$ & ${+}.08$ & ${+}.44$ & ${+}.30$ & ${-}.10$ \\
        Ass. & ${+}.04$ & ${-}.14$ & ${-}.01$ & ${+}.06$ & ${+}.03$ & ${+}.10$ & ${+}.30$ & ${-}.10$ & ${-}.12$ & ${-}.21$ & ${-}.07$ & ${+}.36$ & ${-}.12$ & ${+}.26$ & ${+}.04$ & ${+}.55$ & ${+}.40$ & ${+}.19$ \\
        Inv. & ${+}.02$ & ${-}.20$ & ${+}.19$ & ${+}.13$ & ${+}.09$ & ${+}.44$ & ${+}.12$ & ${-}.03$ & ${+}.18$ & ${-}.10$ & ${-}.19$ & ${+}.47$ & ${-}.17$ & ${+}.31$ & ${-}.29$ & ${+}.56$ & ${+}.34$ & ${-}.18$ \\
        \addlinespace
        \multicolumn{19}{@{}l}{\emph{Llama, named}} \\
        Prep. & ${-}.32$ & ${-}.28$ & ${-}.30$ & ${-}.24$ & ${-}.40$ & ${-}.26$ & ${-}.35$ & ${-}.10$ & ${-}.15$ & ${-}.14$ & ${-}.20$ & ${-}.17$ & ${-}.27$ & ${-}.16$ & ${-}.41$ & ${-}.07$ & ${-}.01$ & ${-}.44$ \\
        Pub. & ${-}.20$ & ${-}.28$ & ${-}.11$ & ${-}.29$ & .00 & ${-}.11$ & ${-}.23$ & ${-}.05$ & ${-}.08$ & ${-}.16$ & ${-}.39$ & ${-}.14$ & ${-}.19$ & ${-}.15$ & ${-}.03$ & ${+}.39$ & ${+}.35$ & ${-}.31$ \\
        Ass. & ${+}.01$ & ${-}.21$ & ${-}.11$ & ${+}.02$ & ${-}.09$ & ${-}.01$ & ${+}.12$ & ${-}.20$ & ${-}.23$ & ${-}.22$ & ${-}.25$ & ${+}.26$ & ${-}.18$ & ${+}.19$ & ${-}.10$ & ${+}.50$ & ${+}.34$ & ${+}.02$ \\
        Inv. & .00 & ${-}.34$ & ${+}.18$ & ${+}.10$ & ${-}.10$ & ${+}.33$ & ${+}.04$ & ${-}.16$ & ${+}.19$ & ${-}.23$ & ${-}.32$ & ${+}.50$ & ${-}.12$ & ${+}.26$ & ${-}.25$ & ${+}.40$ & ${+}.39$ & ${-}.42$ \\
        \bottomrule
    \end{tabular}
    \caption{Mean simulated minus true support by stakeholder group and decision (question number in the header), for the two named personas. Positive values mean that the simulator overstates support for the draft's proposal.}
    \label{tab:bias}
\end{table}

\begin{table}[H]
    \centering
    \small
    \begin{tabular}{@{}lcccccccc@{}}
        \toprule
        & \multicolumn{4}{c}{$\rho=0.3$} & \multicolumn{4}{c}{$\rho=0.5$} \\
        \cmidrule(lr){2-5}\cmidrule(l){6-9}
        Misread group \hfill $\eta=$ & 0 & 0.3 & 0.6 & 0.9 & 0 & 0.3 & 0.6 & 0.9 \\
        \midrule
        Preparers (38) & 100 & 100 & 100 & 100 & 100 & 100 & 98 & 90 \\
        Public sector, academia, civil society (27) & 100 & 100 & 100 & 88 & 100 & 100 & 81 & 49 \\
        Assurance and advisory (20) & 100 & 100 & 95 & 47 & 100 & 100 & 45 & 8 \\
        Investors (15) & 100 & 100 & 54 & 0 & 100 & 97 & 18 & 2 \\
        \bottomrule
    \end{tabular}
    \caption{Structured misreading: share of the 100 runs (\%) in which the pooled bounds hold for all groups and all packages, by misread group (size in parentheses), pilot fraction $\rho$ and misreading strength $\eta$. The betting, Hoeffding--Serfling and counting bounds hold in every run of every configuration; under independent label noise the pooled bounds hold in every run as well.}
    \label{tab:uniform-synthetic}
\end{table}

\begin{table}[H]
    \centering
    \small
    \begin{tabular}{@{}lcccccc@{}}
        \toprule
        & \multicolumn{3}{c}{gpt-6-luna, named} & \multicolumn{3}{c}{Llama, named} \\
        \cmidrule(l){2-4}\cmidrule(l){5-7}
        Rule \hfill $\rho=$ & 0.2 & 0.3 & 0.5 & 0.2 & 0.3 & 0.5 \\
        \midrule
        Draft (retain all) & .549 & .549 & .549 & .549 & .549 & .549 \\
        Simulator plug-in & .549 & .549 & .549 & .518 & .518 & .518 \\
        Ensemble-LCB & .549 & .549 & .549 & .507 & .507 & .507 \\
        Ensemble worst case & .549 & .549 & .549 & .551 & .551 & .551 \\
        HedgeTune & .535 & .542 & .546 & .505 & .508 & .515 \\
        Pilot + simulator plug-in & .563 & .582 & .620 & .557 & .572 & .612 \\
        Pilot + Ensemble-LCB & .560 & .577 & .618 & .573 & .593 & .618 \\
        Pilot only & .599 & .609 & .620 & .599 & .609 & .620 \\
        GUARD-est & .556 & .565 & .599 & .566 & .581 & .604 \\
        GUARD-pess & .595 & .608 & .620 & .595 & .608 & .620 \\
        GUARD-cons & .549 & .549 & .549 & .549 & .549 & .549 \\
        GUARD-split & .584 & .592 & .607 & .580 & .590 & .606 \\
        GUARD & .601 & .610 & .622 & .597 & .607 & .621 \\
        GUARD-$\lambda$ & .601 & .611 & .621 & .601 & .609 & .621 \\
        Oracle & .647 & .647 & .647 & .647 & .647 & .647 \\
        \midrule
        Certificate of GUARD & .126 & .180 & .328 & .126 & .180 & .327 \\
        Certificate of GUARD-split & .118 & .171 & .328 & .117 & .171 & .327 \\
        \bottomrule
    \end{tabular}
    \caption{\capRulesMaxmin}
    \label{tab:rules-maxmin}
\end{table}

\begin{table}[H]
    \centering
    \small
    \begin{tabular}{@{}lcccccccc@{}}
        \toprule
        & \multicolumn{4}{c}{GUARD $-$ pilot only} & \multicolumn{4}{c}{GUARD-$\lambda$ $-$ pilot only} \\
        \cmidrule(lr){2-5}\cmidrule(l){6-9}
        Simulator \hfill $\rho=$ & 0.2 & 0.3 & 0.4 & 0.5 & 0.2 & 0.3 & 0.4 & 0.5 \\
        \midrule
        gpt-6-luna, named & ${+}.0018$ & ${+}.0011$ & ${+}.0007$ & ${+}.0014$ & ${+}.0018^{*}$ & ${+}.0026^{*}$ & ${+}.0015$ & ${+}.0010$ \\
        Llama, named & ${-}.0016$ & ${-}.0015$ & ${-}.0007$ & ${+}.0006$ & ${+}.0015$ & ${+}.0004$ & $.0000$ & ${+}.0010$ \\
        Ensemble & ${+}.0035^{*}$ & ${+}.0013$ & ${+}.0012$ & ${+}.0017^{*}$ & ${+}.0020$ & ${+}.0018^{*}$ & ${+}.0016$ & ${+}.0008$ \\
        Type prior & ${-}.0134^{*}$ & ${-}.0109^{*}$ & ${-}.0056^{*}$ & ${-}.0028^{*}$ & ${-}.0030^{*}$ & ${-}.0019^{*}$ & ${-}.0007$ & ${-}.0006$ \\
        gpt-6-luna, context & ${+}.0052^{*}$ & ${+}.0042^{*}$ & ${+}.0020$ & ${+}.0021^{*}$ & ${+}.0065^{*}$ & ${+}.0031^{*}$ & ${+}.0015$ & ${+}.0015$ \\
        Llama, context & ${-}.0070^{*}$ & ${-}.0060^{*}$ & ${-}.0062^{*}$ & ${-}.0032^{*}$ & ${+}.0010$ & ${-}.0017$ & ${-}.0008$ & $.0000$ \\
        Matrix factorisation & ${-}.0145^{*}$ & ${-}.0115^{*}$ & ${-}.0054^{*}$ & ${-}.0025^{*}$ & ${-}.0018$ & ${-}.0016$ & ${-}.0007$ & ${+}.0007$ \\
        Boosted trees & ${-}.0213^{*}$ & ${-}.0170^{*}$ & ${-}.0102^{*}$ & ${-}.0055^{*}$ & ${-}.0028^{*}$ & ${-}.0026$ & ${-}.0008$ & ${-}.0002$ \\
        \bottomrule
    \end{tabular}
    \caption{\capLambda}
    \label{tab:lambda}
\end{table}

\begin{table}[H]
    \centering
    \small
    \setlength{\tabcolsep}{4pt}
    \begin{tabular}{@{}lcccccccccccc@{}}
        \toprule
        & \multicolumn{4}{c}{$\rho=0.2$} & \multicolumn{4}{c}{$\rho=0.3$} & \multicolumn{4}{c}{$\rho=0.5$} \\
        \cmidrule(l){2-5}\cmidrule(l){6-9}\cmidrule(l){10-13}
        Simulator & Prep. & Pub. & Ass. & Inv. & Prep. & Pub. & Ass. & Inv. & Prep. & Pub. & Ass. & Inv. \\
        \midrule
        gpt-6-luna, named & .96 & .57 & .63 & .42 & .99 & .45 & .63 & .40 & 1.00 & .32 & .77 & .34 \\
        Llama, named & .44 & .13 & .53 & .17 & .38 & .05 & .58 & .16 & .33 & .01 & .75 & .13 \\
        Ensemble & .94 & .47 & .62 & .36 & .97 & .37 & .64 & .34 & 1.00 & .26 & .82 & .27 \\
        Type prior & .65 & .42 & .43 & .47 & .70 & .42 & .50 & .55 & .78 & .30 & .57 & .67 \\
        gpt-6-luna, context & .82 & .84 & .87 & .72 & .84 & .87 & .91 & .69 & .91 & .94 & .96 & .57 \\
        Llama, context & .29 & .61 & .13 & .37 & .24 & .65 & .08 & .36 & .13 & .63 & .02 & .32 \\
        Matrix factorisation & .54 & .41 & .46 & .46 & .58 & .36 & .50 & .52 & .64 & .32 & .56 & .54 \\
        Boosted trees & .38 & .30 & .33 & .38 & .40 & .29 & .35 & .41 & .50 & .33 & .42 & .43 \\
        \bottomrule
    \end{tabular}
    \caption{\capLambdaWeights}
    \label{tab:lambda-weights}
\end{table}

\begin{table}[H]
    \centering
    \small
    \begin{tabular}{@{}lcccccccc@{}}
        \toprule
        & \multicolumn{4}{c}{Stance correlation} & \multicolumn{4}{c}{Variance ratio} \\
        \cmidrule(lr){2-5}\cmidrule(l){6-9}
        Simulator & Prep. & Pub. & Ass. & Inv. & Prep. & Pub. & Ass. & Inv. \\
        \midrule
        gpt-6-luna, named & ${+}.15$ & ${+}.14$ & ${+}.12$ & ${-}.04$ & .70 & 1.06 & .86 & 1.06 \\
        gpt-6-luna, anonymous & .00 & ${+}.18$ & ${+}.17$ & ${+}.01$ & .76 & 1.04 & .92 & 1.06 \\
        Llama, named & ${+}.03$ & ${-}.01$ & ${+}.05$ & ${-}.20$ & 1.04 & 1.21 & .60 & 1.25 \\
        Llama, anonymous & ${+}.04$ & ${+}.02$ & ${-}.02$ & ${-}.18$ & .98 & 1.09 & .62 & 1.22 \\
        Ensemble & ${+}.11$ & ${+}.11$ & ${+}.03$ & ${-}.23$ & .82 & 1.06 & .70 & 1.09 \\
        gpt-6-luna, context & ${+}.19$ & ${+}.35$ & ${+}.24$ & ${+}.35$ & .80 & .65 & .74 & 1.00 \\
        Llama, context & ${+}.08$ & ${+}.12$ & ${+}.01$ & ${+}.27$ & 1.31 & .86 & 1.54 & 1.21 \\
        Type prior & ${-}.39$ & ${-}.50$ & ${-}.55$ & ${-}.63$ & .85 & 1.35 & 1.41 & .89 \\
        Response pattern only & -- & -- & -- & -- & .75 & 1.25 & 1.15 & .74 \\
        Synthetic, 10\% label noise & ${+}.95$ & ${+}.97$ & ${+}.95$ & ${+}.97$ & .08 & .03 & .06 & .06 \\
        \bottomrule
    \end{tabular}
    \caption{\capWithinGroup}
    \label{tab:within-group}
\end{table}

\begin{table}[H]
    \centering
    \small
    \setlength{\tabcolsep}{5pt}
    \begin{tabular}{@{}llcccccccc@{}}
        \toprule
        & & \multicolumn{4}{c}{$\rho=0.1$} & \multicolumn{4}{c}{$\rho=0.3$} \\
        \cmidrule(l){3-6}\cmidrule(l){7-10}
        Simulator & \hfill copies $k=$ & 1 & 4 & 16 & 64 & 1 & 4 & 16 & 64 \\
        \midrule
        gpt-6-luna, named & GUARD: true welfare & .583 & .613 & .627 & .638 & .611 & .625 & .638 & .645 \\
         & \quad minus uniform certificate & .514 & .548 & .551 & .534 & .431 & .428 & .419 & .415 \\
         & GUARD-split: true welfare & .566 & .601 & .618 & .632 & .590 & .616 & .631 & .640 \\
         & \quad minus its certificate & .504 & .533 & .229 & .073 & .419 & .238 & .076 & .026 \\
        \addlinespace
        Llama, named & GUARD: true welfare & .576 & .612 & .626 & .636 & .611 & .624 & .637 & .645 \\
         & \quad minus uniform certificate & .508 & .547 & .562 & .572 & .431 & .431 & .443 & .451 \\
         & GUARD-split: true welfare & .558 & .596 & .619 & .630 & .589 & .616 & .630 & .639 \\
         & \quad minus its certificate & .497 & .526 & .229 & .078 & .418 & .239 & .079 & .030 \\
        \addlinespace
        Synthetic, 10\% label noise & GUARD: true welfare & .612 & .622 & .632 & .643 & .625 & .632 & .645 & .647 \\
         & \quad minus uniform certificate & .553 & .525 & .240 & .145 & .448 & .246 & .120 & .094 \\
         & GUARD-split: true welfare & .604 & .621 & .628 & .639 & .618 & .627 & .638 & .645 \\
         & \quad minus its certificate & .546 & .558 & .255 & .071 & .449 & .277 & .077 & .020 \\
        \addlinespace
        Synthetic, investors misread & GUARD: true welfare & .611 & .622 & .631 & .642 & .625 & .633 & .641 & .646 \\
         & \quad minus uniform certificate & .552 & .557 & .414 & .354 & .450 & .360 & .282 & .266 \\
         & GUARD-split: true welfare & .607 & .616 & .626 & .638 & .617 & .625 & .635 & .645 \\
         & \quad minus its certificate & .548 & .554 & .232 & .067 & .447 & .249 & .071 & .020 \\
        \bottomrule
    \end{tabular}
    \caption{\capAmplification}
    \label{tab:amplification}
\end{table}

\begin{table}[H]
    \centering
    \small
    \begin{tabular}{@{}rcc@{}}
        \toprule
        $N_g$ & Radius $\le0.10$ & Radius $\le0.05$ \\
        \midrule
        15 & census & census \\
        20 & 19 & census \\
        27 & 25 & census \\
        38 & 33 & census \\
        100 & 66 & 89 \\
        500 & 136 & 299 \\
        2{,}000 & 169 & 540 \\
        $\infty$ & 185 & 738 \\
        \bottomrule
    \end{tabular}
    \caption{\capPilotSize}
    \label{tab:pilot-size}
\end{table}

\begin{table}[H]
    \centering
    \small
    \setlength{\tabcolsep}{4pt}
    \begin{tabular}{@{}lccccccccc@{}}
        \toprule
        & & & & \multicolumn{4}{c}{Error on group welfare} & \multicolumn{2}{c}{Max-min plug-in} \\
        \cmidrule(lr){5-8}\cmidrule(l){9-10}
        Simulator & Acc. & Brier & ECE & Prep. & Pub. & Ass. & Inv. & Regret & Overest. \\
        \midrule
        Llama, zero-shot & .280 & .846 & .174 & ${-}.227$ & ${-}.053$ & ${-}.013$ & ${+}.084$ & .131 & ${+}.018$ \\
        Llama, few-shot & .369 & .828 & .220 & ${-}.093$ & ${+}.019$ & ${+}.014$ & ${+}.026$ & .083 & ${+}.050$ \\
        gpt-6-luna, zero-shot & .267 & .866 & .239 & ${-}.115$ & ${+}.050$ & ${+}.056$ & ${+}.127$ & .100 & ${+}.089$ \\
        gpt-6-luna, few-shot & .385 & .789 & .196 & ${-}.032$ & ${+}.042$ & ${+}.062$ & ${+}.001$ & .083 & ${+}.080$ \\
        \quad six replies averaged & .387 & .764 & .167 & ${-}.037$ & ${+}.044$ & ${+}.068$ & ${+}.010$ & .083 & ${+}.072$ \\
        \quad with reasoning & .403 & .748 & .164 & ${-}.012$ & ${+}.033$ & ${+}.037$ & ${-}.011$ & .025 & ${+}.023$ \\
        \quad with reasoning, first reply & .396 & .774 & .202 & ${-}.005$ & ${+}.032$ & ${+}.031$ & ${-}.011$ & .025 & ${+}.014$ \\
        \midrule
        Type prior & .603 & .553 & .072 & ${-}.003$ & ${+}.043$ & ${-}.026$ & ${+}.017$ & .050 & -- \\
        Marginal & .550 & .599 & .000 & ${-}.088$ & ${+}.072$ & ${+}.058$ & ${+}.116$ & .100 & -- \\
        \bottomrule
    \end{tabular}
    \caption{\capFewshot}
    \label{tab:fewshot}
\end{table}

\begin{table}[H]
    \centering
    \small
    \begin{tabular}{@{}lccccccccc@{}}
        \toprule
        & \multicolumn{3}{c}{Llama, few-shot} & \multicolumn{3}{c}{gpt-6-luna, few-shot} & \multicolumn{3}{c}{gpt-6-luna, few-shot, reasoning} \\
        \cmidrule(l){2-4}\cmidrule(l){5-7}\cmidrule(l){8-10}
        Rule \hfill $\rho=$ & 0.2 & 0.3 & 0.5 & 0.2 & 0.3 & 0.5 & 0.2 & 0.3 & 0.5 \\
        \midrule
        Draft (retain all) & .549 & .549 & .549 & .549 & .549 & .549 & .549 & .549 & .549 \\
        Simulator plug-in & .567 & .567 & .567 & .567 & .567 & .567 & .625 & .625 & .625 \\
        Ensemble-LCB & .567 & .567 & .567 & .567 & .567 & .567 & .625 & .625 & .625 \\
        Ensemble worst case & .567 & .567 & .567 & .567 & .567 & .567 & .625 & .625 & .625 \\
        HedgeTune & .564 & .565 & .566 & .567 & .568 & .571 & .616 & .622 & .624 \\
        Pilot + simulator plug-in & .583 & .597 & .616 & .591 & .605 & .618 & .618 & .619 & .622 \\
        Pilot + Ensemble-LCB & .595 & .607 & .619 & .589 & .603 & .619 & .619 & .621 & .621 \\
        Pilot only & .596 & .610 & .620 & .596 & .610 & .620 & .596 & .610 & .620 \\
        GUARD-est & .573 & .585 & .600 & .575 & .582 & .596 & .597 & .600 & .608 \\
        GUARD-pess & .594 & .609 & .621 & .595 & .610 & .620 & .597 & .610 & .620 \\
        GUARD-cons & .549 & .549 & .549 & .549 & .549 & .549 & .549 & .549 & .549 \\
        GUARD-split & .577 & .587 & .601 & .583 & .591 & .605 & .581 & .593 & .606 \\
        GUARD & .594 & .608 & .621 & .598 & .610 & .620 & .598 & .612 & .621 \\
        GUARD-$\lambda$ & .595 & .610 & .620 & .599 & .612 & .621 & .598 & .612 & .622 \\
        Oracle & .650 & .650 & .650 & .650 & .650 & .650 & .650 & .650 & .650 \\
        \midrule
        Certificate of GUARD & .125 & .189 & .320 & .126 & .191 & .323 & .126 & .192 & .324 \\
        Certificate of GUARD-split & .117 & .178 & .318 & .118 & .179 & .321 & .118 & .180 & .321 \\
        \bottomrule
    \end{tabular}
    \caption{\capFewshotRules}
    \label{tab:fewshot-rules}
\end{table}

\begin{table}[H]
    \centering
    \footnotesize
    \setlength{\tabcolsep}{3.5pt}
    \begin{tabular}{@{}lcccccccccccc@{}}
        \toprule
        & \multicolumn{4}{c}{Utilitarian} & \multicolumn{4}{c}{Nash} & \multicolumn{4}{c}{Max-min} \\
        \cmidrule(l){2-5}\cmidrule(l){6-9}\cmidrule(l){10-13}
        Simulator \hfill $\rho=$ & 0.2 & 0.3 & 0.4 & 0.5 & 0.2 & 0.3 & 0.4 & 0.5 & 0.2 & 0.3 & 0.4 & 0.5 \\
        \midrule
        Llama, zero-shot & ${-}.011$ & ${-}.007$ & .000 & .000 & ${-}.015$ & ${-}.008$ & ${-}.001$ & .000 & ${-}.028$ & ${-}.017$ & ${-}.009$ & ${-}.005$ \\
        Llama, few-shot & ${-}.005$ & ${-}.001$ & ${+}.002$ & ${+}.001$ & ${-}.006$ & ${-}.001$ & ${+}.003$ & ${+}.002$ & .000 & ${-}.003$ & ${-}.004$ & ${-}.001$ \\
        gpt-6-luna, zero-shot & ${-}.013$ & ${-}.019$ & ${-}.012$ & ${-}.004$ & ${-}.018$ & ${-}.022$ & ${-}.013$ & ${-}.004$ & ${-}.029$ & ${-}.027$ & ${-}.013$ & ${-}.004$ \\
        gpt-6-luna, few-shot & ${+}.016$ & ${+}.009$ & ${+}.005$ & ${+}.002$ & ${+}.016$ & ${+}.010$ & ${+}.006$ & ${+}.003$ & ${-}.008$ & ${-}.008$ & ${-}.008$ & ${-}.002$ \\
        \quad six replies averaged & ${+}.017$ & ${+}.009$ & ${+}.005$ & ${+}.002$ & ${+}.016$ & ${+}.010$ & ${+}.005$ & ${+}.003$ & ${-}.008$ & ${-}.009$ & ${-}.006$ & ${-}.002$ \\
        \quad with reasoning & ${+}.013$ & ${+}.006$ & ${+}.002$ & .000 & ${+}.017$ & ${+}.010$ & ${+}.006$ & ${+}.002$ & ${+}.026$ & ${+}.013$ & ${+}.008$ & ${+}.003$ \\
        \quad with reasoning, first reply & ${+}.020$ & ${+}.013$ & ${+}.009$ & ${+}.005$ & ${+}.019$ & ${+}.013$ & ${+}.009$ & ${+}.005$ & ${+}.024$ & ${+}.012$ & ${+}.008$ & ${+}.004$ \\
        \bottomrule
    \end{tabular}
    \caption{\capTrust}
    \label{tab:trust}
\end{table}

\begin{table}[H]
    \centering
    \small
    \setlength{\tabcolsep}{4pt}
    \begin{tabular}{@{}lcccccccc@{}}
        \toprule
        & \multicolumn{4}{c}{GUARD $-$ pilot only} & \multicolumn{4}{c}{GUARD-$\lambda$ $-$ pilot only} \\
        \cmidrule(lr){2-5}\cmidrule(l){6-9}
        Simulator \hfill $\rho=$ & 0.2 & 0.3 & 0.4 & 0.5 & 0.2 & 0.3 & 0.4 & 0.5 \\
        \midrule
        Llama, zero-shot & ${-}.0011$ & ${-}.0007$ & ${+}.0017$ & ${+}.0007$ & ${+}.0006$ & ${+}.0011$ & ${+}.0018^{*}$ & ${+}.0020^{*}$ \\
        Llama, few-shot & ${-}.0017$ & ${-}.0015$ & ${+}.0001$ & ${+}.0012$ & ${-}.0014$ & $.0000$ & ${+}.0004$ & ${+}.0001$ \\
        gpt-6-luna, zero-shot & ${+}.0013$ & ${+}.0023^{*}$ & ${+}.0014^{*}$ & ${+}.0014^{*}$ & ${+}.0008$ & ${+}.0019$ & ${+}.0015^{*}$ & ${+}.0011$ \\
        gpt-6-luna, few-shot & ${+}.0023$ & ${+}.0009$ & ${+}.0014$ & ${+}.0002$ & ${+}.0030^{*}$ & ${+}.0026^{*}$ & ${+}.0025^{*}$ & ${+}.0011$ \\
        \quad six replies averaged & ${+}.0013$ & ${+}.0015$ & ${+}.0011$ & ${+}.0002$ & ${+}.0019$ & ${+}.0026^{*}$ & ${+}.0017$ & ${+}.0014$ \\
        \quad with reasoning & ${+}.0018$ & ${+}.0021$ & ${+}.0016$ & ${+}.0012$ & ${+}.0024$ & ${+}.0023^{*}$ & ${+}.0010$ & ${+}.0017$ \\
        \quad with reasoning, first reply & ${+}.0021$ & ${+}.0022$ & ${+}.0015$ & ${+}.0010$ & ${+}.0044^{*}$ & ${+}.0028^{*}$ & ${+}.0011$ & ${+}.0011$ \\
        Type prior & ${-}.0105^{*}$ & ${-}.0111^{*}$ & ${-}.0068^{*}$ & ${-}.0045^{*}$ & ${-}.0028$ & ${-}.0036^{*}$ & ${-}.0016$ & ${-}.0010$ \\
        \bottomrule
    \end{tabular}
    \caption{\capLambdaFewshot}
    \label{tab:lambda-fewshot}
\end{table}

\begin{table}[H]
    \centering
    \small
    \setlength{\tabcolsep}{4pt}
    \begin{tabular}{@{}lcccccccc@{}}
        \toprule
        & \multicolumn{4}{c}{Stance correlation} & \multicolumn{4}{c}{Variance ratio} \\
        \cmidrule(lr){2-5}\cmidrule(l){6-9}
        Simulator & Prep. & Pub. & Ass. & Inv. & Prep. & Pub. & Ass. & Inv. \\
        \midrule
        Llama, zero-shot & ${+}.05$ & ${+}.03$ & ${-}.01$ & ${-}.18$ & 1.04 & 1.21 & .60 & 1.25 \\
        Llama, few-shot & ${+}.04$ & ${-}.02$ & ${-}.04$ & ${-}.12$ & .97 & 1.32 & .76 & 1.07 \\
        gpt-6-luna, zero-shot & ${+}.15$ & ${+}.13$ & ${+}.12$ & ${-}.01$ & .70 & 1.07 & .86 & 1.06 \\
        gpt-6-luna, few-shot & ${+}.03$ & ${-}.03$ & ${+}.08$ & ${-}.18$ & .70 & 1.23 & .95 & .76 \\
        \quad six replies averaged & ${+}.06$ & ${+}.06$ & ${+}.17$ & ${-}.03$ & .75 & 1.20 & .92 & .74 \\
        \quad with reasoning & ${+}.05$ & ${+}.12$ & ${+}.14$ & ${-}.06$ & .71 & 1.54 & 1.02 & .73 \\
        \quad with reasoning, first reply & ${+}.11$ & ${+}.06$ & ${-}.05$ & ${-}.09$ & .68 & 1.48 & 1.08 & .75 \\
        Type prior & ${-}.45$ & ${-}.48$ & ${-}.58$ & ${-}.65$ & .86 & 1.48 & 1.05 & .99 \\
        Response pattern only & -- & -- & -- & -- & .72 & 1.32 & 1.09 & .76 \\
        \bottomrule
    \end{tabular}
    \caption{\capWithinGroupFewshot}
    \label{tab:within-group-fewshot}
\end{table}

\begin{table}[H]
    \centering
    \small
    \setlength{\tabcolsep}{4pt}
    \begin{tabular}{@{}rlcccccccc@{}}
        \toprule
        & Proposal & D, w. & D, o. & I, w. & I, o. & R, w. & R, o. & U & M \\
        \midrule
        1 & Ban assault rifles & .92 & .83 & .56 & .62 & .30 & .36 &  &  \\
        2 & Make concealed-carry permits easier to obtain & .10 & .23 & .38 & .36 & .64 & .59 & $\times$ &  \\
        3 & Legal status for immigrants with jobs and no felony & .86 & .80 & .56 & .66 & .32 & .42 &  &  \\
        4 & Build a wall on the border with Mexico & .16 & .28 & .56 & .46 & .96 & .79 &  &  \\
        5 & Permanent residence for children brought by their parents & .92 & .89 & .74 & .75 & .39 & .53 &  &  \\
        6 & Forgive up to \$20{,}000 of student debt per person & .85 & .89 & .45 & .67 & .19 & .35 &  & $\times$ \\
        7 & Always allow abortion as a matter of choice & .92 & .82 & .63 & .65 & .30 & .39 &  &  \\
        8 & Expand access to abortion & .91 & .85 & .67 & .66 & .28 & .34 &  &  \\
        9 & Let the EPA regulate carbon dioxide emissions & .92 & .86 & .62 & .68 & .37 & .46 &  &  \\
        10 & At least 20\% of electricity from renewable sources & .92 & .90 & .65 & .71 & .38 & .52 &  &  \\
        11 & Stricter enforcement of clean air and water laws & .86 & .81 & .59 & .60 & .24 & .34 &  & $\times$ \\
        12 & Increase fossil-fuel production & .27 & .44 & .56 & .50 & .88 & .76 &  &  \\
        13 & Halt new oil and gas leases on federal land & .70 & .66 & .42 & .50 & .18 & .32 & $\times$ & $\times$ \\
        14 & Repeal the Affordable Care Act & .07 & .26 & .35 & .33 & .73 & .60 & $\times$ & $\times$ \\
        15 & Federal recognition of same-sex and interracial marriage & .93 & .80 & .74 & .64 & .39 & .46 &  &  \\
        16 & Deny asylum after an illegal border crossing & .37 & .41 & .68 & .61 & .93 & .82 &  &  \\
        17 & Extend the tax cuts of 2017 & .37 & .52 & .61 & .60 & .86 & .80 &  &  \\
        18 & Raise the corporate income tax from 21\% to 28\% & .89 & .78 & .62 & .55 & .36 & .36 &  & $\times$ \\
        \bottomrule
    \end{tabular}
    \caption{\capCesProposals}
    \label{tab:ces-proposals}
\end{table}

\begin{table}[H]
    \centering
    \small
    \setlength{\tabcolsep}{4pt}
    \begin{tabular}{@{}lccccccccccc@{}}
        \toprule
        & & & & \multicolumn{6}{c}{Error on group welfare} & \multicolumn{2}{c}{Max-min plug-in} \\
        \cmidrule(lr){5-10}\cmidrule(l){11-12}
        Simulator & Acc. & Brier & ECE & D, w. & D, o. & I, w. & I, o. & R, w. & R, o. & Regret & Overest. \\
        \midrule
        gpt-6-luna & .740 & .353 & .024 & ${-}.028$ & ${-}.032$ & ${+}.002$ & ${+}.022$ & ${-}.005$ & .000 & .024 & ${+}.014$ \\
        Llama & .621 & .541 & .200 & ${-}.070$ & ${-}.107$ & ${-}.106$ & ${-}.094$ & ${-}.167$ & ${-}.175$ & .129 & ${+}.150$ \\
        \midrule
        Type prior & .705 & .386 & .006 & .000 & .000 & .000 & .000 & .000 & .000 & .000 & -- \\
        Marginal & .581 & .487 & .000 & ${-}.082$ & ${-}.086$ & ${+}.004$ & ${-}.006$ & ${+}.098$ & ${+}.071$ & .084 & -- \\
        \bottomrule
    \end{tabular}
    \caption{\capCesSim}
    \label{tab:ces-sim}
\end{table}

\begin{table}[H]
    \centering
    \small
    \begin{tabular}{@{}lcccccccc@{}}
        \toprule
        & \multicolumn{4}{c}{gpt-6-luna} & \multicolumn{4}{c}{Llama} \\
        \cmidrule(l){2-5}\cmidrule(l){6-9}
        Rule \hfill $\rho=$ & 0.1 & 0.2 & 0.3 & 0.5 & 0.1 & 0.2 & 0.3 & 0.5 \\
        \midrule
        Adopt every proposal & .483 & .483 & .483 & .483 & .483 & .483 & .483 & .483 \\
        Simulator plug-in & .543 & .543 & .543 & .543 & .438 & .438 & .438 & .438 \\
        HedgeTune & .546 & .546 & .548 & .547 & .455 & .457 & .462 & .453 \\
        Pilot + simulator plug-in & .550 & .555 & .558 & .562 & .442 & .480 & .489 & .531 \\
        Pilot only & .555 & .558 & .560 & .563 & .555 & .558 & .560 & .563 \\
        GUARD-est & .553 & .554 & .555 & .558 & .450 & .462 & .473 & .505 \\
        GUARD-pess & .552 & .553 & .555 & .558 & .450 & .462 & .474 & .505 \\
        GUARD-cons & .483 & .483 & .483 & .524 & .483 & .483 & .483 & .515 \\
        GUARD-split & .550 & .555 & .557 & .559 & .547 & .553 & .556 & .559 \\
        GUARD & .555 & .559 & .560 & .563 & .554 & .557 & .560 & .562 \\
        GUARD-$\lambda$ & .556 & .558 & .560 & .562 & .555 & .558 & .560 & .562 \\
        Oracle & .567 & .567 & .567 & .567 & .567 & .567 & .567 & .567 \\
        \midrule
        Certificate of GUARD & .156 & .250 & .305 & .388 & .056 & .114 & .172 & .286 \\
        Certificate of GUARD-split & .270 & .407 & .465 & .513 & .311 & .440 & .488 & .525 \\
        \bottomrule
    \end{tabular}
    \caption{\capCesRules}
    \label{tab:ces-rules}
\end{table}

\begin{table}[H]
    \centering
    \small
    \begin{tabular}{@{}llcccc@{}}
        \toprule
        Simulator & Certificate \hfill $\rho=$ & 0.1 & 0.2 & 0.3 & 0.5 \\
        \midrule
        gpt-6-luna & uniform, betting & .400 & .308 & .255 & .175 \\
         & uniform, Hoeffding--Serfling & .496 & .405 & .333 & .227 \\
         & single package (GUARD-split) & .280 & .148 & .092 & .046 \\
        \addlinespace
        Llama & uniform, betting & .498 & .444 & .388 & .276 \\
         & uniform, Hoeffding--Serfling & .498 & .445 & .391 & .279 \\
         & single package (GUARD-split) & .236 & .113 & .068 & .034 \\
        \addlinespace
        Type prior & uniform, betting & .493 & .407 & .334 & .226 \\
         & uniform, Hoeffding--Serfling & .497 & .444 & .385 & .271 \\
         & single package (GUARD-split) & .347 & .203 & .138 & .069 \\
        \bottomrule
    \end{tabular}
    \caption{\capCesCert}
    \label{tab:ces-cert}
\end{table}

\begin{table}[H]
    \centering
    \small
    \setlength{\tabcolsep}{4pt}
    \begin{tabular}{@{}lcccccccc@{}}
        \toprule
        & \multicolumn{4}{c}{GUARD $-$ pilot only} & \multicolumn{4}{c}{GUARD-$\lambda$ $-$ pilot only} \\
        \cmidrule(lr){2-5}\cmidrule(l){6-9}
        Simulator \hfill $\rho=$ & 0.1 & 0.2 & 0.3 & 0.5 & 0.1 & 0.2 & 0.3 & 0.5 \\
        \midrule
        gpt-6-luna & ${+}.0002$ & ${+}.0002$ & ${-}.0002$ & $.0000$ & ${+}.0004$ & $.0000$ & ${-}.0001$ & ${-}.0001$ \\
        Llama & ${-}.0011$ & ${-}.0010^{*}$ & ${-}.0005$ & ${-}.0005$ & ${+}.0002$ & ${-}.0002$ & ${+}.0002$ & ${-}.0002$ \\
        Type prior & ${-}.0030^{*}$ & ${-}.0022^{*}$ & ${-}.0017^{*}$ & ${-}.0006^{*}$ & ${-}.0008^{*}$ & ${-}.0004$ & ${-}.0006$ & ${-}.0004$ \\
        \bottomrule
    \end{tabular}
    \caption{\capLambdaCes}
    \label{tab:lambda-ces}
\end{table}

\begin{table}[H]
    \centering
    \small
    \setlength{\tabcolsep}{4pt}
    \begin{tabular}{@{}lcccccccccccc@{}}
        \toprule
        & \multicolumn{6}{c}{Stance correlation} & \multicolumn{6}{c}{Variance ratio} \\
        \cmidrule(lr){2-7}\cmidrule(l){8-13}
        Simulator & D, w. & D, o. & I, w. & I, o. & R, w. & R, o. & D, w. & D, o. & I, w. & I, o. & R, w. & R, o. \\
        \midrule
        gpt-6-luna & ${+}.30$ & ${+}.16$ & ${+}.51$ & ${+}.40$ & ${+}.19$ & ${+}.29$ & .91 & .97 & .73 & .85 & .96 & .92 \\
        Llama & ${+}.15$ & ${+}.06$ & ${+}.32$ & ${+}.17$ & ${+}.09$ & ${+}.10$ & 1.50 & 1.43 & .98 & 1.11 & 1.29 & 1.24 \\
        Type prior & ${-}.12$ & ${-}.11$ & ${-}.08$ & ${-}.12$ & ${-}.12$ & ${-}.10$ & 1.01 & 1.01 & 1.00 & 1.01 & 1.01 & 1.01 \\
        Response pattern only & -- & -- & -- & -- & -- & -- & 1.00 & 1.00 & 1.00 & 1.00 & 1.00 & 1.00 \\
        \bottomrule
    \end{tabular}
    \caption{\capWithinGroupCes}
    \label{tab:within-group-ces}
\end{table}

\end{document}